\documentclass[journal]{IEEEtran}
\usepackage[T1]{fontenc}
\usepackage{amsmath,amssymb,amsthm}
\usepackage{graphicx}
\usepackage{booktabs}
\usepackage{cite}
\usepackage{url}
\usepackage{tikz}
\usepackage{xcolor}
\newtheorem{proposition}{Proposition}
\newcommand{\jw}{\mathrm{j}}
\makeatletter
\def\section{\@startsection{section}{1}{\z@}{1.3ex plus 0.2ex minus 0.4ex}{0.4ex plus 0.1ex minus 0ex}{\normalfont\normalsize\centering\scshape}}
\def\subsection{\@startsection{subsection}{2}{\z@}{1.0ex plus 0.2ex minus 0.3ex}{0.3ex plus 0.1ex minus 0ex}{\normalfont\normalsize\itshape}}
\makeatother
\begin{document}

\title{From Singularity Induced Bifurcations to Subsynchronous Oscillations in Power Systems With Large Data Center Loads}

\author{Vaithianathan~``Mani''~Venkatasubramanian%
  \thanks{V.~Venkatasubramanian is with Washington State University, Pullman, WA, USA, and Phasor Informatics LLC (e-mail: mani@wsu.edu).}}

\maketitle

\begin{abstract}
Large data centers are asked to hold their power when the voltage changes. In a phasor model, such constant power loads can lead to a singularity induced bifurcation (SIB), at which an eigenvalue passes through infinity. This paper shows what such an SIB means for the electromagnetic transient (EMT) model. One equation in the admittance of the network at two mirror frequencies gives the SIB and the resonances of the network. At a load bus with capacitance, we prove analytically that the network alone, with a constant power load without delay, has a positive real eigenvalue for every load beyond the SIB of the phasor model. When the dynamics of the network are put back, the SIB becomes a Hopf point under a sign condition and nondegeneracy conditions. In an 11-bus Kundur system and in a 240-bus representation of the western power system, the subsynchronous oscillation of the EMT model is the numerical continuation of this singular Hopf bifurcation, which originates at the SIB of the phasor model. When the loads hold their power within about 3~ms, the EMT model of these systems loses its stability at a load well below the SIB, often through this oscillation. An error estimate that needs no EMT model shows where the phasor model can be trusted. In these systems, its modes from 0.1 to 10~Hz have errors of about 5~\% or less, but the error of the critical mode near 20~Hz grows to about 70~\% close to the SIB.
\end{abstract}


\section{Introduction}
\IEEEPARstart{D}{ata} centers are becoming a large part of the load in some regions. After a fault in July 2024, about
1,500~MW of such load left the Eastern Interconnection at once \cite{nerc2025}. Planners now ask these loads to stay
connected and to keep their power. In Texas, a rule in force since August 2026 asks large computational loads to keep their active power at the level before a disturbance while the voltage is 0.9 to 1.1~pu \cite{nogrr282}. How fast the power
is held is a different matter. A rectifier with a fast dc voltage loop or with voltage feed-forward holds it within
milliseconds, and the grid then sees a negative incremental resistance \cite{emadi2006}. Oscillations of data centers have been recorded at 14.7~Hz \cite{mishra2025} and at 23~Hz \cite{fan2026}.

In the phasor models of power system dynamics, the network is algebraic. Constant power loads are known to bring such models to a singularity of the network equations.
\cite{hiskens1989} studied this singularity, the impasse surface, and showed which static load models avoid it in a four-bus system. \cite{hill1990} treated the stability of such differential-algebraic models, and a conjecture on the static load models that avoid the singularity was proved recently \cite{song2023}. When a parameter moves the equilibrium through the singularity, one eigenvalue passes through infinity and changes its sign. This is the singularity induced
bifurcation (SIB) \cite{venkat1995}. Fast voltage collapse at the singularity was conjectured by Zaborszky \cite{zaborszky1988}, and the taxonomy theory of large power systems took up this link \cite{taxonomy1991}. With the neglected fast dynamics put back, the van der Pol oscillator was used to
show that the SIB is the limit of Hopf bifurcations \cite{venkat1994}. Such singular Hopf bifurcations had been introduced for systems with one slow and one fast variable in \cite{baer1986}. Their stability is
treated in \cite{yang2004}, and power system models with an SIB in \cite{marszalek2005}.

Today the question is practical. Areas with many grid-following (GFL) inverters have few voltage sources, large loads hold their power within milliseconds, and planners use both phasor and electromagnetic
transient (EMT) models. The quasi-stationary phasor assumption behind the phasor model has known limitations \cite{taxonomy1991}, and as a rough guide, such models are used for phenomena below
10~Hz. Line dynamics matter for the stability of inverter-based grids \cite{markovic2021, gross2019, vorobev2018}. The interaction of line dynamics with constant power loads was studied in \cite{allen2000}.  \cite{henriquez2024} compared
phasor and EMT models with grid-forming (GFM) inverters. They found an SIB with constant power loads in the phasor model and showed that an ideal constant power load is
unstable behind a line with dynamics. \cite{desai2026} extended singularity induced instability to
periodically forced data center loads in the phasor model.

To the best of the author's knowledge, the following question has not been addressed in the literature: if a phasor study shows an SIB, what does the EMT model of the same system do? The working hypothesis is this.
\emph{An SIB in the phasor model with constant power loads means that the EMT model, with loads that hold their power fast, loses its stability through an oscillation that is related to a Hopf bifurcation, at a smaller load than the SIB.}

The paper gives one equation for the SIB and the network resonances, proves that the network alone is unstable beyond the SIB, and states when and where the SIB becomes a Hopf bifurcation. In a two-area and a 240-bus system, it follows this point numerically to the EMT model. The subsynchronous oscillation found there is the continuation of a singular Hopf bifurcation that originates at the SIB of the phasor model. The paper also tests the hypothesis in 3,000 two-area systems, finds the type of the bifurcation, estimates the error of every phasor mode, and treats the SIB of the EMT model itself. The proofs, models, and detailed results are in the supplement.

\section{Theory}
\label{sec:theory}
\subsection{Model}
Let $y$ hold the currents and voltages of the network in a frame that rotates at the nominal angular frequency $\omega_0$ ($2\pi\cdot60$~rad/s in the systems studied), including the stator currents of the machines, and let $x$ hold all slower states. With a scalar parameter $\alpha$ that varies the load, the bifurcation parameter (in the studies, the data center share at a fixed load flow), the EMT model is
\begin{equation}
  \dot x=f(x,y,\alpha),\qquad \varepsilon\,(M\dot y+N\dot x)=g(x,y,\alpha)
  \label{eq:eps}
\end{equation}
with $\varepsilon=1$. The matrix $M$ holds the inductances and capacitances, after network variables without either are eliminated. The term $N\dot x$ comes from the machines: their stator equations contain the derivative of the subtransient voltage behind $X''$, which depends on the rotor fluxes and the rotor angle. The converters, as current sources, add no such term. The phasor model is \eqref{eq:eps} with $\varepsilon=0$.
The terms with $\omega_0$ that result from the rotating frame are in $g$, so the equilibrium does not depend on $\varepsilon$.
Near an equilibrium, the phasor model has the matrix
\begin{equation}
  A_\mathrm{s}=f_x-f_y\,g_y^{-1}g_x .
  \label{eq:As}
\end{equation}
At an SIB, $g_y$ is singular, and one eigenvalue of $A_\mathrm{s}$ passes through infinity \cite{venkat1995}. A singular $g_y$ alone does not give this: the zero eigenvalue must be simple, it must cross with nonzero speed, and it must couple to the slower states ($\mu'\ne0$ and $\kappa\ne0$ below). These conditions and full proofs of all propositions, with examples, are in the supplement. The second object of interest is the \emph{network alone}, with the slower states held fixed,
\begin{equation}
  \varepsilon M\,\delta\dot y=g_y\,\delta y .
  \label{eq:net}
\end{equation}
Its eigenvalues are $\mu_i/\varepsilon$, where $\mu_i$ are those of $M^{-1}g_y$. The SIB, $\det g_y=0$, is the point where \eqref{eq:net} has a zero eigenvalue. The passage through infinity in the phasor model and the passage through
zero in the network are the same event.

\subsection{One constant power load}
Let one load draw $S=P+\jw Q$ without delay at a bus with the voltage $v$, $|v|=V$. In the EMT model, $v$ is the space vector in the frame rotating at the nominal frequency, and $S$ is drawn at every instant. Its current is $S^*/v^*$, and its deviation is
\begin{equation}
  \delta i=-\frac{S^*}{(v^*)^2}\,\delta v^*,\qquad |\delta i|=g\,|\delta v|,\quad g=\frac{|S|}{V^2}.
  \label{eq:di}
\end{equation}
The current follows the \emph{conjugate} of the voltage. Let $Y(z)$ be the admittance of the rest of the network at the load bus as a function of the complex frequency $z$ in phase quantities, with the voltage sources short-circuited and the current sources open.
The network is balanced. Machines behind $X''$ (with $X''_d=X''_q$) and GFM inverters are voltage sources. Converters whose currents are states are current sources and drop out, and their filters are part of $Y$. The other load at the bus is part of $Y$.

\begin{proposition}
\label{pr:one}
Let the equations of the rest of the network, with the load bus voltage given, be nonsingular at $\varepsilon s\pm\jw\omega_0$. Then $s$ is an eigenvalue of the network alone if and only if
\begin{equation}
  Y(\varepsilon s+\jw\omega_0)\;Y(\varepsilon s-\jw\omega_0)=g^2 .
  \label{eq:one}
\end{equation}
\end{proposition}
\begin{proof}
In the rotating frame, $\delta v$ sees the admittance $Y(\varepsilon s+\jw\omega_0)$. Turn the frame so that $S^*/(v^*)^2=g$. The current balance is $Y(\varepsilon s+\jw\omega_0)\,\mathcal V=g\,\bar{\mathcal V}$, where $\mathcal V$ and
$\bar{\mathcal V}$ are the Laplace transforms of $\delta v$ and $\delta v^*$. The conjugate equation is $Y(\varepsilon s-\jw\omega_0)\,\bar{\mathcal V}=g\,\mathcal V$, because $Y$ has real coefficients. The two have a nonzero
solution if and only if \eqref{eq:one} holds. Where the equations of the rest are singular, at poles of $Y$ or at modes without voltage at the load bus, the full network equations are used.
\end{proof}

\emph{What it means.} Seen from the load bus, the network and the load form a loop. A constant power load answers a rise of the voltage with a fall of its current, so in this direction it acts as a negative conductance of the size $g$. Because its current follows the
conjugate of the voltage, it also ties a voltage change at the frequency $\omega_0+\Omega$ to one at $\omega_0-\Omega$. 

Equation \eqref{eq:one} joins three limits.
\begin{itemize}
\item \emph{Classical SIB.} At $s=0$, the two factors are conjugate, and
\begin{equation}
  |S|=|Y(\jw\omega_0)|\,V^2 .
  \label{eq:sib}
\end{equation}
The load equals the short-circuit power from the voltage sources alone, with the shunts and the other load included. GFL plants count only through their filters, whatever their size.
\item \emph{Network resonance.} At $s=\jw\Omega/\varepsilon$, the limit is at the frequency where
\begin{equation}
  Y\big(\jw(\Omega+\omega_0)\big)\,Y\big(\jw(\Omega-\omega_0)\big)=g^2
  \label{eq:res}
\end{equation}
is real and positive. The load couples the two frequencies $\Omega\pm\omega_0$, as converters do \cite{rygg2016}.
\item \emph{Bus without capacitance.} Then $Y(z)$ tends to the conductance $G$ of the resistive load for large $|z|$, and, with the other algebraic equations regular, the limit is $g=G$. The EMT model itself then has an algebraic equation and an SIB, the one given in
\cite{henriquez2024}. If the rest of the load is resistive, a share $\alpha$ of the active load $P_\mathrm{b}$ at the bus gives $g=\alpha P_\mathrm{b}/V^2$ and $G=(1-\alpha)P_\mathrm{b}/V^2$, so it lies at a share of 50~\%.
\end{itemize}

Only $g^2$ appears in \eqref{eq:one}. A source that holds its power without delay therefore gives the network alone the same limits as a load of the same size, at the same voltage and with the same $Y$. This matters for batteries (Section~\ref{sec:bess}).

\begin{proposition}
\label{pr:bound}
Let the network without the load be passive and asymptotically stable, also with the load bus voltage held, with $Y$ rational and $\mathrm{Re}\,Y(\jw\omega)\ge G>0$ at all frequencies. Then the network alone is stable for $g<G$, and the SIB is at $g\ge G$.
\end{proposition}
\begin{proof}
Modes without voltage at the load bus are those of the network without the load, which is stable. For the others, with $g<G$, the loop gain satisfies $|g^2/(Y(\jw(\Omega+\omega_0))\,Y(\jw(\Omega-\omega_0)))|\le g^2/G^2<1$ at all $\Omega$, and the small-gain theorem applies \cite{zames1966}. The second claim is $|Y|\ge\mathrm{Re}\,Y$ at $\omega_0$.
\end{proof}

\emph{What it means.} The negative conductance of the load must first use up the positive conductance of the network before any mode can grow. If the network has at least the conductance $G$ at every frequency, the loop gain of the linearized load stays
below one for $g<G$, and no oscillation of the network can start. Losses therefore protect the network, but only up to their own size. Without losses, the proposition gives no bound. A similar bound holds for several loads (supplement).
If the other load at the bus is resistive, $G$ is at least its conductance. At a fixed load flow, the share $\alpha$ then gives $g=\alpha P_\mathrm{b}/V^2$ and $G\ge(1-\alpha)P_\mathrm{b}/V^2$, so no limit of the network alone, neither the SIB nor a resonance, lies below a share of 50~\%. Without a resistive load, only the losses of the network bound $G$ from below, and the limits can lie far below 50~\% (Section~\ref{sec:bess}).

\begin{proposition}
\label{pr:beyond}
Let the load bus have a capacitance, so that $|Y(z)|$ grows at least linearly for large $|z|$, and let $Y$ have no poles on the ray $z=x+\jw\omega_0$, $x\ge0$. For every constant power load without delay beyond the SIB of the phasor model, $g>|Y(\jw\omega_0)|$, the network alone has a positive real eigenvalue, for every $\varepsilon>0$.
\end{proposition}
\begin{proof}
For real $s$, the left side of \eqref{eq:one} is $|Y(\varepsilon s+\jw\omega_0)|^2$. At $s=0$, it is smaller than $g^2$. It is continuous for $s\ge0$, because $Y$ has no poles on the ray, and it grows without bound because of the
capacitance. It therefore equals $g^2$ at some $s>0$.
\end{proof}

\emph{What it means.} The proposition is about the network alone, with the slower states frozen and the load without delay, not about the complete model with its converter controls. In the phasor model, an eigenvalue passes through infinity at the SIB, and beyond it, the model can mislead. The real network instead has a finite positive real eigenvalue beyond the SIB, because the capacitance makes the admittance grow with the frequency, so the equilibrium has an unstable real mode at a rate set by the network. This is a local result.

This needs no small $\varepsilon$. Near the SIB, the real eigenvalue is
\begin{equation}
  s\approx\frac{g^2-|Y|^2}{2\varepsilon\,c},\qquad c=\mathrm{Re}\big[Y'(\jw\omega_0)\,Y^*(\jw\omega_0)\big].
  \label{eq:mu}
\end{equation}
It holds for $c>0$, as in all grids here, and close to the SIB. In the base grid of Section~\ref{sec:models}, its error is 2~\% one point beyond the SIB and 11~\% five points beyond.

\emph{Several loads.} With $n$ constant power loads of share $\alpha$, let $Z(s)$ be the $2n\times2n$ impedance matrix in the rotating frame at their buses and $D$ the matrix that takes voltages to current changes per unit of $\alpha$, including the load that is replaced. The eigenvalues solve
\begin{equation}
  \det\big(I-\alpha\,Z(s)\,D\big)=0 .
  \label{eq:multi}
\end{equation}
It holds where the network equations that give $Z$ are nonsingular. Other modes are found from the full matrices. If $Z$ contains all slower states as well, \eqref{eq:multi} gives the eigenvalues of the whole EMT model. A crossing needs only two real unknowns, $\alpha$ and $\omega$.

\emph{One bus.} For a source behind $R+\jw X$, a capacitor with the susceptance $B$ at $\omega_0$, and a resistive load $G$, \eqref{eq:one} gives for $R\ll\Omega L$ and $XB\ll1$ (supplement)
\begin{equation}
  g^2\approx\Big(G+\frac{RC}{L}\Big)^2+4B^2,\qquad \Omega\approx\frac{1}{\sqrt{LC}} .
  \label{eq:bus}
\end{equation}
The resonance limit lies above $G$ by the losses $RC/L$ and by the capacitor. For $X=0.25$~pu, $R=0.025$~pu, $B=0.1$~pu, and 1~pu of load, \eqref{eq:bus} gives a share of 52.5~\%. 

\subsection{The SIB and the Hopf bifurcation}
Now the slower states take part. Let $\alpha_\mathrm{s}$ be the SIB, with a simple zero eigenvalue of $M^{-1}g_y$ and its vectors $g_yv=0$, $w^Tg_y=0$, $w^TMv=1$, and let no other eigenvalue of $M^{-1}g_y$ lie on the imaginary axis there. Define
\begin{gather}
  \mu'=w^T\frac{\mathrm dg_y}{\mathrm d\alpha}v,\qquad \kappa=-w^Tg_xf_yv,\label{eq:kap}\\
  a=w^TNf_yv+\frac{1}{\kappa}\,w^Tg_x\,(f_x-f_yHg_x)\,f_yv,\nonumber
\end{gather}
where $H$ is the inverse of $g_y$ from the range of $P=I-Mvw^T$ to the space $w^TMy=0$, so that $g_yH=P$ and $HMv=0$.

\begin{proposition}[\cite{venkat1994, baer1986, kokotovic1986}]
\label{pr:hopf}
Let the phasor model be stable for $\alpha<\alpha_\mathrm{s}$, and let $\mu'>0$.

(a) Let $g_y$ be nonsingular and the phasor model be stable on an interval $[\alpha_0,\alpha_\mathrm{r}]$, $\alpha_\mathrm{r}<\alpha_\mathrm{s}$, and let the network alone be stable for $\alpha_0\le\alpha<\alpha_\mathrm{r}$ and lose stability at $\alpha_\mathrm{r}$ by one simple pair $\pm\jw\Omega$ that crosses with nonzero speed, its other eigenvalues being stable. Then, for small $\varepsilon$, a simple pair of \eqref{eq:eps} crosses at $\alpha_\mathrm{r}+O(\varepsilon)$ with the frequency $\Omega/(2\pi\varepsilon)+O(1)$, and it is the first to cross for $\alpha\ge\alpha_0$.

(b) If $\kappa>0$, then, for small $\varepsilon$, a simple pair of eigenvalues of \eqref{eq:eps} crosses the imaginary axis, with $\mathrm d\,\mathrm{Re}\,\lambda/\mathrm d\alpha\approx\mu'/(2\varepsilon)>0$, at
\begin{equation}
  \alpha_\mathrm{H}=\alpha_\mathrm{s}+\varepsilon\,\frac{a}{\mu'}+o(\varepsilon),\qquad \omega_\mathrm{H}=\sqrt{\frac{\kappa}{\varepsilon}}\,\big(1+o(1)\big).
  \label{eq:hopf}
\end{equation}

If the network alone is stable for $\alpha<\alpha_\mathrm{s}$ and the finite eigenvalues of the phasor model stay away from the imaginary axis, it is the first pair to cross near $\alpha_\mathrm{s}$ (supplement). It crosses before the SIB if $a<0$ and after it if $a>0$. For $a=0$, higher orders decide.

(c) If $\kappa<0$, the phasor model has an unstable real eigenvalue just before $\alpha_\mathrm{s}$, in contradiction to the assumption. If it was stable before, it must have lost its stability earlier, at another bifurcation.
\end{proposition}
\begin{proof}
For small $\varepsilon$, the eigenvalues of \eqref{eq:eps} tend to $\mu_i/\varepsilon$ and to those of $A_\mathrm{s}$ as long as $g_y$ is regular \cite{kokotovic1986}. With the implicit function theorem for the simple pair, this gives (a). Near $\alpha_\mathrm{s}$, one $\mu$ is small. Project the second
equation of \eqref{eq:eps} on $w$ and eliminate $x$ and the other network variables at a $\lambda$ of the order $\varepsilon^{-1/2}$. With $\delta x=\lambda^{-1}f_yv+\lambda^{-2}(f_x-f_yHg_x)f_yv+\dots$, this gives
\begin{equation}
  \varepsilon\lambda+\varepsilon\,w^TNf_yv-\mu+\frac{\kappa}{\lambda}-\frac{w^Tg_x(f_x-f_yHg_x)f_yv}{\lambda^2}+\dots=0 .
  \label{eq:red}
\end{equation}
For $\lambda=\jw\omega$, the imaginary part gives $\omega^2=\kappa/\varepsilon$, and the real part then gives $\mu=\varepsilon a$. With $\mu=\mu'(\alpha-\alpha_\mathrm{s})$ this is \eqref{eq:hopf}, and the derivative of \eqref{eq:red} gives the speed of the crossing. The full proof is in the supplement. For $\varepsilon=0$, \eqref{eq:red} gives $\lambda\approx\kappa/\mu$. Before the
SIB, $\mu<0$, so $\lambda$ is positive for $\kappa<0$. This is (c).
\end{proof}

\emph{What it means.} Once the network dynamics are put back, the SIB is no longer the point where stability is lost. Near the SIB, the network alone has a slow real mode in the weakly supported direction $v$. The slower states push back on
that direction with the stiffness $\kappa$. In \eqref{eq:red}, the term $\varepsilon\lambda$ acts as a small mass, and $\kappa/\lambda$ as a spring, so the two form an oscillator of the frequency $\sqrt{\kappa/\varepsilon}$. If $\kappa>0$, this
oscillator crosses into instability within $O(\varepsilon)$ of the SIB, before it if $a<0$, and the phasor SIB becomes a Hopf bifurcation point at a high frequency (b). The proposition gives a crossing of the linearization. Whether it is a nondegenerate Hopf bifurcation, and of which type, depends on $a_1$ (Section~\ref{sec:type}). If $\kappa<0$, the slower states push the wrong way, and the phasor model fails first, through a real
eigenvalue (c). If the network resonates on its own before the SIB, that resonance is the limit for small $\varepsilon$ (a), and the pair of (b) crosses later. The sign of $\kappa$ comes from the phasor model alone, so it tells in advance which of the three cases applies for small $\varepsilon$. For the real network, $\varepsilon=1$, it only tells where the branch of the Hopf bifurcation starts (Section~\ref{sec:hopf}).

Case (b) is the result of \cite{venkat1994} for a power system with a network. The following sections find numerically, with \eqref{eq:multi}, whether the Hopf bifurcation of (b) survives up to the real network, $\varepsilon=1$.

\subsection{Error of the phasor model}
The same step in $\varepsilon$ gives the error of the phasor model. Let $\lambda$ be a simple, nonzero eigenvalue of the phasor model with the right vectors $(p,q)$ and the left vectors $(u,m)$ in the parts $(x,y)$.

\begin{proposition}
\label{pr:err}
To first order in $\varepsilon$, the eigenvalue of \eqref{eq:eps} is $\lambda+\varepsilon\,\lambda_1$ with
\begin{equation}
  \lambda_1=-\lambda\,\frac{m^T(Mq+Np)}{u^Tp},\qquad E_1=\Big|\frac{\lambda_1}{\lambda}\Big| ,
  \label{eq:err}
\end{equation}
where $\lambda u^T=u^Tf_x+m^Tg_x$ and $0=u^Tf_y+m^Tg_y$.
\end{proposition}
\begin{proof}
Write \eqref{eq:eps} as $\lambda(E_0+\varepsilon F)z=Az$ with $z=(p,q)$, and $F$ with the blocks $N$ and $M$ in the second row. Differentiate with respect to $\varepsilon$ and multiply with the left vector.
\end{proof}

\emph{What it means.} The phasor model drops the derivative terms of the network, $\varepsilon(M\dot y+N\dot x)$. The error is the sensitivity of the mode to these terms: it grows with $|\lambda|$ and with how strongly the mode moves the network voltages, $m^TMq$, compared with the slower states, $u^Tp$.

$E_1$ is an estimate of the relative error of the eigenvalue. It is of first order in $\varepsilon$ and is used at $\varepsilon=1$, so it is not a bound. It needs the phasor model and the inductances and capacitances of the network, but no EMT eigenvalues. Near the SIB, the critical eigenvalue, which moves the load bus, is
$\lambda\approx\kappa/\mu$, and \eqref{eq:red} gives
\begin{equation}
  E_1\approx\Big|\frac{\lambda}{\mu}\Big| ,
  \label{eq:trust}
\end{equation}
where $\mu$ is the slowest eigenvalue of the network alone. The phasor model can be trusted for this mode while $|\lambda|\ll|\mu|$. At the SIB, $\mu$ is zero, and no band is left for it. Other modes keep their own estimate $E_1$. For one load, $\mu$ follows from \eqref{eq:mu}.

\subsection{Type of the Hopf bifurcation}
Near a Hopf bifurcation, the amplitude $r$ of the oscillation obeys \cite{kuznetsov2004}
\begin{equation}
  \dot r=\sigma'(\alpha-\alpha_\mathrm{H})\,r+a_1r^3+\dots ,
  \label{eq:nf}
\end{equation}
with $\sigma'$ the slope of the real part. The coefficient $a_1$ has the sign of the first Lyapunov coefficient and is called by that name here. With the nonlinear equations written as $\mathcal M\dot\xi=\mathcal F(\xi,\alpha)$, it is \cite{kuznetsov2004}
\begin{multline}
  a_1=\tfrac12\,\mathrm{Re}\Big\{\eta^T\Big[\mathcal C(\zeta,\zeta,\bar\zeta)-2\,\mathcal B\big(\zeta,\mathcal A^{-1}\mathcal B(\zeta,\bar\zeta)\big)\\
  +\mathcal B\big(\bar\zeta,(2\jw\omega_\mathrm{H}\mathcal M-\mathcal A)^{-1}\mathcal B(\zeta,\zeta)\big)\Big]\Big\} ,
  \label{eq:a1}
\end{multline}
where $\mathcal A$ is the Jacobian of $\mathcal F$ at the Hopf bifurcation, and $\mathcal B$ and $\mathcal C$ are the bilinear and trilinear forms of its second and third derivatives. The vectors $\zeta$ and $\eta$ are the right and left eigenvectors of $\jw\omega_\mathrm{H}$, scaled so that $\eta^T\mathcal M\zeta=1$ and that $2r\,\mathrm{Re}(\zeta e^{\jw\omega_\mathrm{H}t})$ is a swing of amplitude $r$. Angles are taken relative to one machine, so that $\mathcal A$ is nonsingular.

For $a_1<0$, the bifurcation is supercritical, and a small stable oscillation grows from zero beyond the Hopf bifurcation. For $a_1>0$, it is
subcritical. Just below the Hopf bifurcation point, there is an unstable oscillation of the amplitude $r\approx\sqrt{\sigma'(\alpha_\mathrm{H}-\alpha)/a_1}$. A larger swing of this mode grows, although the operating point is stable.

\emph{What it means.} A supercritical oscillation grows slowly and stays small just beyond the point, so it can be seen and acted on. A subcritical bifurcation gives no small stable oscillation, and a large enough fault can start a large one before the point, so the margin must allow for the size of the disturbances.

\subsection{Loads with a lag}
A load with its own lag is another way to put the fast dynamics back. An EMT model with a real data center has both, and the slower of the two decides. See Section~\ref{sec:speed}.

\section{Systems, Models, and Methods}
\label{sec:models}
\subsection{Two-area system}
\begin{figure}[!t]
  \centering
  \begin{tikzpicture}[font=\scriptsize, x=6.4mm, y=6mm, bus/.style={line width=1.6pt}]
    \draw[bus] (1.5,-0.55) -- (1.5,0.45); \node[above] at (1.5,0.45) {5};
    \draw[bus] (3.1,-0.55) -- (3.1,0.45); \node[above] at (3.1,0.45) {6};
    \draw[bus] (4.7,-0.55) -- (4.7,0.45); \node[above] at (4.7,0.45) {7};
    \draw[bus] (6.1,-0.55) -- (6.1,0.45); \node[above] at (6.1,0.45) {8};
    \draw[bus] (7.6,-0.55) -- (7.6,0.45); \node[above] at (7.6,0.45) {9};
    \draw[bus] (9.7,-0.55) -- (9.7,0.45); \node[above] at (9.7,0.45) {10};
    \draw[bus] (11.8,-0.55) -- (11.8,0.45); \node[above] at (11.8,0.45) {11};
    \draw (1.5,0.2) -- (4.7,0.2); \draw (7.6,0.2) -- (11.8,0.2); \draw (4.7,0.25) -- (7.6,0.25); \draw (4.7,0) -- (7.6,0);
    \draw (1.5,-0.35) -- (0.8,-0.35) -- (0.8,-1.2); \draw (0.8,-1.5) circle [radius=1.9mm]; \node at (0.8,-1.5) {$\sim$}; \node[below] at (0.8,-1.85) {G1};
    \draw (3.1,-0.35) -- (2.4,-0.35) -- (2.4,-1.2); \draw (2.4,-1.5) circle [radius=1.9mm]; \node at (2.4,-1.5) {$\sim$}; \node[below] at (2.4,-1.85) {G2};
    \draw (11.8,-0.35) -- (12.5,-0.35) -- (12.5,-1.2); \draw (12.5,-1.5) circle [radius=1.9mm]; \node at (12.5,-1.5) {$\sim$}; \node[below] at (12.5,-1.85) {$S_\mathrm{SM}$};
    \draw (9.7,-0.35) -- (10.2,-0.35) -- (10.2,-1.2); \draw (9.76,-1.8) rectangle (10.64,-1.2); \node at (10.2,-1.5) {GFL};
    \draw (11.8,-0.35) -- (11.35,-0.35) -- (11.35,-1.2); \draw (10.91,-1.8) rectangle (11.79,-1.2); \node at (11.35,-1.5) {GFL};
    \draw[-latex] (4.7,-0.35) -- (4.0,-0.35) -- (4.0,-1.2); \node[below] at (4.0,-1.2) {$L_7$};
    \draw[-latex] (7.6,-0.35) -- (6.7,-0.35) -- (6.7,-1.2); \node[below] at (6.7,-1.2) {$(1-\alpha)L_9$};
    \draw (7.6,-0.35) -- (8.6,-0.35) -- (8.6,-1.2); \draw[fill=black!10] (8.1,-1.8) rectangle (9.1,-1.2); \node at (8.6,-1.5) {$\alpha L_9$}; \node[below] at (8.6,-1.85) {data center};
    \node at (3.1,1.35) {Area 1}; \node at (9.7,1.35) {Area 2};
  \end{tikzpicture}
  \vspace{-2mm}\caption{Two-area system}
  \label{fig:one}
\end{figure}
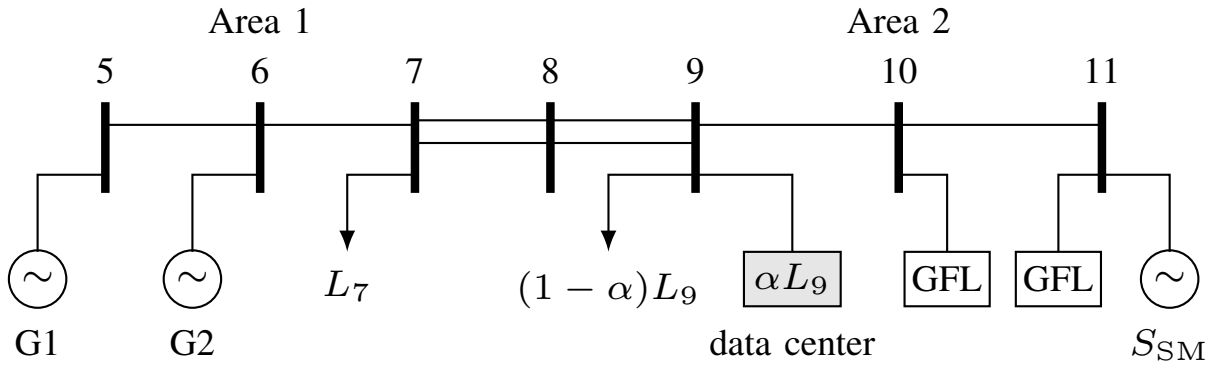

The network is that of Kundur's two-area system \cite{kundur1994} (Fig.~\ref{fig:one}, without the terminal buses 1 to 4), which was designed for the study of oscillations. Area~1 has two 900~MVA machines.
In area~2, one synchronous machine of $S_\mathrm{SM}$ and two GFL plants of 700~MVA supply the 1,400~MW load at bus~9. The machine's output is 250~MW at 300~MVA and in proportion otherwise, and the GFL plant at bus~3 (behind bus~11) takes the rest. The machine supplies reactive power up to a power factor of 0.9 at its rating, and the GFL plant at bus~3 supplies the rest of the reactive power at the bus. The tie flow is near zero.
Data centers take a share $\alpha$ of the active load at bus~9 at unity power factor. The load flow does not depend on $\alpha$. The other load is constant impedance unless stated. The machines have $X''=0.25$~pu, static exciters ($K_A=200$), and stabilizers.

Three grids are used. The \emph{base} grid has $S_\mathrm{SM}=300$~MVA, 18~\% of the generation capacity of area~2, and the original tie of 220~km. The \emph{strong} grid has 400~MVA, 22~\%. The \emph{weak} grid has 300~MVA and a tie of 440~km, and the 150~MVAr capacitor bank at bus~9 is a damped (C-type) bank
of the same size. It has almost no loss at 60~Hz and is close to a resistance of 0.3~pu (on 100~MVA) at high frequency.

\subsection{Inverters and loads, with current limiters}
\emph{GFL plants.} Each is NREL's averaged GFL inverter \cite{kenyon2021} with its inner current loops, an LCL filter, a synchronous-frame phase-locked loop (PLL), and the plant control of \cite{ghimire2026}. The filter is part of the network, and the converter behind its current loop is a current source. All settings are NREL's published ones, with a PLL bandwidth of 11.8~Hz. The total current is limited to 1.2~pu. Above the limit, both current references are scaled down together. Section~\ref{sec:gfl} varies the speed of the PLL.

\emph{GFM inverter.} It is an averaged droop-controlled voltage source \cite{rocabert2012} behind 15~\% reactance with $P$--$f$ droop (5~\%), $Q$--$V$ droop, and a slow voltage control. Above 1.1~pu of filtered current, a virtual impedance current limiter lowers the source voltage and holds the current \cite{paquette2015}.

\emph{Data centers.} In the theory, they draw constant power without delay. In the simulations, they are active rectifiers with the dc voltage control of \cite[Sec.~8.6]{yazdani2010}, whose current reference is
\begin{equation}
  i^*=\frac{1+K(1-e)+z}{v_f},\qquad \dot z=K_I(1-e),
\end{equation}
where $e$ is the squared dc voltage, the dc link stores $T_h$ seconds of rated power, $v_f$ has the lag $T_\mathrm{ff}$, and the current has the lag $T_c$. The reference data center of this paper, called \emph{DC-F}, has $T_h=20$~ms, a dc voltage loop of 10~Hz, $T_\mathrm{ff}=5$~ms, and
$T_c=1$~ms. For a faster hold, all time constants are scaled together. The
current is limited to 1.2~pu. With $T_\mathrm{ff}=0.25$~ms, the hold is fast against the network.

\subsection{Programs and methods}
The same case files are used in the phasor program PhaST and in the EMT program PhastEMT \cite{phastemt}. The matrices of the EMT equations come from the program itself, with lines as $\pi$ sections and all currents and voltages of inductances and
capacitances as states. This network model reproduces the load flow, the steady state, and the fault response of a published EMT benchmark of the WSCC 9-bus system (supplement). For the study of $\varepsilon$, the rows of the network states, of the stator equations, and of the filters of the GFL plants are multiplied by $\varepsilon$. Both programs integrate with the trapezoidal rule at a fixed step, chosen to resolve the fastest time constant of the data centers (supplement). The case files and the EMT matrices, with a list of every state, are posted with this paper as ancillary files. Frequencies are those of the rotating frame, so a mode at $f$ appears in the phase quantities at $60\pm f$. Damping is given as a ratio in percent. Real eigenvalues are in 1/s.

Phasor modes and runs above roughly 10~Hz are outside the intended range of phasor models. They are shown for comparison only (Section~\ref{sec:trust}).

\section{The Network Alone}
\label{sec:netw}
\subsection{One equation, two limits}
The phasor model describes the slow dynamics with the network settled, the network alone describes the fast dynamics with the slower states frozen, and the EMT model has both. Near the SIB, the two are no longer separate in speed, and the subsynchronous oscillation comes from their interaction.

Table~\ref{tab:one} gives, for a load without delay, the SIB and the limits of the network alone, with the slower states held fixed, and of the complete EMT model. A limit is the first share $\alpha$ of the bus load, in percent, where at least one eigenvalue has a positive real part. At the SIB, a single real eigenvalue of the network alone passes through zero and becomes positive. The other limits come from complex pairs and are given with their frequency. For the EMT model, the shares where the subsynchronous oscillation and the network resonance become unstable are given separately, and the smaller one is its limit. ``SIB first'' means that the network alone is stable up to the SIB.

\begin{table}[!t]
\caption{Limits with a load without delay}
\label{tab:one}\centering\footnotesize\setlength{\tabcolsep}{2.5pt}
\begin{tabular}{@{}lcccc@{}}\toprule
 & SIB & Network & \multicolumn{2}{c}{Complete EMT model (\%, Hz)}\\
Grid & (\%) & alone (\%, Hz) & subsynchronous & resonance\\\midrule
Base & 72.1 & 58.2, 385 & 51.5, 20.8 & 56.9, 291\\
Strong & 79.3 & 58.3, 385 & 57.6, 22.0 & 57.8, 298\\
Weak, plain bank & 59.9 & SIB first & 49.7, 16.8 & 59.6, 290\\
Weak, damped bank & 59.9 & SIB first & 53.3, 15.1 & 62.0, 702\\
240-bus, case A & 63.4 & 53.0, 1,680 & 19.0, 18.9 & 53.0, 1,680\\
240-bus, case B & 55.3 & 53.0, 1,680 & 31.8, 14.7 & 53.0, 1,680\\\bottomrule
\end{tabular}
\end{table}

Which limit of the network alone comes first depends on the grid. In the base and the strong grid, a resonance of the network comes first, well before the SIB. In the weak grid, the real eigenvalue of the SIB reaches zero first, with the plain bank by only 0.2 points. In the 240-bus system, the first is a resonance above 1~kHz, in which the filters of the GFL plants take part.

No limit of the network alone in Table~\ref{tab:one} lies below 50~\%, as Proposition~\ref{pr:bound} requires with a resistive load at the bus. The complete EMT model loses its stability earlier in all six cases, through the slower states. The phasor model of the two-area grids is stable up to the SIB and shows no other limit. Losses in the transmission lines give little help. With the resistance of every line made three times as large, the SIB falls by two to three points, and the first EMT limit rises by five points in the base grid and not at all in the strong grid (supplement). The damping has to be at the load bus, where the negative resistance is.

\section{The SIB Becomes a Hopf Oscillation}
\label{sec:hopf}
\subsection{From the SIB to the real network}
\begin{figure}[!t]\centering\includegraphics[width=\columnwidth]{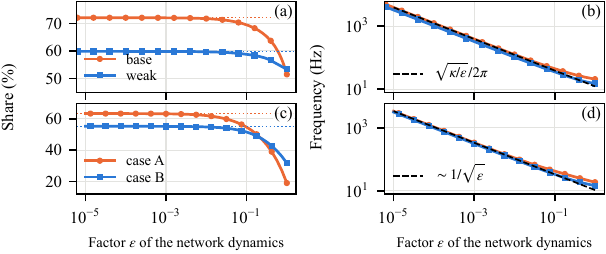}
\vspace{-4mm}\caption{Hopf bifurcation against $\varepsilon$. (a), (b) Two-area system. (c), (d) 240-bus system}\label{fig:eps}\end{figure}

Now the slower states take part. In the base and the weak grid, the phasor model is stable up to the SIB, with $\kappa>0$ and $a<0$ (supplement). In the weak grid, the network alone is also stable up to the SIB, so this is case (b) of Proposition~\ref{pr:hopf}. A Hopf bifurcation then lies just before the SIB for small $\varepsilon$. In the base grid, the network resonance comes first for small $\varepsilon$ (case (a)), and the same Hopf bifurcation follows next to the SIB. Fig.~\ref{fig:eps}(a) and (b) follow it from the SIB (left, dotted) to the EMT model ($\varepsilon=1$), with \eqref{eq:hopf} for the base grid. For very small $\varepsilon$, the computed point agrees with \eqref{eq:hopf} in the share and in the frequency. This shows that the computed point is the singular Hopf bifurcation of Proposition~\ref{pr:hopf}. Numerically, the curve goes on without a break to the real network. There, the Hopf bifurcation of the base grid is an oscillation at 20.8~Hz, 21 points before the SIB. At this end, \eqref{eq:hopf} still gives the right side of the SIB and the right order of the frequency, but it puts the point too early.

\begin{figure}[!t]\centering\includegraphics[width=0.85\columnwidth]{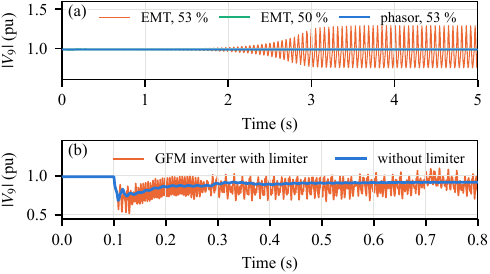}
\vspace{-1mm}\caption{Voltage at bus~9 of the base grid. (a) Shunt pulse. (b) Lasting reactive load, with a GFM inverter}\label{fig:tim}\end{figure}

Fig.~\ref{fig:tim}(a) shows the same in time, for DC-F with $T_\mathrm{ff}=0.25$~ms and all current limiters, after a small shunt pulse. Below the EMT limit, the EMT runs settle. Just beyond it, an oscillation grows into a sustained swing of about 0.5~pu peak to peak at 19~Hz, while the phasor runs settle at the same shares. In the strong grid, the EMT run ends in a swing at the frequency of the network resonance.

\subsection{Modal analysis}
The participation factors separate the two forms. The resonance is a mode of the network, which has more than 99~\% of it together with the stators. The subsynchronous oscillation is an interaction of the GFL plants with the network. In the base grid, the PLLs, the network with the filters, the plant controls, and the power controls have comparable parts in it, and the machines only a small one. With a weaker network, the power controls take over a part of the role of the PLLs. The oscillation is well damped without data centers, and the load takes this damping away. In the base grid, the lowest damping ratio falls from 25~\% without data centers to 10~\% at a share of 40~\%.

\subsection{PLL of the GFL plants}
\label{sec:gfl}
The PLL of the GFL plants moves the EMT limit but not the SIB. A PLL twice as fast as NREL's halves the subsynchronous limit of the weak grid and lowers that of the base grid to 3~\%. With a PLL four times as fast, both are unstable without any data center. Slower PLLs bring the limit closer to the SIB, but not beyond it. In the base grid, the network resonance is then first. Lower PLL gains are a known remedy for such converters in weak ac systems \cite{zhou2014}.

The synchronous capacity of area~2 moves both, but not equally. From 200 to 600~MVA, the SIB rises by 27 points and the first EMT limit only by 11, because the network resonance becomes the first limit. More synchronous capacity thus widens the gap between the phasor and the EMT model. The long tie with the damped bank shows the same trend, except that the phasor model is itself unstable before the SIB at 200~MVA (supplement).

\section{Type of the Hopf Bifurcations}
\label{sec:type}
The coefficient $a_1$ was computed with \eqref{eq:a1} from the complete equations of the two-area EMT model with the load without delay and without limiters, with the amplitude of the voltage at the load bus as $r$. Periodic orbits computed directly from the equations give the same coefficients (supplement). The plant voltage controls of NREL's model have integrators that settle in 10~minutes to hours, while a swing grows or decays within seconds. They are therefore held at their load flow values, and the types in this paper are those of this model. In the full model, with the integrators free, the type is supercritical in all four grids (supplement).

Table~\ref{tab:lya} gives the Hopf bifurcation point, the slope $\sigma'$ in 1/s per unit of $\alpha$, and $a_1$ in 1/s per pu$^2$, from \eqref{eq:a1} and from EMT runs. In the base and the strong grid, $a_1$ is positive, so the Hopf bifurcation is subcritical. In the weak grid, with either bank, $a_1$ is negative, so it is supercritical.

\begin{table}[!t]
\caption{Type of the first Hopf bifurcation}
\label{tab:lya}\centering\footnotesize\setlength{\tabcolsep}{2.5pt}
\begin{tabular}{@{}lcccc@{}}\toprule
 & Hopf point & $\sigma'$ & $a_1$ & $a_1$ from EMT\\\midrule
Base & 51.5 \%, 20.8 Hz & 141 & $+5.1$ & $+3.8$\\
Strong & 57.6 \%, 22.0 Hz & 156 & $+21.1$ & $+20.1$\\
Weak, plain bank & 49.7 \%, 16.8 Hz & 162 & $-18.0$ & $-21.7$\\
Weak, damped bank & 53.3 \%, 15.1 Hz & 199 & $-11.2$ & $-10.0$\\\bottomrule
\end{tabular}
\end{table}

\begin{figure}[!t]\vspace{2mm}\centering\includegraphics[width=\columnwidth]{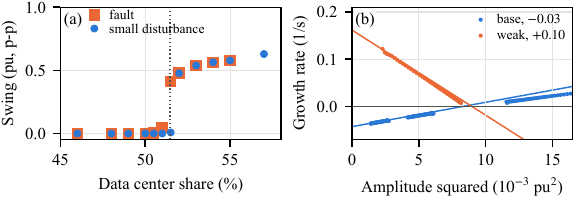}
\vspace{-4mm}\caption{(a) Swing of $|V_9|$ in the base grid with current limiters. (b) Growth rate against the square of the amplitude}\label{fig:typ}\end{figure}

\emph{Test in EMT.} By \eqref{eq:nf}, the growth rate $\dot r/r$ is a straight line against $r^2$ with the slope $a_1$. EMT runs with a fast hold ($T_\mathrm{ff}=0.1$~ms, and 0.5~ms in the strong grid) were started by short faults of different size near the Hopf bifurcation point. The slopes agree with this $a_1$ in sign in all four cases, and in size within about a quarter. Fig.~\ref{fig:typ}(b) shows EMT (dots) and \eqref{eq:nf} (lines) for the base grid just below the bifurcation and for the weak grid with the plain bank just beyond it. In the base grid, the theory gives a threshold of 0.091~pu at this share. In EMT, a swing of 0.079~pu dies out, and one of 0.107~pu grows. In the weak grid with the plain bank, the swing settles at the amplitude of the periodic orbits.

A supercritical bifurcation does not mean a small or a safe swing because of global dynamics. In the weak grid, less than one point beyond the bifurcation, the swing breaks into large bursts with the plain bank, and the branch of stable swings turns back with the damped bank. Just below the bifurcation with the damped bank, a small swing dies out in EMT, but a larger one grows and breaks up. The type also depends on the PLL. In this grid, a PLL only about 7~\% slower than NREL's makes the bifurcation subcritical, although it moves it closer to the SIB (supplement).

\section{Current Limiters}
\label{sec:lim}
Current limits that are not reached at the operating point do not move the Hopf bifurcation or the SIB. They shape the dynamics beyond it.

\emph{Swing beyond the Hopf bifurcation.} Fig.~\ref{fig:typ}(a) shows the swing of the base grid in EMT with a fast hold and all current limiters, after a small disturbance and after a fault. The dotted line is the Hopf bifurcation of the load without delay. Before it, all runs settle. At the bifurcation, only the fault starts a sustained swing within the 8~s of the run, and just beyond it, both disturbances lead to the same swing of about 0.5~pu peak to peak. The swing is thus large as soon as it appears.

The weak grid has its limit at 53.5~\% with this load. After the small disturbance, it settles nearly up to this limit. After the fault, bursts of 1 to 3~pu come and go from 50~\% on. A large disturbance can thus start a large swing more than three points before the Hopf bifurcation, although the bifurcation itself is supercritical. In the strong grid, the swing first has the frequency of the network resonance, and farther out that of the subsynchronous oscillation.

\emph{GFL plants.} At 50 and 60~\% of DC-F in the base grid, the EMT model is stable, and all runs after a fault settle without reaching the current limit.

\emph{GFM inverter.} The base grid with 75~\% of DC-F is just beyond its limit. A GFM inverter of 140~MVA at bus~9 makes it well damped, and all runs after faults settle, with and without its current limiter. A lasting reactive load is different (Fig.~\ref{fig:tim}(b)). Without the limiter, the system settles. With the limiter, a fast swing starts once the limiter holds the inverter at its maximum current. The inverter is then no longer a voltage source for the fast network. The support of GFM inverters in \eqref{eq:sib} and \eqref{eq:res} therefore counts only up to their current limit, and the margin has to be checked for the state after the disturbance.

\section{240-Bus System}
\label{sec:wecc}
The reduced 240-bus model of the Western Interconnection \cite{yuan2020} is used in the version of the 2021 IEEE-NASPI oscillation source location
contest. It has 243 buses, 105 synchronous machines, and 37 inverter-based plants. The loads other than the data centers are constant impedance. The Colorado region (buses 7001 and 7002) has 9.6~GW of load. The data centers are a share of the load at
the two 345~kV buses. In case~A, the coal and gas units of the region (12.8~GVA) become GFL plants of the same rating, with the controls and the limit of 1.2~pu of Section~\ref{sec:models}, and
machines of 1.2~GVA remain. In case~B, one more unit of 0.5~GVA is replaced. The limits come from \eqref{eq:multi} at the two load buses.

With loads without delay, the 240-bus system behaves like the two-area system (Table~\ref{tab:one}). The EMT model loses its stability through a subsynchronous oscillation far below the SIB, in case~A at less than a third of the SIB share. The phasor model has no unstable mode up to the SIB. The network resonance comes later than the oscillation.

Fig.~\ref{fig:eps}(c) and (d) follow the Hopf bifurcation of the subsynchronous form without a break from the SIB to the EMT model. Its frequency follows $1/\sqrt\varepsilon$ for small $\varepsilon$, as \eqref{eq:hopf} says.

With the reference data center DC-F, whose hold is slower, the EMT limits are nearly the same (Table~\ref{tab:gfm}). In EMT runs after a fault, the voltage settles below the limit. Beyond it, the voltage swings at the frequency of the unstable mode, while the phasor runs settle. Voltage sources at the two load buses may lower the limit. In case~A, 500~MVA of them do, and 1,000~MVA raise it (supplement).

\section{How Far Can the Phasor Model Be Trusted?}
\label{sec:trust}
\begin{figure}[!t]\centering\includegraphics[width=\columnwidth]{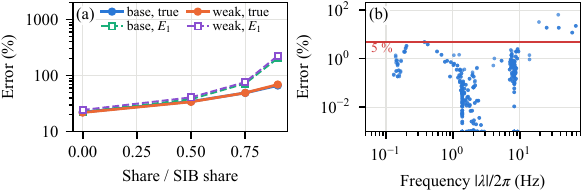}
\vspace{-4mm}\caption{Error of the eigenvalues of the phasor model. (a) Two-area system. (b) 240-bus system, case~A}\label{fig:trust}\end{figure}

The phasor modes ($\varepsilon=0$) were compared one by one with the EMT modes ($\varepsilon=1$), and the estimate $E_1$ of \eqref{eq:err} was computed from the phasor model. In the 240-bus system, the error of the eigenvalue is at most about 5~\% from 0.1 to 10~Hz and becomes large above it (Fig.~\ref{fig:trust}(b), shares of 0 and 50~\%, red line at 5~\%). $E_1$ follows the true error well, except for the critical mode, where it is too high. A mode with $E_1$ above 10~\% should not be trusted.

In the two-area system, the critical mode has the largest error. This mode is near 20~Hz, and its error grows from 22~\% without data centers to nearly 70~\% close to the SIB (Fig.~\ref{fig:trust}(a), filled circles, with $E_1$ as open squares), while all other modes stay at about 5~\% or less. Close to the SIB, the phasor model even gives this mode a high damping when it is already unstable in EMT.

The rule of thumb of 10~Hz thus holds here for all modes but those that the load drives. Close to the SIB, \eqref{eq:trust} shows what is left for the critical mode. At 0.9 of the SIB share, $|\mu|/2\pi$ is 6 to 12~Hz, where $\mu$ is the slowest eigenvalue of the network alone. With an error of 20~\% as the border, the phasor model is then good only to 1 to 3~Hz for this mode. With a slower hold, the critical mode itself falls to 6 to 10~Hz (Section~\ref{sec:speed}), so 10~Hz is no general border.

The phasor model thus gives the right SIB, but the wrong dynamics near it.

\section{The SIB of the EMT Model}
\label{sec:emtsib}
An EMT model is also a system of differential and algebraic equations. At a bus where only inductances, resistances, and a load without delay meet, the voltage is algebraic, and the limit of \eqref{eq:one} for $s\to\infty$ is the SIB of this model, $g=G$ \cite{henriquez2024}. With the capacitance at bus~9 of the base grid replaced by a constant reactive current, the determinant of the algebraic part of the full EMT model changes its sign at 50~\%. 

The capacitance $C$ now plays the role of the network dynamics in the phasor model. With it, the SIB becomes a Hopf bifurcation, the network resonance. With half of the capacitance at bus~9, the first instability is still the subsynchronous one. From about a third of it down, the resonance comes first. As the capacitance goes to zero, its limit falls toward 50~\% and its frequency rises to several kilohertz, as \eqref{eq:bus} describes for one bus. The phasor SIB, $|S|=|Y(\jw\omega_0)|\,V^2$, neglects the $L$ and $C$ of the network and turns into the subsynchronous form. The EMT SIB, $|S|=G\,V^2$, neglects the capacitance at the bus and the delay of the load and turns into the resonance.

Beyond an SIB, the model without the neglected element is unstable at a finite rate. In a test with one bus without capacitance, a load solved within the time step loses the voltage after nearly the same time, less than 2~ms, for every step. A load that uses the voltage of the last step, as is common, gives results that change with the step, from a bounded swing to a loss of the voltage. Such a dependence on the step is the sign of an SIB in the EMT model, and the remedy is to model the filter capacitor and the delay of the converter. A real load bus has both. Then \eqref{eq:res} holds, with the resistive load $G$ as the lower bound of Proposition~\ref{pr:bound}.

\section{Sensitivities and Modeling Assumptions}
The SIB depends only on the voltage sources and the network, with the filters of the GFL plants. A change of any one parameter by 10~\% moves the SIB and the EMT limit by less than four points. The time scale of the PLL, the filter capacitor and the droop of the GFL plants, and the synchronous capacity have the largest effect on the EMT limit (supplement).

\subsection{Parametric robustness study}
\label{sec:rand}
\begin{figure}[!t]\centering\includegraphics[width=\columnwidth]{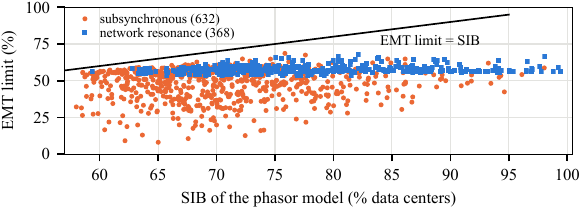}
\vspace{-3mm}\caption{EMT limit against the SIB in the parametric study}\label{fig:mc}\end{figure}

The hypothesis was tested on 1,000 two-area systems with a load without delay and random synchronous capacity, tie length, line resistance, capacitor bank, and speed of the PLL (ranges in the supplement). In all 1,000 systems, the EMT limit is below the SIB, at 72~\% of the SIB share in the median, and the phasor model shows no instability before the SIB (Fig.~\ref{fig:mc}). The first instability is subsynchronous in about two thirds of the systems and a network resonance in the others. Every system also has a subsynchronous Hopf bifurcation below the SIB. Followed back to small $\varepsilon$, it ends at the SIB in every one of them, from just above in one and from below in the others. The subsynchronous oscillation of the EMT model is thus the Hopf bifurcation that starts at the SIB in all systems of this study.

The same 1,000 systems were studied again with different settings at the two GFL plants. The PLL and eleven other control parameters of each plant were drawn independently, between half and twice NREL's values. The EMT limit is again below the SIB in all systems, at 74~\% of the SIB share in the median. The settings do not move the SIB, but they matter for the EMT limit. In a few systems, the EMT model loses its stability with almost no data center load.

Another study of 1,000 systems used the DC-F model of the data centers with a random speed of the hold, without and with a GFM inverter at bus~9. The speed of the hold decides whether the SIB is a warning. With $T_\mathrm{ff}$ below 3~ms, all but one of the 578 systems with an SIB lose their stability below it. With slower holds, about two thirds do. The GFM inverter removes the SIB in about nine of ten systems, but more than half of these still lose their stability in EMT. An SIB is thus a reliable warning here for loads with a fast hold, but its absence is no guarantee.

\subsection{Speed of the hold}
\label{sec:speed}
Real data centers have a hold with finite speed. Table~\ref{tab:hold} gives the first EMT limit with all time constants of the data center in proportion to $T_\mathrm{ff}$. Up to 2~ms, the limit is within four points of that of the load without delay. With slower holds, the frequency falls, and the limit rises and passes the SIB in the base and the strong grid. In the weak grid and in the 240-bus system, it stays below the SIB even with the slower hold of DC-F. The hypothesis of this paper is for loads that hold their power within about 3~ms.

\begin{table}[!t]
\caption{First EMT limit (\% and Hz) against the speed of the hold}
\label{tab:hold}\centering\footnotesize\setlength{\tabcolsep}{3.5pt}
\begin{tabular}{@{}lccc@{}}\toprule
$T_\mathrm{ff}$ (ms) & Base (SIB 72.1) & Strong (79.3) & Weak (59.9)\\\midrule
0.25 & 51.5, 20.8 & 54.0, 296 & 53.5, 15.1\\
1 & 51.0, 20.6 & 56.7, 21.7 & 53.2, 14.8\\
2 & 52.6, 19.7 & 57.9, 20.7 & 54.2, 13.0\\
3 & 59.1, 18.4 & 64.2, 19.4 & 54.8, 10.8\\
5 (DC-F) & 74.4, 10.0 & 84.5, 9.9 & 54.0, 8.5\\
10 & 74.5, 6.2 & 83.4, 6.0 & 54.4, 6.3\\\bottomrule
\end{tabular}
\end{table}

\subsection{Measured and exemplar load profiles}
\label{sec:replay}
Analysis of 24 hours of archived load of a data center of about 22~MW from a utility, at 30 samples per second, showed that the data center holds its power within 0.2~\% while it serves inference. This is consistent with the constant power model. In a second record, of a data center of about 18~MW, the active power does not follow the small changes of the voltage magnitude that come from the grid up to 1~Hz (supplement). PMU records support no conclusion above about 5~Hz.

\begin{figure}[!t]
\centering
\includegraphics[width=\columnwidth]{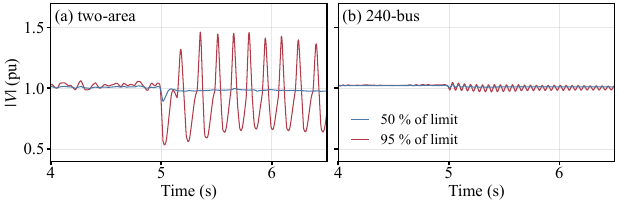}
\vspace{-7mm}\caption{Voltage at the data center bus with a training profile. (a) Weak two-area grid. (b) 240-bus system, case~A}
\label{fig:replay}
\end{figure}

The records were replayed as the power reference of DC-F in the two-area system, at 50 and 95~\% of the EMT limit, with no content added above their bandwidth. Inference hardly moves the bus voltage even at 95~\%. Training, with its repeated power swings, makes the voltage swing between about 0.8 and 1.3~pu, mostly at the frequency of the subsynchronous mode. Fig.~\ref{fig:replay} shows PNNL's exemplar training profile \cite{dml}, which has larger steps, in the weak two-area grid and in case~A of the 240-bus system. At 50~\% of the limit, the voltage settles between the steps. At 95~\%, the peaks take the load of the two-area grid into the unstable range, and the voltage ends in large swings. In the 240-bus system, the swing after the first step, the only one run, decays slowly. A power factor below one makes the limits much lower: at 0.95, that of the base grid falls from 74.4 to 49.5~\%.

\subsection{Other load, line model, and batteries}
\label{sec:bess}
The model of the rest of the load is the largest uncertainty of all limits. A reactance in front of it or motors lower the resonance limit (supplement). A load with a current of constant magnitude acts as half constant impedance and half constant power. With such a load as the rest, every limit $L$ for a load without delay becomes $2L-100$~\%. In the base grid, the SIB falls from 72.1 to 44.2~\% and the EMT limit from 51.5 to 2.9~\%. The order of the limits stays the same. Dividing the lines into more $\pi$ sections hardly changes the limits. A charging GFL battery that holds its power fast is one more constant power load: each megawatt of it takes away one megawatt of data centers, and somewhat less than half with the usual lags. A GFM battery adds to $Y$ up to its current limit.

\subsection{One GFM plant in place of a GFL plant}
\label{sec:gfm}
Future IBR installations near large data centers may employ grid-forming controls. Each GFL plant was replaced in turn by a droop GFM inverter of the same rating and dispatch, and the other plants were kept as GFL (Table~\ref{tab:gfm}). Blank entries indicate cases not evaluated. A GFM plant is a voltage source at fast times, so it adds to $Y$ and moves the SIB. In the two-area system, one GFM plant of the two moves the SIB beyond 100~\% or removes it, and the reference data center DC-F is then stable at any share. In case~A of the 240-bus system, a GFM plant at any of the four units raises the limit of DC-F, the more the larger the unit. In case~B, it does the opposite: the SIB moves up by 30 points, but the limit of DC-F falls from 29.8 to 17.0~\%. The load without delay keeps the network resonance, and its limit can even fall, as in the strong grid, so a GFM plant does not remove the need to check a fast hold (Section~\ref{sec:speed}).

\begin{table}[!t]
\caption{Limits (\% of the bus load) with one GFM plant}
\label{tab:gfm}\centering\footnotesize\setlength{\tabcolsep}{3pt}
\begin{tabular}{@{}llccc@{}}\toprule
System & GFM plant & SIB & DC-F & No delay\\\midrule
Base & none & 72.1 & 74.4 & 51.5\\
 & bus 3 & 121 & $>$100 & 58.4\\
 & bus 4 & none & $>$100 & 53.0\\
Strong & none & 79.3 & 84.5 & 57.6\\
 & bus 3 & 123 & $>$100 & 58.4\\
 & bus 4 & none & $>$100 & 52.6\\
Weak & none & 59.9 & 54.0 & 53.3\\
 & bus 3 & 101 & $>$100 & 62.0\\
 & bus 4 & none & $>$100 & 62.0\\\midrule
240-bus A & none & 63.4 & 18.0 & 19.0\\
 & 7031 G, 6.3 GVA & none & $>$100 & \\
 & 7031 C, 3.1 GVA & none & $>$100 & \\
 & 7032 C, 1.8 GVA & 130 & 52.0 & \\
 & 7032 G, 1.5 GVA & 117 & 39.5 & \\
240-bus B & none & 55.3 & 29.8 & 31.8\\
 & 7032 G, 1.5 GVA & 85.2 & 17.0 & \\\bottomrule
\end{tabular}
\end{table}

\section{Discussion}
\subsection{Use in planning}
The results suggest three steps. First, compute the static limit \eqref{eq:sib} from the voltage sources alone, with GFM inverters counted only up to their current limits. A load that comes near it needs an EMT study. With a load without delay, the EMT limit was at 72~\% of the SIB share in the median of the parametric study and at less than a third of it in case~A of the 240-bus system, so the SIB gives no safe margin by itself. Second, obtain the resonance limit from a frequency scan at the load bus with \eqref{eq:res}, with the filters of the inverters in $Y$. Third, study the subsynchronous form with EMT models of the GFL plants, with their PLLs, and of the data centers.

Several mitigation measures were effective, although none was universally effective, so each has to be checked in EMT. A GFM plant in place of a GFL plant removed the limit of the reference data center (DC-F) or raised it in most cases, and lowered it in one. A hold with a lag of 5~ms or more moves the limit past the SIB in the base and the strong grid, but hardly changes it in the weak grid. Slower PLLs of nearby GFL plants raise the limit of the subsynchronous form, and a damped capacitor bank that of the resonance.

The 23~Hz oscillation recorded in Texas \cite{fan2026} lies near the band of the subsynchronous form found here (15 to 22~Hz in the main cases). It is attributed to the load's own dc voltage control in a strong grid, so it is not claimed to be an event of the kind studied here.

\subsection{Limits of the study}
The theory is for the neighborhood of an equilibrium. The parametric studies vary the parameters of one network structure. Proposition~\ref{pr:hopf} is for small $\varepsilon$, and its continuation to the real network is a numerical result for the systems studied. The data centers and the GFL plants are averaged models, each an aggregate of many units with the same settings. The GFL plants have one model, NREL's, with one PLL structure, and the limits depend on its settings. The data center models were not checked against measured responses of real data centers. All limits are for constant impedance in the rest of the load, unless stated. Unbalanced conditions were not studied. The
lines have no frequency-dependent resistance. The Lyapunov coefficients are for the two-area system without limiters. The swings with limiters were only simulated. These runs have no surge arresters, saturation, or protection, so a large swing shows that the operating point is lost, not what a real system would do next.

\section{Conclusion}
An SIB of a phasor model with constant power loads is a warning about the EMT model, not a stability limit. One equation in the network admittance gives the SIB and the network resonances. With the network dynamics put back, the SIB becomes a Hopf bifurcation point under the conditions of Proposition~\ref{pr:hopf}. In the two-area and in the 240-bus system, the subsynchronous oscillation of the EMT model, at 15 to 22~Hz and well before the SIB, is the numerical continuation of this singular Hopf bifurcation that originates at the SIB. Network resonances at higher frequency are a second form. In the parametric studies, the EMT model lost its stability below the SIB in all systems with a load without delay and in all but one with a hold faster than 3~ms. Slower holds can be stable beyond the SIB in the stronger grids. A GFM inverter at the load bus removed the SIB far more often than the instability. The first Hopf bifurcation of the two-area system is, with the slow integrators held, subcritical in the stronger grids and supercritical in the weak grid, and EMT runs confirm the coefficients. Even in the weak grid, a fault can start a large swing before the bifurcation. Below 10~Hz, the phasor model is good to about 5~\% in these grids, but not for the critical mode.

Future work should use measured responses of real data centers, above all the speed of their power hold and their ride-through, and check the results on large systems with detailed converter, load, and line models. Control designs that raise these limits are also needed.

\section*{Acknowledgment}
Claude AI and ChatGPT were used in language editing, phrasing, and improving clarity throughout the paper, in writing the scripts for the simulations and analyses of Sections IV to XI, and in developing and checking the proofs of Propositions 1 to 5. The author reviewed and verified all content and takes full responsibility for it. The author is a developer of the software PhaST and PhastEMT, which are used for the simulations and analysis in this paper.

\end{document}

\begin{center}
{\large\bfseries Supplement to ``From Singularity Induced Bifurcations to Subsynchronous Oscillations in Power Systems With Large Data Center Loads''}\\[4pt]
{\large Models, Parameters, Equations, and Cases}\\[8pt]
Vaithianathan ``Mani'' Venkatasubramanian\\
Washington State University, Pullman, WA, USA, and Phasor Informatics LLC (e-mail: mani@wsu.edu)
\end{center}

\section{Purpose and conventions}
This supplement gives the models, parameters, and equations of every case in the paper, so that the results can be reproduced. The case files and matrices of Section~\ref{s:cases} are posted with it as ancillary files. Equation and section numbers of the form (P$n$) and Section P-$n$ refer to the paper.

\emph{Programs.} The phasor runs and matrices are from PhaST and the EMT runs and matrices from PhastEMT \cite{phastemt}, both from the same case files in PSS/E format (raw and dyr). Both programs integrate with the trapezoidal rule at a fixed step. In PhastEMT, the network is solved in a frame that rotates at $\omega_0=2\pi\cdot60$~rad/s, with every inductance and capacitance of the network and the stator currents of the machines as states. All lines are $\pi$ sections.

\emph{Units.} Network quantities are in per unit on 100~MVA. Machine and converter quantities are in per unit on their own rating. Frequencies of modes are those of the rotating frame. A mode at $f$ appears in the phase quantities at $60\pm f$~Hz.

\emph{Share.} The share $\alpha$, the bifurcation parameter of the propositions, is the part of the 1,400~MW at bus~9 (two-area system) or of the load at the two 345~kV buses of the Colorado region (240-bus system) that is data centers. The load flow does not depend on $\alpha$: the data centers draw the active power that the other load gives up.

\emph{Time steps.} Table~\ref{tab:steps} lists the steps of the time simulations. They are set by the data center model, not by the network. The fastest time constant of DC-F is its current lag $T_c=T_\mathrm{ff}/5$, 1~ms at the base speed ($k_s=1$) and down to 5~$\mu$s in the runs that stand in for the load without delay (the check of the Lyapunov coefficients uses $k_s=0.02$, and 0.1 in the strong grid). The question of the paper is how such a lag compares with the network, so the integration has to resolve it. The trapezoidal rule is A-stable, and a step longer than the lag would not make a run fail. It would leave the fast mode of the lag undamped, alternating in sign from step to step, and the run would show a hold that is neither the one modeled nor one without delay. Every run therefore has at least about two steps per $T_c$, and most have four to ten. With $T_c=50~\mu$s and a step of $1/96{,}000$~s, for example, the trapezoidal rule gives the decay of the lag over one step within 0.1~\%. The runs with the sudden reactive load use $T_c=50~\mu$s. With DC-F at the base speed, the 240-bus system runs at $1/9{,}600$~s, a usual step for EMT studies. The run of Fig.~P3(a) at 53~\% gives the same swing, 0.538~pu at 18.7~Hz, with steps of $1/96{,}000$ and $1/192{,}000$~s.

\begin{table}[h]\centering\caption{Time steps}\label{tab:steps}\small
\begin{tabular}{@{}ll@{}}\toprule
Run & Step (s)\\\midrule
EMT, two-area system, $T_\mathrm{ff}\ge1$~ms & $1/19{,}200$\\
EMT, check of the Lyapunov coefficients & $1/192{,}000$\\
EMT, two-area system, $T_\mathrm{ff}<1$~ms (Fig.~P3(a), Section P-VII) & $1/96{,}000$\\
EMT, 240-bus system & $1/9{,}600$\\
Phasor runs shown for comparison & $1/9{,}600$ to $1/38{,}400$\\
One bus without capacitance (Section P-X) & 1 to 100~$\mu$s\\\bottomrule
\end{tabular}
\end{table}

\section{Theory: assumptions and proofs}
\label{sec:proofs}
This section restates the propositions of the paper with their assumptions and gives the proofs in full, each followed by what it means and an example from the systems of the paper.

\subsection{Setting and assumptions}
The model is (P1),
\begin{equation}
  \dot x=f(x,y,\alpha),\qquad \varepsilon\,(M\dot y+N\dot x)=g(x,y,\alpha),
  \label{s:eps}
\end{equation}
with $x\in\mathbb R^{n_x}$ the slower states and $y\in\mathbb R^{n_y}$ the currents and voltages of the network in the rotating frame, including the stator currents. The equilibrium $(x_0(\alpha),y_0(\alpha))$ does not depend on $\varepsilon$. Partial derivatives are taken at the equilibrium. The linearization is
\begin{equation}
  \lambda\,\delta x=f_x\delta x+f_y\delta y,\qquad \varepsilon\lambda\,(M\delta y+N\delta x)=g_x\delta x+g_y\delta y .
  \label{s:lin}
\end{equation}
\begin{itemize}
\item[(A1)] $f$ and $g$ are three times continuously differentiable, and so is the equilibrium branch $(x_0(\alpha),y_0(\alpha))$. Network variables without inductance or capacitance, such as the voltage of a bus without capacitance, are eliminated first, so that $y$ holds only the variables whose rows $\varepsilon$ scales. Where such variables have a nonsingular Jacobian block in their own equations, the implicit function theorem does this (index one). At buses 1 to 4 of the two-area system, where only inductive branches meet, this block is zero (index two). There the sum of the branch currents is zero, so one branch current is dependent, and the voltage follows from the branch equations. Both are eliminated in closed form. On the remaining rows, $M$ is real and nonsingular. It need not be definite: in the matrices posted with this supplement, it is symmetric with eigenvalues of both signs. The term $N\dot x$ comes only from the stator equations of the machines, through their rotor fluxes and rotor angles. The converters add no such term.
\item[(A2)] (\emph{Simple singularity.}) At $\alpha=\alpha_\mathrm s$, the pencil $(g_y,M)$ has the eigenvalue 0 with algebraic multiplicity one: there are $v\ne0$ and $w\ne0$ with $g_yv=0$, $w^Tg_y=0$, and $w^TMv\ne0$, normalized to $w^TMv=1$.
\item[(A3)] (\emph{Transversality of the singularity.}) $\mu'=w^T\,\frac{\mathrm d g_y}{\mathrm d\alpha}\,v\ne0$, oriented so that $\mu'>0$. Then the eigenvalue of $M^{-1}g_y$ through zero is $\mu(\alpha)=\mu'(\alpha-\alpha_\mathrm s)+O((\alpha-\alpha_\mathrm s)^2)$.
\item[(A4)] (\emph{Coupling.}) $\kappa=-w^Tg_xf_yv\ne0$.
\item[(A5)] (\emph{The other fast modes.}) At $\alpha_\mathrm s$, no other eigenvalue of $M^{-1}g_y$ lies on the imaginary axis. If all of them have negative real parts there, the network alone is stable for $\alpha$ just below $\alpha_\mathrm s$. This is a local statement. It does not exclude an earlier instability of the network alone, which needs its own assumption or computation.
\item[(A6)] (\emph{The other slow modes.}) For $\alpha<\alpha_\mathrm s$ near $\alpha_\mathrm s$, the phasor model is stable, and its eigenvalues other than the one that passes through infinity at $\alpha_\mathrm s$ stay away from the imaginary axis. A common rotation of all angles leaves the model unchanged and gives an eigenvalue at zero for every $\alpha$ and $\varepsilon$. It is removed by measuring the angles from one of them, and it is not counted here or below.
\end{itemize}
(A2) to (A4) are the conditions under which a singularity of $g_y$ is a singularity induced bifurcation: one eigenvalue of $A_\mathrm s=f_x-f_yg_y^{-1}g_x$ passes through infinity as $\alpha$ crosses $\alpha_\mathrm s$ \cite{venkat1995}. A singular $g_y$ alone does not give this. If $\kappa=0$, the eigenvalue need not diverge, and the singularity is degenerate.

\emph{The reduced inverse $H$.} Let $P=I-Mv\,w^T$ and $K=\{y:\ w^TMy=0\}$. $P$ projects onto the range of $g_y$ along $Mv$ (because $w^TP=0$ and $PMv=0$). By (A2), $g_y$ maps $K$ one to one onto the range of $P$. $H$ is the inverse of this map, extended by $HMv=0$:
\begin{equation}
  g_yH=P,\qquad Hg_y=I-v\,w^TM,\qquad w^TMH=0,\qquad HMv=0 .
  \label{s:H}
\end{equation}
With $b=w^TNf_yv$ and $c=w^Tg_x\,(f_x-f_yHg_x)\,f_yv$, the coefficient of Proposition 4 is $a=b+c/\kappa$.

\subsection{Proposition 1: one equation for one load}
\emph{Statement.} Let one load draw $S$ without delay at a bus with the voltage $v$, let $Y(z)$ be the admittance of the rest of the network at that bus in phase quantities (voltage sources short-circuited, current sources open, other load at the bus included), and let the network be balanced with $X''_d=X''_q$ for the machines. Let $s$ be such that the internal equations of the rest of the network, with the voltage at the load bus given, are nonsingular at both $\varepsilon s\pm\jw\omega_0$. Then $s$ is an eigenvalue of the network alone (slower states fixed) if and only if $Y(\varepsilon s+\jw\omega_0)\,Y(\varepsilon s-\jw\omega_0)=g^2$, $g=|S|/V^2$.

\emph{Proof.} The load couples two frequencies that are $2\omega_0$ apart in phase quantities, as converters do \cite{rygg2016}. Let $v(t)$ be the voltage at the load bus in the rotating frame, a complex number, and let the network time derivative be scaled by $\varepsilon$. A balanced network of real elements with $X''_d=X''_q$ acts on complex rotating-frame quantities as the operator $Y(\varepsilon\tfrac{\mathrm d}{\mathrm dt}+\jw\omega_0)$, and on their conjugates as $Y(\varepsilon\tfrac{\mathrm d}{\mathrm dt}-\jw\omega_0)$, because $Y(z^*)=Y(z)^*$. The load current is $S^*/v^*$, so its deviation is $\delta i=-S^*\delta v^*/(v^*)^2$. A constant rotation of the frame makes $S^*/(v^*)^2$ real and equal to $g$, so that $\delta i=-g\,\delta v^*$. The current balance at the bus and its conjugate are
\[
  Y\big(\varepsilon\tfrac{\mathrm d}{\mathrm dt}+\jw\omega_0\big)\,\delta v=g\,\delta v^*,\qquad Y\big(\varepsilon\tfrac{\mathrm d}{\mathrm dt}-\jw\omega_0\big)\,\delta v^*=g\,\delta v .
\]
The pair $(\delta v,\delta v^*)$ is an invertible linear transformation of the real pair $(\mathrm{Re}\,\delta v,\mathrm{Im}\,\delta v)$, so a mode $e^{st}$ of the real system has components $(\mathcal V,\bar{\mathcal V})e^{st}$ in it, where $\bar{\mathcal V}$ equals $\mathcal V^*$ only for real $s$. Inserting them gives $Y(\varepsilon s+\jw\omega_0)\mathcal V=g\bar{\mathcal V}$ and $Y(\varepsilon s-\jw\omega_0)\bar{\mathcal V}=g\mathcal V$, which have a nonzero solution if and only if $Y(\varepsilon s+\jw\omega_0)Y(\varepsilon s-\jw\omega_0)=g^2$. If $\mathcal V=\bar{\mathcal V}=0$, the nonsingular internal equations give zero for all other variables, so this is not a mode. $\square$

\emph{Exceptional frequencies.} Let $A_\mathrm n(z)$ be the matrix of the internal equations with the voltage at the load bus given. Eliminating the internal variables (Schur complement) gives the characteristic determinant of the network alone, up to a constant factor, as
\[
  \det A_\mathrm n(\varepsilon s+\jw\omega_0)\,\det A_\mathrm n(\varepsilon s-\jw\omega_0)\,\big[Y(\varepsilon s+\jw\omega_0)\,Y(\varepsilon s-\jw\omega_0)-g^2\big].
\]
A solution of the equation at which both values of $Y$ are finite is therefore always an eigenvalue. The converse can fail where $A_\mathrm n$ is singular. This happens at the poles of $Y$, and also at internal modes that do not appear in $Y$, because they do not move the voltage or the current at the load bus or cancel in $Y$. A finite $Y$ alone does not exclude such hidden modes. These frequencies are examined with the full matrices of the network. The same holds for several loads and (P9): it applies where the internal equations that give $Z(s)$ are nonsingular, and all other eigenvalues are found from the full matrices. $\square$

\emph{What it means.} The current of a constant power load follows the conjugate of the voltage, $\delta i=-g\,\delta v^*$ in the turned frame. Along the real axis of this frame, the load acts as a negative conductance $-g$, and along the imaginary axis as a positive conductance $g$. It couples the two side frequencies $\omega_0\pm\Omega$ of a swing in the rotating frame, which is why the product of two admittances appears. $\varepsilon$ enters only through the argument, so one function $Y$ gives the phasor limit ($\varepsilon\to0$: $s$ drops out and only $Y(\pm\jw\omega_0)$ counts) and the EMT limits ($\varepsilon=1$).

\emph{Example.} A source behind $0.025+\jw0.25$~pu feeding 1~pu of load with a capacitor of 0.1~pu at the bus: the equation gives the resonance at a share of 52.5~\% (formula (P10)), and the eigenvalues of the circuit give 52.5~\% at 384~Hz. In the base grid, every eigenvalue below 8~kHz at a share of 60~\% satisfies the equation except a few modes without voltage at bus~9 (Section P-IV).

\emph{One bus, formula (P10).} Let a source behind $R+\jw X$ ($L=X/\omega_0$) feed a bus with a capacitor $C$ ($B=\omega_0C$) and a resistive load $G$, and take $\varepsilon=1$. Then $Y(z)=G+zC+1/(R+zL)$. For a mode $s=\jw\Omega$ the two arguments are $\jw\omega_\pm$ with $\omega_\pm=\Omega\pm\omega_0$, both positive for $\Omega>\omega_0$. If $R\ll\omega_\pm L$, then $1/(R+\jw\omega L)=R/(\omega^2L^2)-\jw/(\omega L)+O(R^2/(\omega L)^3)$, and
\[
  Y(\jw\omega_\pm)\approx G_\pm+\jw x_\pm,\qquad G_\pm=G+\frac{R}{\omega_\pm^2L^2},\qquad x_\pm=\omega_\pm C-\frac{1}{\omega_\pm L}.
\]
If further $\omega_0\ll\Omega$, then $G_+\approx G_-\approx G'=G+RC/L$ near $\Omega^2\approx1/(LC)$. The product is $G'^2-x_+x_-+\jw G'(x_++x_-)$, which is real and positive only if $x_++x_-=0$. That is $2\Omega C=\frac{2\Omega}{L(\Omega^2-\omega_0^2)}$, so $\Omega^2=1/(LC)+\omega_0^2$, and then $1/(\omega_+L)=\omega_-C$, so $x_+=-x_-=2\omega_0C=2B$ exactly. The limit is $g^2=G'^2+4B^2$, which is (P10). Both approximations hold when $R\ll\Omega L$ and $(\omega_0/\Omega)^2\approx\omega_0^2LC=XB\ll1$, that is a small capacitor and a line with small losses. In the example, $XB=0.025$ and $R/(\Omega L)=0.016$.

\subsection{Proposition 2: a lower bound}
\emph{Statement.} Let the network without the load be passive and asymptotically stable, both with the load bus open and with its voltage held, so that its internal equations are nonsingular in the closed right half plane. Let $\mathrm{Re}\,Y(\jw\omega)\ge G>0$ for all real $\omega$, with $Y$ rational. By the first assumption, $Y$ has no poles in the closed right half plane. Then for $g<G$ the network alone has no eigenvalue with $\mathrm{Re}\,s\ge0$ that moves the load bus, for every $\varepsilon>0$, so it is asymptotically stable, and the SIB is at $g\ge G$. Passivity alone would not give the stability of the modes that do not move the load bus. They are those of the network without the load, which is assumed stable.

\emph{Proof.} A passive rational admittance is positive real, so its only possible pole at infinity is simple with a nonnegative coefficient: $Y(z)=Cz+Y_1(z)$ with $C\ge0$ and $Y_1$ rational and bounded in the closed right half plane (it has no poles there). On the imaginary axis $\mathrm{Re}\,Y_1=\mathrm{Re}\,Y\ge G$. $\mathrm{Re}\,Y_1-G$ is a bounded harmonic function in the open right half plane, continuous up to the boundary and nonnegative there, so it is nonnegative inside (Poisson representation of a bounded harmonic function in a half plane). Since $\mathrm{Re}\,Cz\ge0$ for $\mathrm{Re}\,z\ge0$, $\mathrm{Re}\,Y(z)\ge\mathrm{Re}\,Y_1(z)\ge G$ there. A polynomial bound alone would not do: $Y=G-z^2$ has $\mathrm{Re}\,Y(\jw\omega)\ge G$ but $\mathrm{Re}\,Y<G$ on the positive real axis, and it is not passive. For $\mathrm{Re}\,s\ge0$ and $\varepsilon>0$, both arguments $\varepsilon s\pm\jw\omega_0$ have nonnegative real parts, so $|Y(\varepsilon s\pm\jw\omega_0)|\ge G$, and the product has modulus at least $G^2>g^2$. Equation (P5) has no root there. The SIB is the root at $s=0$, where the product is $|Y(\jw\omega_0)|^2\ge(\mathrm{Re}\,Y(\jw\omega_0))^2\ge G^2$, so it needs $g\ge G$. $\square$

\emph{What it means.} In its most harmful direction, the load is a negative conductance of size $g$. A network that has at least the conductance $G$ at every frequency, and therefore in the whole right half plane, cannot be made unstable by a smaller negative conductance, whatever its inductances and capacitances do. The bound holds for the real network and does not need a small $\varepsilon$. It concerns the network alone with the slower states fixed.

\emph{Several loads.} With several constant power loads, as in the 240-bus system, let $Y$ be the admittance matrix at their buses, and let the Hermitian part of $Y(\jw\omega)$ minus $\mathrm{diag}(G_k)$ be positive semidefinite at all frequencies. The assumptions on internal stability and regularity are those of Proposition 2, for all load buses together. The loads have $g_k<G_k$ and act on the conjugate voltages, so at every frequency the sum over both side frequencies of the power absorbed by the network exceeds the power that the loads can supply. The same argument in the closed right half plane then excludes eigenvalues with $\mathrm{Re}\,s\ge0$. If the rest of the load at each bus is resistive and the share $\alpha$ is the same, this again gives 50~\%. Like Proposition 2, this bound is for the network alone, with the slower states fixed.

\emph{Example.} In the base grid, the resistive load at bus~9 at the resonance limit of the network alone is 6.0~pu, and $g$ there is 8.4~pu. The bound $g\ge G$ is met, and the resonance is at 58.2~\%. With a resistive rest, $G$ is at least $(1-\alpha)$ times the conductance of the whole load, so no limit of the network alone lies below $\alpha=50$~\%. All resonance limits of Table P-I are at 53 to 62~\%.

\subsection{Proposition 3: beyond the SIB}
\emph{Statement.} Let the load bus have a shunt capacitance $C>0$ (so that $|Y(z)|\ge C|z|-\mathrm{const}$ for large $|z|$), let $Y$ have no poles on the ray $z=x+\jw\omega_0$, $x\ge0$, and let $g>|Y(\jw\omega_0)|$ (beyond the SIB). Then the network alone, with the slower states fixed and the load without delay, has a positive real eigenvalue for every $\varepsilon>0$.

\emph{Proof.} For real $s\ge0$, $Y(\varepsilon s-\jw\omega_0)=Y(\varepsilon s+\jw\omega_0)^*$, so the left side of (P5) is $F(s)=|Y(\varepsilon s+\jw\omega_0)|^2$, a real continuous function on $[0,\infty)$. $F(0)<g^2$ by assumption, and $F(s)\to\infty$ as $s\to\infty$ because of the capacitance. By the intermediate value theorem, $F(s^*)=g^2$ for some $s^*>0$, and by Proposition 1 and the determinant given after its proof, $s^*$ is an eigenvalue. $\square$

\emph{Scope and limitations of Proposition 3.} The result is about the network alone with the slower states frozen and with a load that holds its power without delay. It does not by itself say what the complete EMT model with converter controls does. That needs Proposition 4 and the numbers of the paper. Within that scope, it gives a real unstable mode beyond the SIB without any small parameter. That is a local instability. Whether every nearby trajectory leads to a voltage collapse is a nonlinear question, not treated here. Close to the SIB, $F(s)\approx|Y|^2+2\varepsilon s\,c$ with $c=\mathrm{Re}[Y'(\jw\omega_0)Y^*(\jw\omega_0)]$, which gives (P8) when $c>0$. In the base grid, its error is 2~\% one point beyond the SIB and 11~\% five points beyond.

\emph{Example.} In the base grid, the network alone with the load without delay has a real eigenvalue of 8.8~1/s one point beyond the SIB, 46~1/s five points beyond, and 206~1/s at a share of 90~\%. In the weak grid with the damped bank, it is 35~1/s at 65~\%, 73~1/s at 70~\%, and 167~1/s at 80~\%. A pair of eigenvalues of the network alone grows faster there, 350~1/s at 698~Hz at 65~\% and 2,124~1/s at 564~Hz at 80~\%.

\subsection{Proposition 4: the SIB and the Hopf bifurcation}
Singular Hopf bifurcations were introduced in \cite{baer1986} for systems with one slow and one fast variable, and their stability is treated in \cite{yang2004}. That an SIB is the limit of Hopf bifurcations when the neglected fast dynamics are put back is the result of \cite{venkat1994}, and power system models with an SIB are treated in \cite{marszalek2005}. Case (b) is this result for the model (\ref{s:eps}) with several slow and fast states, the mass matrix $M$, and the term $N\dot x$. Case (a) rests on the separation of slow and fast eigenvalues \cite{kokotovic1986}. The proofs are given in full.

\emph{Statement.}
\begin{itemize}
\item[(a)] Assume (A1), and let the network alone lose stability at a point $\alpha_\mathrm r<\alpha_\mathrm s$ where $g_y$ is nonsingular, by one simple pair $\mu_\mathrm r=\pm\jw\Omega$ of $M^{-1}g_y$ that crosses with nonzero speed. Then the full model (\ref{s:eps}) has, for small $\varepsilon$, a pair crossing at $\alpha_\mathrm r+O(\varepsilon)$ with the frequency $\Omega/\varepsilon+O(1)$. If, on an interval $[\alpha_0,\alpha_\mathrm r]$, $g_y$ is nonsingular, the phasor model is stable, the network alone is stable for $\alpha_0\le\alpha<\alpha_\mathrm r$, and all other eigenvalues of $M^{-1}g_y$ have negative real parts at $\alpha_\mathrm r$, then this pair is the first to cross for $\alpha\ge\alpha_0$.
\item[(b)] Assume (A1) to (A4) and $\kappa>0$. Then there is a neighborhood $U$ of $\alpha_\mathrm s$, independent of $\varepsilon$, such that for small $\varepsilon$ the two critical eigenvalues of Lemma 1 below cross the imaginary axis exactly once in $U$. They cross as a simple complex conjugate pair, at
\[
  \alpha_\mathrm H=\alpha_\mathrm s+\varepsilon\,\frac{a}{\mu'}+O(\varepsilon^{3/2}),\qquad
  \omega_\mathrm H=\sqrt{\frac{\kappa}{\varepsilon}}+O(1),
\]
with $\mathrm d\,\mathrm{Re}\,\lambda/\mathrm d\alpha=\mu'/(2\varepsilon)\,(1+O(\varepsilon^{1/2}))>0$. If, in addition, all other eigenvalues in (A5) have negative real parts and (A6) holds, the full model is stable in $U$ for $\alpha<\alpha_\mathrm H$, and no other eigenvalue crosses in $U$. These conditions are local. They do not exclude an instability at a smaller $\alpha$ outside $U$, which needs stability on the whole path, as in (a), or a continuation. If a resonance of the network alone comes first, the pair still crosses near $\alpha_\mathrm s$, but case (a) gives the limit for small $\varepsilon$. The Hopf bifurcation point lies before the SIB if $a<0$ and after it if $a>0$. If $a=0$, $\alpha_\mathrm H=\alpha_\mathrm s+O(\varepsilon^{3/2})$, and its side is decided by higher-order terms.
\item[(c)] Assume (A1) to (A4) and $\kappa<0$. Then the phasor model has a positive real eigenvalue for $\alpha$ just below $\alpha_\mathrm s$, so (A6) cannot hold. If the phasor model is stable at a smaller $\alpha$ and $g_y$ is nonsingular from there to the SIB, it must have lost its stability in between.
\end{itemize}

\emph{Lemma 1 (count of the eigenvalues near the SIB).} Assume (A1) to (A4). Let $\nu_2,\dots,\nu_{n_y}$ be the eigenvalues of $M^{-1}g_y$ at $\alpha_\mathrm s$ other than the simple zero. At $\alpha_\mathrm s$ and $\varepsilon=0$, (\ref{s:lin}) has $n_x-1$ finite eigenvalues $\lambda^0_1,\dots,\lambda^0_{n_x-1}$. They are the limits of the phasor eigenvalues that do not pass through infinity. For every small $\rho>0$, there are a neighborhood $U$ of $\alpha_\mathrm s$ and an $\varepsilon_0>0$ such that, for all $\alpha$ in $U$ and $0<\varepsilon<\varepsilon_0$, the $n_x+n_y$ eigenvalues of (\ref{s:lin}), counted with their multiplicity, are
\begin{itemize}
\item $n_y-1$ fast ones, with $\varepsilon\lambda$ within $\rho$ of the $\nu_i$,
\item $n_x-1$ slow ones, with $\lambda$ within $\rho$ of the $\lambda^0_j$, and
\item two critical ones, with $|\lambda|>1/\rho$ and $|\varepsilon\lambda|<\rho$.
\end{itemize}
The two critical eigenvalues thus satisfy $|\lambda|\to\infty$ and $|\varepsilon\lambda|\to0$ in the joint limit $(\alpha,\varepsilon)\to(\alpha_\mathrm s,0)$, not for $\varepsilon\to0$ at a fixed $\alpha\ne\alpha_\mathrm s$. At such an $\alpha$ in $U$, they separate for $\varepsilon\to0$ into two real eigenvalues, a fast one near $\mu/\varepsilon$ and a slow one, the phasor eigenvalue near $\kappa/\mu$. They are a complex conjugate pair near the crossing of (b), but not in all of $U$.

\emph{Proof of Lemma 1.} The eigenvalues are the roots of the polynomial
\[
  D(\lambda,\alpha,\varepsilon)=\det\begin{pmatrix}\lambda I-f_x&-f_y\\ \varepsilon\lambda N-g_x&\varepsilon\lambda M-g_y\end{pmatrix},
\]
whose coefficients are continuous in $(\alpha,\varepsilon)$. Its leading term is $\varepsilon^{n_y}\det M\,\lambda^{n_x+n_y}$, so there are $n_x+n_y$ roots for $\varepsilon>0$. For the fast ones, set $\lambda=\nu/\varepsilon$ and multiply the first $n_x$ rows by $\varepsilon$:
\[
  \varepsilon^{n_x}D(\nu/\varepsilon,\alpha,\varepsilon)=\det\begin{pmatrix}\nu I-\varepsilon f_x&-\varepsilon f_y\\ \nu N-g_x&\nu M-g_y\end{pmatrix}.
\]
This polynomial in $\nu$ has the constant leading coefficient $\det M\ne0$. At $(\alpha_\mathrm s,0)$, it is
\[
  \nu^{n_x}\det(\nu M-g_y)=\det M\,\nu^{n_x+1}\prod_i(\nu-\nu_i).
\]
Its roots are continuous, so $n_y-1$ of them are near the $\nu_i$, and $n_x+1$ are near zero. For the slow ones, take $D(\lambda,\alpha_\mathrm s,0)$. For large $|\lambda|$, it equals
\[
  \det(\lambda I-f_x)\;\det\big(-g_y-g_x(\lambda I-f_x)^{-1}f_y\big).
\]
By (A2), $g_y$ has rank $n_y-1$, so its adjugate is a nonzero multiple of $v\,w^T$, and the second factor is $\vartheta\,\kappa/\lambda+O(\lambda^{-2})$ with $\vartheta\ne0$. With (A4), $D(\lambda,\alpha_\mathrm s,0)$ therefore has the degree $n_x-1$. The coefficients of the higher powers of $\lambda$ in $D(\lambda,\alpha,\varepsilon)$ tend to zero for $(\alpha,\varepsilon)\to(\alpha_\mathrm s,0)$. By Rouch\'e's theorem, $n_x-1$ roots are then near the $\lambda^0_j$, and all others leave every bounded set. At $\varepsilon=0$ and $\alpha\ne\alpha_\mathrm s$, the same argument shows that the $\lambda^0_j$ are the limits of the phasor eigenvalues other than the one that passes through infinity. The fast roots have $|\lambda|$ of the order $1/\varepsilon$ and are not among the slow ones. This leaves two roots, which have $|\varepsilon\lambda|\to0$ and $|\lambda|\to\infty$ for $(\alpha,\varepsilon)\to(\alpha_\mathrm s,0)$. $\square$

\emph{Proof of (b).} \emph{Matrices and vectors.} All Jacobians in (\ref{s:lin}) are those at the equilibrium for the share $\alpha$, not at the SIB. Since the eigenvalue $\mu(\alpha)$ of the pencil $(g_y,M)$ is simple, its vectors can be taken as smooth functions of $\alpha$ near $\alpha_\mathrm s$, with
\[
  g_yv=\mu Mv,\qquad w^Tg_y=\mu\,w^TM,\qquad w^TMv=1 .
\]
In this proof, $v$, $w$, $P$, $K$, and $H$ belong to the same $\alpha$. For $y\in K$, $w^Tg_yy=\mu\,w^TMy=0$, so $g_y$ still maps $K$ into the range of $P$, one to one near $\alpha_\mathrm s$, and (\ref{s:H}) holds as before. The numbers $\kappa$, $b$, $c$, and $\mu'$ are those at $\alpha_\mathrm s$. Their counterparts $\kappa_\alpha$, $b_\alpha$, and $c_\alpha$ at $\alpha$ differ from them by $O(|\alpha-\alpha_\mathrm s|)$.

\emph{Projected equations.} Split $\delta y=\eta v+\delta y_\perp$ with $\delta y_\perp\in K$, that is $w^TM\delta y_\perp=0$. Apply $P$ and $w^T$ to the second equation of (\ref{s:lin}). Because $PMv=0$ and $w^TP=0$,
\begin{align*}
  g_y\delta y_\perp&=-Pg_x\delta x+\varepsilon\lambda\,P(M\delta y_\perp+N\delta x),\\
  \varepsilon\lambda\,(\eta+w^TN\delta x)&=w^Tg_x\delta x+\mu\,\eta .
\end{align*}
With the vectors at $\alpha$, these equations are exact. With $v$, $w$, and $g_x$ at $\alpha_\mathrm s$ instead, remainders of the order $|\alpha-\alpha_\mathrm s|$ times $|\delta x|$ and $|\delta y|$ would appear. The leading terms below would be the same. The first equation of (\ref{s:lin}) is $\delta x=(\lambda I-f_x)^{-1}f_y\delta y$. Write $p=1/\lambda$ and $q=\varepsilon\lambda$, so that $pq=\varepsilon$. Then $(\lambda I-f_x)^{-1}=p\,(I-pf_x)^{-1}$, and the first projected equation is $\delta y_\perp=-Hg_x\delta x+q\,H(M\delta y_\perp+N\delta x)$. For small $|p|$ and $|q|$, these two equations have a unique solution for each $\eta$. It is zero for $\eta=0$, so $\eta\ne0$ for an eigenvector, and $\eta=1$ can be taken. The solution is analytic in $(p,q)$ and smooth in $\alpha$:
\[
  \delta y_\perp=-p\,Hg_xf_yv+O(|p|(|p|+|q|)),\qquad \delta x=p\,f_yv+p^2(f_x-f_yHg_x)f_yv+O(|p|^2(|p|+|q|)) .
\]
Inserting it into the second projected equation gives one scalar equation for the two critical eigenvalues of Lemma 1:
\begin{equation}
  q-\mu+\kappa_\alpha\,p+b_\alpha\,pq-c_\alpha\,p^2+r=0,\qquad |r|\le C\,|p|^2(|p|+|q|) .
  \label{s:scalar}
\end{equation}

\emph{The crossing.} Write $\varepsilon=\delta^2$, $\lambda=\Lambda/\delta$, and $\alpha=\alpha_\mathrm s+\delta^2\gamma$, with $\Lambda$ and $\gamma$ of order one. Then $p=\delta/\Lambda$, $q=\delta\Lambda$, and $\mu=\mu'\delta^2\gamma+O(\delta^4)$. The change of $\kappa_\alpha$, $b_\alpha$, and $c_\alpha$ with $\alpha$ is of the order $\delta^2$ and enters only in terms of the order $\delta^3$. Collecting powers of $\delta$:
\[
  \delta\Big(\Lambda+\frac{\kappa}{\Lambda}\Big)+\delta^2\Big(b-\mu'\gamma-\frac{c}{\Lambda^2}\Big)+O(\delta^3)=0 ,
\]
which is (P13) in the scaled variables. Divide by $\delta$ and call the left side $\Phi(\Lambda,\gamma,\delta)$. At $\delta=0$, $\Phi=\Lambda+\kappa/\Lambda$ has the roots $\Lambda_0=\pm\jw\sqrt\kappa$ for $\kappa>0$, and $\partial\Phi/\partial\Lambda=1-\kappa/\Lambda_0^2=2\ne0$. By the implicit function theorem there is a smooth root $\Lambda(\gamma,\delta)=\Lambda_0+\delta\Lambda_1(\gamma)+O(\delta^2)$ with $\Lambda_1=-\tfrac12\big(b-\mu'\gamma-c/\Lambda_0^2\big)=-\tfrac12\big(b-\mu'\gamma+c/\kappa\big)$, which is real. $\mathrm{Re}\,\Lambda=0$ to this order gives $\mu'\gamma=b+c/\kappa=a$, that is $\alpha_\mathrm H=\alpha_\mathrm s+\varepsilon a/\mu'$. The exact crossing exists: since $\mathrm{Re}\,\Lambda(\gamma,0)=0$, the function $R(\gamma,\delta)=\mathrm{Re}\,\Lambda(\gamma,\delta)/\delta$ is smooth with $R(\gamma,0)=\Lambda_1(\gamma)$ and $\partial R/\partial\gamma=\mu'/2\ne0$, so the implicit function theorem gives a root $\gamma(\delta)=a/\mu'+O(\delta)$, that is $\alpha_\mathrm H=\alpha_\mathrm s+\varepsilon a/\mu'+O(\varepsilon^{3/2})$. Further, $\partial\,\mathrm{Re}\,\Lambda/\partial\gamma=\delta\mu'/2+O(\delta^2)$, that is $\mathrm d\,\mathrm{Re}\,\lambda/\mathrm d\alpha=\mu'/(2\varepsilon)\,(1+O(\varepsilon^{1/2}))$ in the original variables. The imaginary part gives $\omega_\mathrm H=\sqrt{\kappa}/\delta+O(1)=\sqrt{\kappa/\varepsilon}+O(1)$. The pair is simple because the root of $\Phi$ is simple.

\emph{Only one crossing.} Let $\lambda=\jw\omega$, $\omega>0$, be one of the two critical eigenvalues for any $\alpha$ in $U$. It solves (\ref{s:scalar}). Then $p=-\jw/\omega$, $q=\jw\varepsilon\omega$, $pq=\varepsilon$, and $p^2=-1/\omega^2$. The imaginary part of (\ref{s:scalar}), multiplied by $\omega$, is $\varepsilon\omega^2=\kappa_\alpha+O(\omega^{-2}+\varepsilon)$, so $\omega$ is of the order $\varepsilon^{-1/2}$. The real part is $\mu=\varepsilon b_\alpha+c_\alpha/\omega^2+O(\varepsilon^{3/2})=O(\varepsilon)$, so $\alpha-\alpha_\mathrm s=O(\varepsilon)$, and then $\mu=\varepsilon a+O(\varepsilon^{3/2})$. Every crossing in $U$ therefore has $\gamma\to a/\mu'$ and $\Lambda\to\jw\sqrt\kappa$ as $\varepsilon\to0$. Near these values, the implicit function theorem gives only one solution, which is the crossing above. The two critical eigenvalues cannot pass through zero, because $|\lambda|>1/\rho$. Since $\mathrm{Re}\,\lambda$ of the conjugate pair grows with $\alpha$ at the crossing, both are in the left half plane for every $\alpha<\alpha_\mathrm H$ in $U$ and in the right half plane for every $\alpha>\alpha_\mathrm H$ in $U$, whether they are complex or real there.

\emph{The other eigenvalues.} By Lemma 1, all others are near $\nu_i/\varepsilon$ or $\lambda^0_j$. If the $\nu_i$ have negative real parts and (A6) holds, the $\lambda^0_j$ have negative real parts as well, and for a small $\rho$ all these eigenvalues stay in the left half plane for every $\alpha$ in $U$. The full model is then stable in $U$ below $\alpha_\mathrm H$, and no other eigenvalue crosses in $U$. The location of the crossing does not need these signs. With $\mu'>0$, $\alpha_\mathrm H<\alpha_\mathrm s$ for small $\varepsilon$ if $a<0$, and $\alpha_\mathrm H>\alpha_\mathrm s$ if $a>0$.

\emph{Spectral and nonlinear Hopf bifurcation.} The result is a simple pair of the linearization that crosses the imaginary axis with nonzero speed (a spectral Hopf bifurcation point). A nondegenerate Hopf bifurcation of the nonlinear model follows when the critical pair is the only part of the spectrum on the imaginary axis and the first Lyapunov coefficient is not zero \cite{kuznetsov2004}, that is $a_1\ne0$ (Section~\ref{sec:lyap}). The first condition holds when all other eigenvalues have negative real parts, as in (b) with (A5) and (A6). The second is checked numerically at $\varepsilon=1$, with the slow integrators held and for the full model (Section~\ref{s:meth}). $\square$

\emph{Proof of (c).} At $\varepsilon=0$, the projected equation reads $-\mu+\kappa/\lambda+O(\lambda^{-2})=0$, so the eigenvalue of $A_\mathrm s$ that diverges is $\lambda=\kappa/\mu+O(1)$. Below the SIB, $\mu<0$, so $\lambda\to+\infty$ if $\kappa<0$ and $\lambda\to-\infty$ if $\kappa>0$ as $\alpha\uparrow\alpha_\mathrm s$. For $\kappa<0$, the phasor model therefore has a positive real eigenvalue just below the SIB. $\square$

\emph{Proof of (a).} Where $g_y$ is nonsingular, the eigenvalues of (\ref{s:lin}) satisfy $\varepsilon\lambda\to\mu_i$ for the fast ones and $\lambda\to\lambda_j(A_\mathrm s)$ for the slow ones as $\varepsilon\to0$, uniformly for $\alpha$ in compact sets, by the continuity of the eigenvalues \cite{kokotovic1986}. The error is $O(\varepsilon)$ for a simple eigenvalue. Multiple eigenvalues may need semisimplicity for this rate, but only the limits are used for them below. The scaled pair $\varepsilon\lambda=\mu_\mathrm r+O(\varepsilon)$ is a smooth function of $(\alpha,\varepsilon)$ near $(\alpha_\mathrm r,0)$. Since $\mathrm{Re}\,\mu_\mathrm r$ crosses zero with nonzero speed, the implicit function theorem gives a crossing at $\alpha_\mathrm r+O(\varepsilon)$, with $\mathrm{Im}\,\lambda=\Omega/\varepsilon+O(1)$. For the second claim, the other eigenvalues of $M^{-1}g_y$ have negative real parts at $\alpha_\mathrm r$ by assumption. By continuity, there is an $\eta>0$ with $\alpha_\mathrm r+\eta<\alpha_\mathrm s$ such that, on the compact interval $I=[\alpha_0,\alpha_\mathrm r+\eta]$, $g_y$ is nonsingular, and the eigenvalues of $A_\mathrm s$ and those of $M^{-1}g_y$ other than the pair have real parts at most $-c<0$. Stability before $\alpha_\mathrm r$ alone would not give this, because another mode could reach the imaginary axis at $\alpha_\mathrm r$ itself. The limits above hold uniformly on $I$. So for small $\varepsilon$, the slow eigenvalues have real parts at most $-c/2$ and the other fast ones at most $-c/(2\varepsilon)$. Near $\alpha_\mathrm r$, $\mathrm{Re}\,\varepsilon\lambda$ of the pair is monotone in $\alpha$ by the nonzero crossing speed, and away from $\alpha_\mathrm r$ it is at most $-c$. Hence the pair is the first to cross. $\square$

\emph{What it means.} Near the SIB, the network alone has a slow real mode $\mu/\varepsilon$ in the weakly supported direction $v$. The slower states react to the voltage in this direction with the stiffness $\kappa$, and the network stores energy in it with the small mass $\varepsilon$. Together they form an oscillator of frequency $\sqrt{\kappa/\varepsilon}$, which is the high-frequency counterpart of the eigenvalue that passes through infinity in the phasor model. Whether it becomes unstable just before or just after the SIB depends on the sign of $a$, which collects the damping that the slower states and the term $N\dot x$ add to this oscillator. The proposition establishes a crossing of the imaginary axis, that is a Hopf bifurcation point of the linearization. Whether it is a nondegenerate Hopf bifurcation of the nonlinear model, and of which type, depends on the first Lyapunov coefficient (Section~\ref{sec:lyap}). The proposition is for small $\varepsilon$. The continuation of the point to $\varepsilon=1$ is a numerical result for the systems of the paper.

\emph{Example.} In the base grid, $\kappa=5{,}957$, $\mu'=866$, and $a/\mu'=-0.325$, so the Hopf bifurcation point lies just before the SIB at 72.0935~\%. At $\varepsilon=10^{-4}$, the computed point is 72.0903~\% at 1,229~Hz and the formula gives 72.0903~\% and 1,228~Hz. At $\varepsilon=10^{-2}$, the computed point is 71.78~\% at 125.2~Hz and the formula gives 71.77~\% and 122.8~Hz. At $\varepsilon=10^{-1}$, it is 69.52~\% at 44.3~Hz against 68.84~\% and 38.8~Hz, and at $\varepsilon=1$, 51.47~\% at 20.8~Hz against 39.6~\% and 12.3~Hz. In the weak grid with the damped bank, $\kappa=4{,}102$, $\mu'=663$, and $a/\mu'=-0.150$, the SIB is at 59.8542~\%, and the computed point at $\varepsilon=10^{-2}$ is 59.71~\% at 103.3~Hz against 59.70~\% and 101.9~Hz. In the 240-bus system, the computed Hopf bifurcation points at $\varepsilon\le10^{-4}$ give $\varepsilon\omega_\mathrm H^2$ constant to 0.1~\%, so $\kappa\approx4.47\times10^3$ (case A) and $3.92\times10^3$ (case B), and $(\alpha_\mathrm s-\alpha_\mathrm H)/\varepsilon\approx1.41$ and 0.40, so $a/\mu'<0$, and the Hopf bifurcation point lies just before the SIB. In both 240-bus cases and in the base and the strong grid, a resonance of the network alone comes before the SIB, so the pair of (b) is not the first to cross for small $\varepsilon$. At $\varepsilon=1$, its continuation is the first instability in all of these systems. The phasor model has no unstable mode up to 0.5 points below the SIB in either case. The continuations to $\varepsilon=1$ are numerical results and not part of the proposition.

\emph{Numerical check.} In the weak grid with either bank, the computed eigenvalues of the network alone are stable up to the SIB. All eigenvalues of the full matrices were computed there for $\varepsilon$ from $10^{-2}$ to $10^{-6}$ at shares on both sides of the SIB. Only the pair of (b) crosses. All other eigenvalues stay in the left half plane. The slow ones agree with the finite phasor eigenvalues and the fast ones with those of the network alone divided by $\varepsilon$, to a relative difference of at most $4\times10^{-4}$ at $\varepsilon=10^{-2}$, which falls in proportion to $\varepsilon$. This is what Lemma 1 and case (b) say.

\subsection{Proposition 5: error of the phasor model}
\emph{Statement.} Let $\lambda$ be a simple finite eigenvalue of the phasor model with right vector $(p,q)$ and left vector $(u,m)$ of the pencil $\big(\begin{smallmatrix}I&0\\0&0\end{smallmatrix}\big),\big(\begin{smallmatrix}f_x&f_y\\g_x&g_y\end{smallmatrix}\big)$. Then (\ref{s:eps}) has an eigenvalue $\lambda+\varepsilon\lambda_1+O(\varepsilon^2)$ with $\lambda_1=-\lambda\,m^T(Mq+Np)/(u^Tp)$.

\emph{Proof.} Write (\ref{s:lin}) as $\lambda(E_0+\varepsilon E_1)z=Az$ with $E_0=\mathrm{diag}(I,0)$ and $E_1=\big(\begin{smallmatrix}0&0\\N&M\end{smallmatrix}\big)$. A simple eigenvalue of a regular pencil depends smoothly on $\varepsilon$. Differentiate $\lambda(\varepsilon)E(\varepsilon)z(\varepsilon)=Az(\varepsilon)$ at $\varepsilon=0$ and multiply from the left by $(u^T,m^T)$, which annihilates $A-\lambda E_0$: $\lambda'\,(u^Tp)+\lambda\,m^T(Np+Mq)=0$. Simplicity of $\lambda$ gives $u^Tp\ne0$. $\square$

\emph{Near the SIB.} For the critical eigenvalue, the scalar equation of the proof of Proposition 4 at small $\varepsilon$ is $\varepsilon\lambda-\mu+\kappa/\lambda\approx0$. With $\lambda_0=\kappa/\mu$ at $\varepsilon=0$, the first-order correction is $\lambda_1=\lambda_0^3/\kappa=\lambda_0^2/\mu$, so $E_1=|\lambda_1/\lambda_0|=|\lambda_0/\mu|$, which is (P15).

\emph{What it means.} The first-order correction is the sensitivity of a phasor mode to the derivative terms of the network that the phasor model drops. It depends on the size of $\lambda$, on how strongly the mode moves the network, and on $u^Tp$, that is on the conditioning of the mode. It is small for most slow modes and for modes that leave the network voltages alone, but a poorly conditioned slow mode can also be sensitive. For the critical mode, it grows without bound as $\mu\to0$. It is an estimate for small $\varepsilon$, not a bound on the error at $\varepsilon=1$.

\emph{Example.} In the 240-bus system, case A, modes from 0.1 to 10~Hz have errors of at most 5.2~\%, and for errors above 1~\% the ratio of $E_1$ to the true error is 1.0 in the median (Section P-IX).

\subsection{Type of the Hopf bifurcation}
\label{sec:lyap}
The coefficient $a_1$ of (P16) is the cubic coefficient of the Hopf normal form for the amplitude \cite{kuznetsov2004}. It has the sign of the first Lyapunov coefficient, and the paper calls it the Lyapunov coefficient. It is computed for the complete equations of the two-area system without limiters, with the integrators of the plant voltage controls held at their load flow values, because they settle in 10~minutes to hours and a swing grows within seconds (Section~\ref{s:meth}). The words subcritical and supercritical refer to this model, unless stated otherwise. In the full model, with these integrators free, $a_1$ is negative in all four grids, so the bifurcation is supercritical there. The coefficient with the integrators held was tested with PhastEMT simulations of the complete model, in which the integrators are free but hardly move within the seconds of a run. Its sign agrees with that of the growth rates observed over these short times in all four grids (Section P-VI and Section~\ref{s:meth}). These short runs do not test the Lyapunov coefficient of the full model, which characterizes the local asymptotic dynamics with all control states active. The coefficient describes small swings only. For $a_1>0$ and $\sigma'>0$, the amplitude $\sqrt{\sigma'(\alpha_\mathrm H-\alpha)/a_1}$ is that of the unstable periodic orbit to leading order, just below the Hopf bifurcation point. On the center manifold, that is for swings of the critical mode, a start outside this orbit grows. It is not a threshold for an arbitrary disturbance such as a fault, which also excites other modes and can reach limiters. That threshold was found by simulation (Section P-VII). Larger swings follow the branch of periodic orbits, which can turn back, as in the weak grid with the damped bank.

\section{Two-area system}\label{s:two}
\subsection{Network}
The network is that of Kundur's two-area system \cite{kundur1994} with 230~kV lines of $r=10^{-4}$, $x=10^{-3}$, and $b=1.75\cdot10^{-3}$~pu per km on 100~MVA, and step-up transformers of 15~\% reactance on 900~MVA without resistance (Table~\ref{tab:branch}). The tie between buses 7 and 9 has two circuits of 220~km in the base and strong grids and of 440~km in the weak grid.

\begin{table}[h]\centering\caption{Branches (per unit on 100 MVA; $b$ is the total charging of one circuit)}\label{tab:branch}\small
\begin{tabular}{@{}lcccc@{}}\toprule
Branch & Circuits & $r$ & $x$ & $b$\\\midrule
5--6 & 1 & 0.00250 & 0.02500 & 0.04375\\
6--7 & 1 & 0.00100 & 0.01000 & 0.01750\\
7--8 (base) & 2 & 0.01100 & 0.11000 & 0.19250\\
8--9 (base) & 2 & 0.01100 & 0.11000 & 0.19250\\
9--10 & 1 & 0.00100 & 0.01000 & 0.01750\\
10--11 & 1 & 0.00250 & 0.02500 & 0.04375\\
7--8 (weak) & 2 & 0.02200 & 0.22000 & 0.38500\\
8--9 (weak) & 2 & 0.02200 & 0.22000 & 0.38500\\
1--5, 2--6, 3--11, 4--10 (transformers) & 1 & 0 & 0.01667 & 0\\\bottomrule
\end{tabular}
\end{table}

\subsection{Operating point}
Area~1 has two machines of 900~MVA at buses 1 and 2. Area~2 has one machine of $S_\mathrm{SM}$ at bus~3 and two GFL plants of 700~MVA at buses 3 and 4. The machine at bus~3 produces 250~MW at 300~MVA (base and weak grids) and in proportion otherwise (333~MW at 400~MVA, strong grid), and the GFL plant at bus~3 produces the rest of 700~MW. The machine supplies reactive power up to a power factor of 0.9 at its rating ($0.436\,S_\mathrm{SM}$), and the GFL plant at bus~3 supplies the rest of the reactive power at bus~3. The bus voltages, and with them the SIBs and the limits of the network alone, do not depend on this split. The GFL plant at bus~4 produces 700~MW. The loads are 1,400~MW at bus~7 and 1,400~MW at bus~9. The load flow holds the voltages of buses 1 (slack), 2, 3, and 4 at 1.03, 1.01, 1.03, and 1.01~pu. The GFL plant at bus~4 holds the voltage of bus~4. The data center unit at bus~9 draws no reactive power. The shunt capacitors are 300~MVAr at bus~7 and 250~MVAr at bus~9 before netting (Kundur's system has 200 and 350~MVAr), and the reactive loads of the original system (100~MVAr each) are netted into them, which are 198.4~MVAr at bus~7 and 147.5~MVAr at bus~9 in the base and strong grids, and 200.6 and 149.6~MVAr in the weak grid. All loads other than the data centers are constant impedance unless stated. Tables~\ref{tab:gen} and~\ref{tab:bus} give the load flow, with $\alpha=50$~\% for the data centers (the unit D at bus~9).

\begin{table}[h]\centering\caption{Units: active and reactive power (MW, MVAr), rating (MVA), voltage (pu). Unit 1: synchronous machine, G: GFL plant, D: data centers at $\alpha=50$~\%}\label{tab:gen}\small
\begin{tabular}{@{}llcrrrr@{}}\toprule
Grid & Bus & Unit & $P$ & $Q$ & Rating & $V$\\\midrule
base & 1 & 1 & 767.7 & 161.8 & 900 & 1.0300\\
base & 2 & 1 & 700.0 & 139.0 & 900 & 1.0100\\
base & 3 & 1 & 250.0 & 130.8 & 300 & 1.0300\\
base & 3 & G & 450.0 & 16.8 & 700 & 1.0300\\
base & 4 & G & 700.0 & 144.4 & 700 & 1.0100\\
base & 9 & D & -700.0 & 0.0 & 700 & 0.9876\\
strong & 1 & 1 & 767.7 & 161.8 & 900 & 1.0300\\
strong & 2 & 1 & 700.0 & 139.0 & 900 & 1.0100\\
strong & 3 & 1 & 333.3 & 147.6 & 400 & 1.0300\\
strong & 3 & G & 366.7 & 0.0 & 700 & 1.0300\\
strong & 4 & G & 700.0 & 144.4 & 700 & 1.0100\\
strong & 9 & D & -700.0 & 0.0 & 700 & 0.9876\\
weak & 1 & 1 & 767.4 & 145.7 & 900 & 1.0300\\
weak & 2 & 1 & 700.0 & 100.5 & 900 & 1.0100\\
weak & 3 & 1 & 250.0 & 130.8 & 300 & 1.0300\\
weak & 3 & G & 450.0 & 2.4 & 700 & 1.0300\\
weak & 4 & G & 700.0 & 109.7 & 700 & 1.0100\\
weak & 9 & D & -700.0 & 0.0 & 700 & 0.9978\\\bottomrule
\end{tabular}
\end{table}

\begin{table}[h]\centering\caption{Bus voltages (pu) and angles (degrees)}\label{tab:bus}\small
\begin{tabular}{@{}rrcccccc@{}}\toprule
 & & \multicolumn{2}{c}{Base ($S_\mathrm{SM}=300$ MVA)} & \multicolumn{2}{c}{Strong (400 MVA)} & \multicolumn{2}{c}{Weak (300 MVA, 440 km)}\\
Bus & kV & $V$ & angle & $V$ & angle & $V$ & angle\\\midrule
1 & 20 & 1.0300 & 0.00 & 1.0300 & 0.00 & 1.0300 & 0.00\\
2 & 20 & 1.0100 & -11.29 & 1.0100 & -11.29 & 1.0100 & -11.23\\
3 & 20 & 1.0300 & -3.99 & 1.0300 & -3.99 & 1.0300 & -5.75\\
4 & 20 & 1.0100 & -13.65 & 1.0100 & -13.65 & 1.0100 & -15.38\\
5 & 230 & 1.0115 & -7.05 & 1.0115 & -7.05 & 1.0141 & -7.03\\
6 & 230 & 0.9938 & -17.96 & 0.9938 & -17.96 & 1.0001 & -17.86\\
7 & 230 & 0.9919 & -26.45 & 0.9919 & -26.45 & 1.0032 & -26.23\\
8 & 230 & 1.0002 & -27.52 & 1.0002 & -27.52 & 1.0442 & -28.39\\
9 & 230 & 0.9876 & -28.46 & 0.9876 & -28.46 & 0.9978 & -30.05\\
10 & 230 & 0.9929 & -20.33 & 0.9929 & -20.33 & 0.9986 & -22.02\\
11 & 230 & 1.0125 & -10.41 & 1.0125 & -10.41 & 1.0148 & -12.16\\\bottomrule
\end{tabular}
\end{table}

\subsection{Synchronous machines}
All machines are GENROU with $T'_{d0}=8$, $T''_{d0}=0.03$, $T'_{q0}=0.4$, $T''_{q0}=0.05$~s, $D=2$, $X_d=1.8$, $X_q=1.7$, $X'_d=0.3$, $X'_q=0.55$, $X''_d=X''_q=0.25$, $X_l=0.2$, $R_a=0.0025$~pu, no saturation, $H=6.5$~s in area~1 and $6.175$~s in area~2. The small damping $D$ stands for the governors, which are not modeled. Each machine has a static exciter SEXS ($T_A/T_B=1$, $T_B=1$~s, $K=200$, $T_E=0.01$~s, no limits) and a stabilizer IEEEST on speed ($T_1=0.05$, $T_2=0.02$, $T_3=3.0$, $T_4=5.4$, $T_5=T_6=10$~s, $K_S=20$, output limits $\pm0.1$~pu).

\subsection{Damped capacitor bank (weak grid)}
In the weak grid, the capacitor of 149.6~MVAr at bus~9 is replaced in the EMT model by a damped (C-type) bank with the same susceptance at 60~Hz: a series capacitor $C_0$ from bus~9 to node 201, a resistance $R=0.3$~pu from node 201 to ground, and from node 201 a reactor $X_2$ in series with a capacitor $C_2$ to ground. Two versions are used. In the matrix analyses with the load without delay (Tables P-I and P-II, Fig.~P2, the first parametric study, and the matrices posted with this supplement), the branch $X_2$--$C_2$ is tuned exactly to 60~Hz. In all results with DC-F (the time simulations, Tables P-III and P-IV, the case files, and the second parametric study), the reactance of $X_2$ is 1.02 times the tuned value, so the branch is tuned to $60/\sqrt{1.02}=59.41$~Hz. In the second version, on 100~MVA at 60~Hz, the series capacitor has $x=-0.67530$~pu, the reactor $x=0.34100$~pu, and the capacitor $C_2$ a susceptance of 2.9912~pu ($k_2=2$ times the bank). The bank loses 0.033~MW at 60~Hz. The phasor model keeps the plain capacitor, which has the same admittance at 60~Hz.

\section{Grid-following (GFL) plants}\label{s:gfl}
Each GFL plant is NREL's averaged GFL inverter \cite{kenyon2021} with inner current loops, an LCL filter, a synchronous-frame phase-locked loop (PLL), and a plant control of its active and reactive power (model PNGFL of PhastEMT). Its parameters are (names of the model's record, per unit of reactance or susceptance at 60~Hz on the inverter rating) $L_f=0.009$, $R_f=0.016$, $C_f=0.392$, $R_{cf}=0$, $L_c=0.002$, $R_c=0.003$, $K_f=20$, $T_p=T_q=0.02$~s, $T_v=0.05$~s, $K_{pV}=0.003$, $K_{iV}=0.09$, $V_\mathrm{droop}=0.05$, $T_{pi}=0.1257$~s, $K_{pPQ}=2.08$, $K_{iPQ}=20.8$, $K_{pI}=0.38$, $K_{iI}=0.7$, $G_\mathrm{ff}=1$ (voltage feed-forward), $T_\mathrm{pll}=0.01257$~s, $K_{pPLL}=50$, $K_{iPLL}=410$, and $I_\mathrm{max}=1.2$~pu.

\emph{Settings.} These are NREL's published settings, with a frequency droop of 5~\%. The PLL alone has the poles $-34.8\pm\jw45.5$ and $-9.9$~1/s and a bandwidth of 11.8~Hz. Where the paper scales the time scale of the PLL by $c$, the PLL has $c\,T_\mathrm{pll}$, $K_{pPLL}/c$, and $K_{iPLL}/c^2$. $c=1$ is NREL's PLL.

\emph{Filter and $\varepsilon$.} The inverter-side inductance, the filter capacitor, and the grid-side inductance are network elements, and their rows belong to the network rows that $\varepsilon$ scales. The converter behind its current loop is a current source. The filter therefore enters the admittance $Y$ of the paper and the SIB.

\emph{Current limiter.} When the magnitude of the two current references exceeds $I_\mathrm{max}=1.2$~pu, both are scaled down to it together, and the integrators of the power control are held. The limiter does not act in the eigenvalue analyses. In the runs of Section P-VII with GFL limiters, the results with limits of 1.1 and 1.2~pu and with separate limits of 1.7~pu agree, so the limit was not reached there.

\emph{Check of the GFL model.} The model follows the PSCAD blocks of \cite{kenyon2021}. Its filter time constants are $2\pi/\omega_c$ for a corner $\omega_c$, as those blocks compute them. To check PhastEMT's linearization of it, the model was also written independently as 19 differential equations in the frame rotating at 60~Hz, with the inverter on an infinite bus through $R+jX$ ($X/R=10$) at $P=1$~pu, $Q=0$, and a terminal voltage of 1~pu, and linearized numerically. For short-circuit ratios from 10 to 1.2, all twelve dynamic modes of the two linearizations agree to a relative difference below $10^{-5}$. Table~\ref{t:pllchk} gives the mode that becomes unstable as the grid weakens and the mode of 10 to 30~Hz. In both, the model is stable at a short-circuit ratio of 2 and unstable at 1.5.

\begin{table}[h]
\centering
\caption{GFL model on an infinite bus: two modes (frequency in the frame rotating at 60~Hz, damping ratio).}\label{t:pllchk}
\begin{tabular}{rcc}
\hline
SCR & Mode that becomes unstable & Mode of 10 to 30~Hz \\
\hline
10 & 240.2~Hz, 1.0~\% & 10.8~Hz, 58.2~\% \\
3 & 103.7~Hz, 1.4~\% & 17.3~Hz, 45.5~\% \\
2 & 71.2~Hz, 1.1~\% & 21.9~Hz, 40.0~\% \\
1.5 & 49.1~Hz, $-3.4$~\% & 27.7~Hz, 39.7~\% \\
1.2 & 36.3~Hz, $-23.6$~\% & 29.6~Hz, 54.3~\% \\
\hline
\end{tabular}
\end{table}

\section{Data centers}\label{s:dc}
\subsection{Rectifier model (DC-F)}
The data centers at bus~9 are one aggregate active rectifier with the rating $P_\mathrm{dc}=\alpha\cdot1{,}400$~MW, which draws constant dc power. Per unit on $P_\mathrm{dc}$, with $w$ the squared dc voltage (1 at the operating point) and $p_\mathrm{ac}$ the active power drawn from the network:
\begin{align}
  T_h\,\dot w&=p_\mathrm{ac}-1-\frac{T_h}{T_L}(w-1),\\
  \dot z&=K_I(1-w)-\frac{z}{T_L},\\
  T_\mathrm{ff}\,\dot v_f&=V_t-v_f,\\
  i^*&=\frac{1+K(1-w)+z}{v_f},\qquad |i^*|\le\frac{1.2}{V_0},\\
  T_c\,\dot i&=i^*-i,
\end{align}
with the current drawn in phase with a PLL of gains $200/k_s$ and $10^4/k_s^2$ (unity power factor). $T_L=50$~s is a slow leak that only fixes the operating point. The dc voltage loop has the bandwidth $f_b=10$~Hz: $K=T_h\,\omega_b$ and $K_I=T_h\,\omega_b^2/8$ with $\omega_b=2\pi f_b$. This is the controlled dc-voltage power port of \cite[Sec.~8.6]{yazdani2010} in the rectifying mode. The squared dc voltage is the controlled variable, from the energy balance of the dc link (their (8.90)). A compensator with an integral term and a feedforward of the dc power sets the power reference, which is divided by the measured voltage to give the current reference. The closed current loop is a first-order lag (their (8.93)), whose time constant is typically 0.5 to 5~ms \cite[Sec.~8.4.1]{yazdani2010}. As in the simplified model of \cite[Sec.~8.6.3]{yazdani2010}, the power in the interface reactors is neglected.

\emph{DC-F} ($k_s=1$): $T_h=20$~ms of stored energy at rated power, $f_b=10$~Hz ($K=1.2566$, $K_I=9.8696$~1/s), $T_\mathrm{ff}=5$~ms, $T_c=1$~ms, current limit 1.2 times the initial current. A faster or slower hold scales all time constants by $k_s$: $T_h=20k_s$~ms, $\omega_b=2\pi\cdot10/k_s$, $T_\mathrm{ff}=5k_s$~ms, $T_c=k_s$~ms, PLL gains as above. The paper gives the speed by $T_\mathrm{ff}$: for example, $T_\mathrm{ff}=0.25$~ms is $k_s=0.05$, and $T_\mathrm{ff}=0.1$~ms is $k_s=0.02$.

\subsection{Load without delay}
For the theory and the eigenvalue analyses of the load without delay, the data centers are a constant power load at bus~9. In the phasor model, it is the usual static constant power load. In the EMT model, it draws constant power at every instant: with $v$ the space vector of the bus voltages in the frame rotating at 60~Hz, its current is $i=S^*/v^*$ in that frame. At unity power factor, the current of each phase $k$ is $i_k(t)=P\,v_k(t)/\sum_j v_j(t)^2$, a conductance that follows the voltage at every instant. In the two-area matrices, it is obtained from the DC-F rows: the states of the rectifier are made algebraic, and the angle of its PLL is that of the bus voltage. In the matrices, it adds to the network equations the linearized current
\begin{equation}
  \delta i=-\frac{S^*}{(v^*)^2}\,\delta v^*\qquad\text{(P4)},
\end{equation}
in the rotating frame, with the load flow voltage $v$ of bus~9 and $S=\alpha\cdot14$~pu. For the 240-bus system, the same term is added at both load buses. The equation (P9) $\det(I-\alpha Z(s)D)=0$ uses $Z(s)$ from the EMT matrices without these terms and $D$ from (P4) per unit of $\alpha$.

\section{Grid-forming (GFM) inverter}\label{s:gfm}
\emph{Without a current limiter} (Section P-VII): a classical voltage source (GENCLS) of the given MVA rating behind $X=0.15$~pu, with $H=2$~s and $D=40$.

\emph{With a current limiter} (Fig.~P3(b) and the second parametric study): a droop-controlled voltage source \cite{rocabert2012} $E$ behind $R_f+\jw X_f$ with a virtual impedance current limiter \cite{paquette2015}. Per unit on the inverter rating:
\begin{align}
  T_{pf}\dot P_f&=P-P_f,\qquad T_{qf}\dot Q_f=Q-Q_f,\qquad T_m\dot v_m=v_t-v_m,\\
  \dot\delta&=\omega_0\,m_p\,(P_\mathrm{ref}-P_f),\\
  e&=V_0+m_q(Q_\mathrm{ref}-Q_f)-|v_m|,\qquad \dot x_E=K_{iV}\,e\ \ (\text{held while the limiter acts}),\\
  E_m&=\min\big(\max(K_{pV}e+x_E,E_\mathrm{min}),E_\mathrm{max}\big),\\
  T_{vi}\dot I_f&=|I|-I_f,\qquad R_v=\min\big(\max(K_{vim}(I_f-I_{th}),0),R_{v,\max}\big),\\
  E&=E_m e^{\jw\delta}-R_v(1+\jw X_{R})\,I.
\end{align}
$X_f=0.15$, $R_f=0.005$~pu, $T_{pf}=T_{qf}=20$~ms, $T_m=2$~ms, $m_p=m_q=0.05$, $K_{pV}=0$, $K_{iV}=5$, $E_\mathrm{max}=1.5$, $E_\mathrm{min}=0$, $I_{th}=1.1$~pu, $K_{vim}=0.6$ (0 for the run without the limiter), $X_R=5$, $R_{v,\max}=1.0$~pu, $T_{vi}=5$~ms.

\section{Other models of Section P-XI}\label{s:other}
\emph{Other load at bus~9.} Constant impedance (the base case); a resistance behind a series reactance of 0.1 or 0.2~pu on the load's MVA; 30 or 60~\% induction motors represented at high frequency by their transient reactance of 0.2~pu on their MVA, the rest resistive; constant current.

\emph{Lines.} Each line is divided into $N$ equal $\pi$ sections whose chain has the same two-port at 60~Hz as the original line, so the load flow does not change. $N$ is 1, 2, or 10 per 110~km.

\emph{Batteries.} A GFL battery charging at 200, 400, or 600~MW replaces the same part of the resistive load at bus~9. With a fast hold, it is a constant power load like the data centers. With the usual lags, its current is a state of 10 to 20~ms and is constant at the fast time scale.

\emph{Losses.} For three times the line resistance, $r$ of every line is multiplied by 3.

\section{240-bus system}\label{s:w240}
The reduced 240-bus WECC model of NREL \cite{yuan2020} (version 0.2, summer peak of 2018) is used as in the 2021 IEEE-NASPI oscillation source location contest. The loads other than the data centers are converted to constant impedance at the load flow voltage. The Colorado region has 9.56~GW of load at the load flow voltages, at buses 7001 (7,001~MW) and 7002 (2,555~MW). The data centers are the share $\alpha$ of the load at each of these two buses, as one rectifier of the model of Section~\ref{s:dc} at each bus. The units listed in Table~\ref{tab:w240} are replaced by GFL plants of the same rating and dispatch, with the model and parameters of Section~\ref{s:gfl} and the total current limit of 1.2~pu. The other units of the model are unchanged. The wind and solar plants at buses 7031 and 7032 keep their REGCA1, REECB1, and REPCA1 models, without the PLL fields, so their angle follows the voltage angle with a first-order lag of 20~ms.

\begin{table}[h]\centering\caption{Units of the Colorado region (MW, MVA) and the cases}\label{tab:w240}\small
\begin{tabular}{@{}llrrl@{}}\toprule
Bus & Unit & $P$ & Rating & Case A / Case B\\\midrule
7031 & C (coal) & 1105.2 & 3127 & GFL / GFL\\
7031 & G (gas) & 2242.8 & 6346 & GFL / GFL\\
7032 & C (coal) & 1057.5 & 1821 & GFL / GFL\\
7032 & G (gas) & 861.3 & 1483 & GFL / GFL\\
7031 & P & 123.3 & 509 & machine / GFL\\
7031 & SC (condenser) & 0 & 100 & out of service in the model\\
7032 & H (hydro) & 390.6 & 672 & machine / machine\\
7031 & W (wind) & 1098.0 & 3106 & REGCA1 of the model\\
7032 & S (solar) & 428.4 & 738 & REGCA1 of the model\\\bottomrule
\end{tabular}
\end{table}

With loads without delay, the EMT model of case~A has 3,549 variables and that of case~B 3,556. The two-area system has 123 (129 with the damped bank), 8 of them algebraic. With DC-F data centers, the EMT model of case~A has 3,437 dynamic and 128 algebraic variables, that of case~B 3,444 and 128, and the two-area system 123 and 8 (129 and 8 with the damped bank). The damped bank adds its two nodes in the weak grid. The stabilizing test of Section~P-VIII adds at each load bus a voltage source of 250~MVA behind 15~\% reactance (GENCLS, $H=2$~s, $D=40$).

\section{Validation of the network model on the WSCC 9-bus system}\label{s:val9}
The network model of PhastEMT (lines as $\pi$ sections, transformers, loads, and sources) was checked against a published EMT benchmark: the WSCC 9-bus system with ideal voltage sources as documented by OPAL-RT for HYPERSIM, with comparisons to PSS/E and PSCAD (OPAL-RT Technologies, ``IEEE 9 Bus System Example,'' version R0, 23 Oct.\ 2017). The bus numbers here are those of that document. The network data are those of case9 of MATPOWER, renumbered, and they agree with the line and transformer data of the document at 60~Hz. Each line is ten equal $\pi$ sections. The sources at buses 1, 2, and 3 are ideal voltage sources (GENCLS with $H=0$ behind $10^{-4}$~pu) at the voltages of the load flow. The transformers are wye grounded on both sides without phase shift, because the phase a voltages of buses 1 and 4 in the figures of the document are 2.2$^\circ$ apart, as in the load flow. The loads are constant impedances at the load flow voltage, each as a resistance in series with an inductance. The step is 1/96,000~s. PhastEMT writes the phase voltages, and the currents are computed from them with the branch equations and the same trapezoidal rule.

\emph{Load flow and steady state.} Table~\ref{tab:val9lf} compares the bus voltages. The load flow agrees with the PSS/E values of the document to all digits given, and so do the line flows (0.409, 0.307, 0.843, 0.595, 0.764, and 0.241~pu of active power on lines 4-5, 4-6, 5-7, 6-9, 7-8, and 8-9) and the outputs of the sources (0.716, 1.630, and 0.850~pu). The steady state of PhastEMT before the fault, from phasors fitted over ten cycles, agrees with the steady state of HYPERSIM in the document to the digits given. Both EMT programs place buses 2, 3, 7, 8, and 9 0.06 to 0.07$^\circ$ behind the angles of PSS/E. In PhastEMT this comes from the lines in ten sections, whose two-port is not exactly that of the single $\pi$ section of the load flow. HYPERSIM uses distributed lines.

\begin{table}[h]\centering\caption{Bus voltages of the 9-bus system (pu, degrees). Document: PSS/E load flow and HYPERSIM steady state}\label{tab:val9lf}\small
\begin{tabular}{@{}rcccccc@{}}\toprule
Bus & \multicolumn{2}{c}{PSS/E (document)} & HYPERSIM (document) & \multicolumn{2}{c}{Load flow (ours)} & PhastEMT steady state\\
 & $|V|$ & angle & angle & $|V|$ & angle & $|V|$, angle\\\midrule
1 & 1.040 & 0.00 & 0.00 & 1.0400 & 0.00 & 1.0399, 0.00\\
2 & 1.025 & 9.28 & 9.21 & 1.0250 & 9.28 & 1.0249, 9.21\\
3 & 1.025 & 4.66 & 4.60 & 1.0250 & 4.66 & 1.0249, 4.60\\
4 & 1.026 & $-2.22$ & $-2.22$ & 1.0258 & $-2.22$ & 1.0259, $-2.22$\\
5 & 0.996 & $-3.99$ & $-3.99$ & 0.9956 & $-3.99$ & 0.9960, $-3.99$\\
6 & 1.013 & $-3.69$ & $-3.69$ & 1.0127 & $-3.69$ & 1.0130, $-3.70$\\
7 & 1.026 & 3.72 & 3.65 & 1.0258 & 3.72 & 1.0258, 3.65\\
8 & 1.016 & 0.73 & 0.67 & 1.0159 & 0.73 & 1.0159, 0.66\\
9 & 1.032 & 1.97 & 1.90 & 1.0324 & 1.97 & 1.0323, 1.90\\\bottomrule
\end{tabular}
\end{table}

\begin{figure}[h]\centering\includegraphics[width=\textwidth]{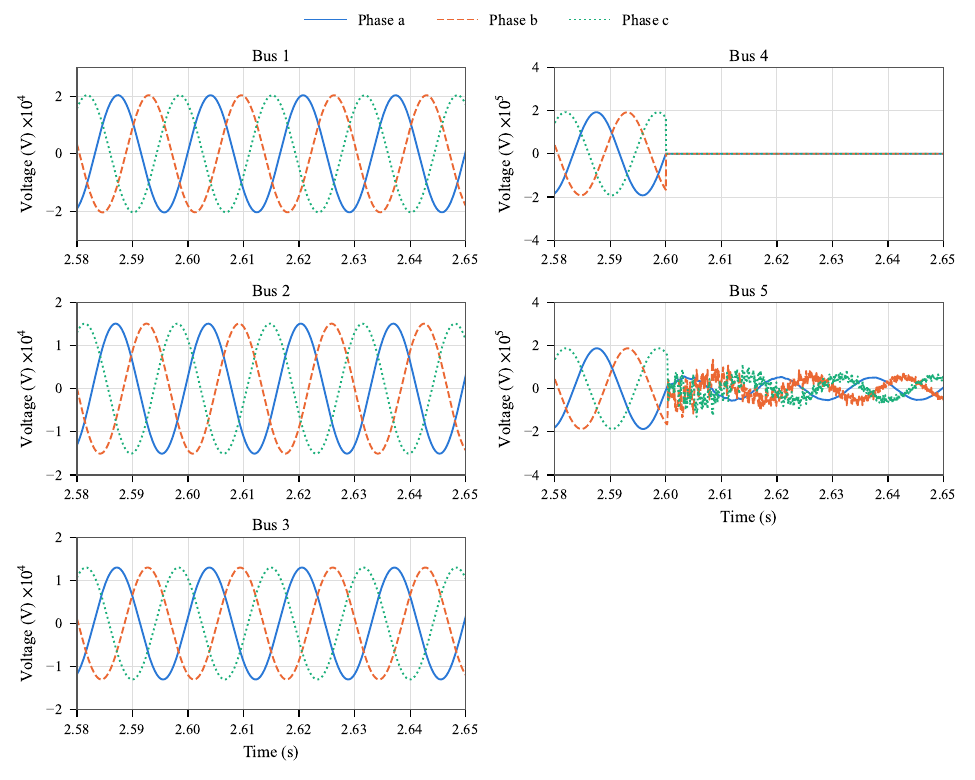}
\caption{Phase voltages of buses 1 to 5 in PhastEMT for the fault at bus~4, on the axes of Fig.~5 of the document}\label{fig:val9v}
\end{figure}

\begin{figure}[h]\centering\includegraphics[width=\textwidth]{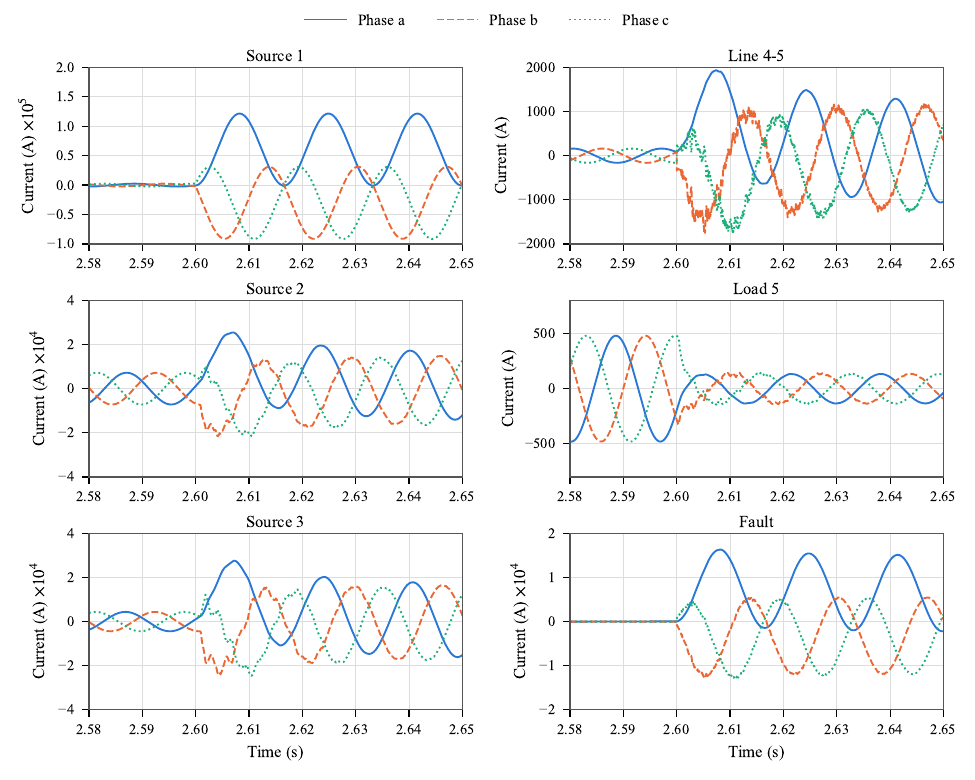}
\caption{Currents of the sources, line 4-5 (toward bus~4), load~5, and the fault in PhastEMT, on the axes of Fig.~6 of the document}\label{fig:val9i}
\end{figure}

\emph{Fault.} As in the document, a three-phase fault to ground through 1~m$\Omega$ is applied at bus~4 at 2.6~s, at the rising zero crossing of the phase a voltage of bus~4, and is not cleared. Figs.~\ref{fig:val9v} and~\ref{fig:val9i} show the response of PhastEMT on the axes of Figs.~5 and~6 of the document, so the two can be compared panel by panel. For a number, the HYPERSIM curves of phases a and b were digitized from those figures (about 2,400 points per panel) and compared with ours in Table~\ref{tab:val9f}. Over the 70~ms window, the difference is 0.7 to 3.5~\% of the largest value of the panel, and the best time alignment of each panel is within 0.12~ms. The one larger difference is the voltage of bus~5 after the fault (7~\%), where both programs show ringing of the lines at several hundred hertz. It is larger with ten $\pi$ sections than with the distributed lines of HYPERSIM (peaks of 134 and 113~kV). With the loads as a conductance in parallel with a susceptance, as in the cases of the paper, the current of load~5 after the fault keeps a slowly decaying dc component of up to 125~A, which the document does not show (difference 21~\%). The other signals change by at most 1.3~points.


\begin{table}[h]\centering\caption{Fault at bus~4: largest absolute value after the fault (phases a and b) and RMS difference to the digitized HYPERSIM curves (\% of the largest value of the panel)}\label{tab:val9f}\small
\begin{tabular}{@{}lrrrr@{}}\toprule
Signal & HYPERSIM & PhastEMT & Before the fault & After the fault\\\midrule
Bus 1 voltage (kV) & 20.5 & 20.3 & 2.7 & 1.7\\
Bus 2 voltage (kV) & 15.1 & 15.1 & 3.0 & 2.0\\
Bus 3 voltage (kV) & 13.0 & 13.0 & 3.1 & 2.1\\
Bus 4 voltage (kV) & 0 & 0 & 3.0 & --\\
Bus 5 voltage (kV) & 113 & 134 & 3.1 & 7.0\\
Source 1 current (kA) & 121.4 & 121.6 & 1.0 & 1.2\\
Source 2 current (kA) & 25.6 & 25.5 & 1.3 & 1.4\\
Source 3 current (kA) & 27.8 & 27.6 & 1.0 & 1.5\\
Line 4-5 current (kA) & 1.94 & 1.94 & 0.7 & 2.9\\
Load 5 current (kA) & 0.24 & 0.28 & 3.5 & 1.6\\
Fault current (kA) & 16.4 & 16.3 & -- & 1.4\\\bottomrule
\end{tabular}
\end{table}
\clearpage

\section{Methods}\label{s:meth}
\emph{Factor $\varepsilon$.} The rows of the EMT matrices $E\dot x=Ax$ that belong to the network states, to the stator equations of the machines, and to the filters of the GFL plants are multiplied by $\varepsilon$. The equilibrium does not change. $\varepsilon=1$ is the EMT model, and $\varepsilon\to0$ the phasor model. Hopf bifurcation points are found by solving $\det(I-\alpha Z(\jw\Omega)D)=0$ for $(\alpha,\Omega)$ and checked against the eigenvalues of the full matrices.

\emph{Lyapunov coefficient}. The model is the complete set of equations of the two-area system without limiters: the constant power load, the GFL plants (the PLL with the sine of the angle difference, the power and plant controls, the current references, and the injection at the angle of the PLL), and the synchronous machines (the rotation between machine and network frame, the torque, the mechanical power divided by the speed, and the magnitude of the terminal voltage at the exciter) are nonlinear, and the network is linear by nature. The first Lyapunov coefficient $a_1$ of (P16) is computed at the Hopf bifurcation point \cite{kuznetsov2004}: the second-order responses at zero and at twice the frequency are solved with the linear equations, the third-order term is projected on the left eigenvector, and $r$ is the amplitude of the voltage at the load bus. The model has one zero eigenvalue, the common angle of all units. A swing therefore shifts the mean frequency by an amount proportional to $r^2$, which is one more unknown of the second-order response at zero frequency. The linearization agrees with the PhastEMT matrices to a relative difference of $5\times10^{-9}$. As a second computation, the periodic orbits of the full nonlinear equations were solved by harmonic balance. Near the Hopf bifurcation point they give the same $a_1$ to three digits.

\emph{Slow control states.} The integrators of the plant voltage controls of the two GFL plants give two modes with eigenvalues near $-7\times10^{-5}$ and $-1.6\times10^{-3}$~1/s, with time constants of about four hours and 10~minutes. The coefficient of the normal form takes all states as settled at the mean of the swing. These integrators are not settled while a swing grows or decays within seconds, so $a_1$ is computed with the two integrators held at their load flow values. With the integrators held, $a_1$ is $+5.1$, $+21.1$, $-18.0$, and $-11.2$ in the base, the strong, the weak grid with the plain bank, and the weak grid with the damped bank. With all states settled, it is $-9.6$, $-1.7$, $-24.5$, and $-22.4$. The other slow states have time constants of up to about 40~s. With the second-order responses taken at twice the growth rate instead of zero, for growth rates of 0.1 to 1~1/s and with the integrators held, $a_1$ is $+4.7$ to $+3.2$, $+20.2$ to $+21.6$, $-18.8$ to $-24.4$, and $-12.1$ to $-17.3$, so they do not change the type.

\begin{figure}[h]\centering\includegraphics[width=\textwidth]{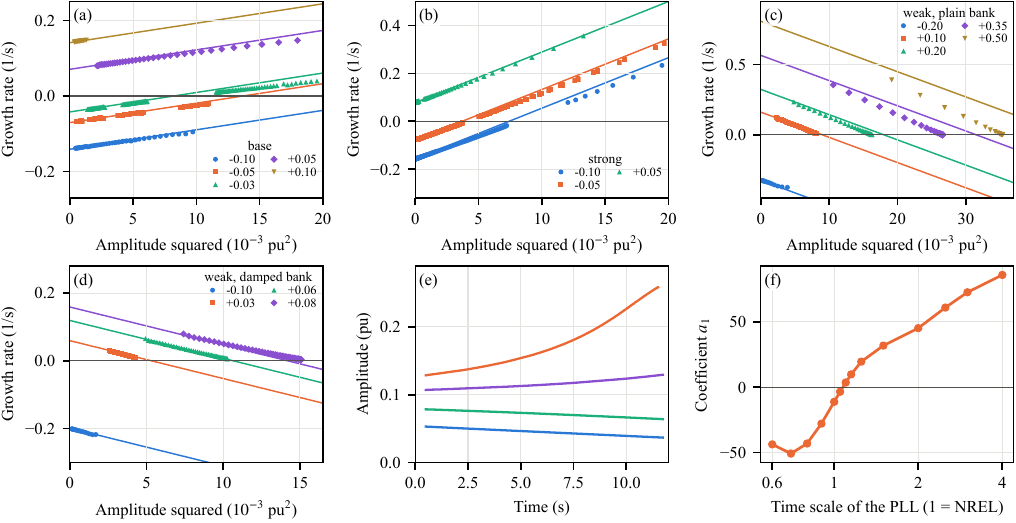}
\caption{Type of the Hopf bifurcation. (a) to (d) Growth rate of the swing against the square of its amplitude, dots from EMT without limiters and lines from (P16), at the given distances from the Hopf bifurcation point in points of the share: (a) base grid, (b) strong grid, (c) weak grid with the plain bank, and (d) weak grid with the damped bank. (e) Base grid, 0.03 points below the bifurcation, after faults of four sizes. (f) Coefficient $a_1$ against the time scale of the PLL, weak grid with the damped bank.}\label{fig:type}\end{figure}

\emph{Test in EMT}. The complete EMT model was run with DC-F at $k_s=0.02$ ($k_s=0.1$ in the strong grid), no limiter in reach, at shares near its own Hopf bifurcation point (51.47, 57.40, 49.71, and 53.50~\%), after a resistive fault at bus~9 of half a period of the mode. In the strong grid with $k_s=0.02$, the network resonance is unstable from 54.4~\% on, so the subsynchronous swing cannot be studied there. The amplitude $r$ of the voltage was found by demodulation, and the growth rate by a fit of $\ln r$ over windows of 0.6~s, for amplitudes below 0.2~pu and up to the first break-up of the swing. One common slope against $r^2$ was fitted to all shares of a grid, with the growth rate at zero amplitude free for each share. Fig.~\ref{fig:type}(a) to (d) shows the growth rates and the lines of (P16). The slopes are $+3.8$, $+20.1$, $-21.7$, and $-10.0$, with an rms residual of 0.001 to 0.006~1/s, and the growth rates at zero amplitude agree with $\sigma'(\alpha-\alpha_\mathrm H)$ to 0.03~1/s within 0.2 points of the bifurcation. Fig.~\ref{fig:type}(e) shows the swings of the base grid 0.03 points below the bifurcation. Swings that start at 0.053 and 0.079~pu die out, and swings that start at 0.107 and 0.129~pu grow.

\emph{Larger swings.} In the weak grid with the plain bank, the swing settles up to at least 0.5 points beyond the bifurcation. At 0.75 points, it reaches 0.21~pu and then breaks into bursts. With the damped bank, the branch of periodic orbits reaches 0.086 points beyond the bifurcation at 0.15~pu, turns back, and is 0.15 points before it at 0.25~pu. In EMT, at 0.1 points before the bifurcation, a swing of 0.045~pu dies out and one of 0.12~pu grows to 0.14~pu and breaks up.

\emph{Test without the model of the data center}. The same equations with the load without delay were integrated in time with the trapezoidal rule at $1/19{,}200$~s, started on the critical mode. In the base grid, 0.03 points before the bifurcation, a swing of 0.08~pu dies out and one of 0.11~pu grows. In the strong grid, 0.05 points before it, 0.05~pu dies out and 0.07~pu grows. The lag of DC-F is thus not the reason for the type.

\emph{Speed of the PLL}. With a PLL twice as fast as NREL's, the first EMT limit with the load without delay falls from 51.5 to 3.3~\% in the base grid, from 57.6 to 14.1~\% in the strong grid, from 49.7 to 9.5~\% in the weak grid with the plain bank, and from 53.3 to 26.2~\% in the weak grid with the damped bank, at 31 to 35~Hz. With a PLL four times as fast, the base grid, the strong grid, and the weak grid with the damped bank are unstable without data centers. The SIB does not change.

\emph{PLL and type}. Fig.~\ref{fig:type}(f) shows $a_1$ with the integrators held against the time scale of the PLL of the GFL plants in the weak grid with the damped bank. It is negative up to about 1.07 times NREL's time scale and positive beyond it.

\emph{Error estimate.} $E_1$ of (P14) uses the left and right eigenvectors of the phasor model in the dae form and the matrices $M$ and $N$ of the network part of the EMT model. The EMT eigenvalue that belongs to a phasor mode is found by a two-sided Rayleigh quotient iteration on the EMT matrices, started from the phasor eigenvalue plus the first-order correction and from its eigenvectors. A pair is kept when the slower-state parts of the two right eigenvectors have a correlation above 0.6. The error is $|\lambda_\mathrm{EMT}-\lambda_\mathrm{phasor}|/|\lambda_\mathrm{phasor}|$.

\emph{Synchronous capacity.} Load without delay. With the tie of 220~km and the plain bank, for $S_\mathrm{SM}$ of 200, 250, 300, 350, 400, 500, 600, and 900~MVA, the SIB is at 64.5, 68.3, 72.1, 75.8, 79.3, 85.7, 91.4, and 104.6~\%. The subsynchronous limit is at 47.6, 49.0, 51.5, 54.4, 57.6, 64.1, 70.1, and 86.2~\%. From 500~MVA on, the network resonance is first, at 58.1 to 58.2~\% and 385~Hz. With the tie of 440~km and the damped bank, the SIB is at 55.0, 57.3, 59.9, 62.5, 65.1, 70.1, 74.7, and 85.9~\%, and the subsynchronous limit at 45.3, 51.6, 53.3, 52.9, 53.3, 55.5, 58.4, and 67.4~\%, with the resonance first at 62.0~\% (702~Hz) for 900~MVA. At 200~MVA with the long tie, the phasor model itself loses its stability before the SIB, at 49.3~\% and 12~Hz. In all other cases it is stable up to the SIB.

\emph{Sensitivities.} Each parameter is changed by $-10$ and $+10$~\%, with the load without delay, and the change per $+10$~\% is half the difference. Base grid (SIB 72.09~\%, network alone 58.24~\% at 385~Hz, EMT 51.47~\% at 20.8~Hz): $S_\mathrm{SM}$ $+2.25$, $+0.00$, $+1.62$ points for SIB, network alone, and EMT; tie length $-2.45$, $+1.14$, $-1.24$; line resistance $-0.05$, $-0.06$, $+0.28$; time scale of the PLL 0, 0, $+3.29$; droop gain $K_f$ 0, 0, $-2.01$; filter capacitor $C_f$ of the GFL plants $-1.57$, $-0.40$, $-2.83$. Weak grid with the damped bank (SIB 59.85~\%, EMT 53.33~\% at 15.1~Hz; the network alone is limited by the SIB): $S_\mathrm{SM}$ $+1.56$ for the SIB and $-0.01$ for EMT; tie length $-1.21$, $+0.52$; line resistance $-0.12$, $+0.27$; bank resistance $R$ 0, $-0.02$; $k_2$ 0, $-0.50$; time scale of the PLL 0, $+0.77$; $K_f$ 0, $-0.67$; $C_f$ $-1.07$, $-0.99$.

\emph{First parametric study.} Load without delay and the exactly tuned bank. 1,000 two-area systems were drawn with independent uniform distributions (seeds 1 to 8 of NumPy's default generator, 125 systems each): $S_\mathrm{SM}$ 300 to 600~MVA; tie length factor 0.7 to 2.5 (154 to 550~km); line resistance factor 0.5 to 2.5; bank resistance $R$ 0.15 to 0.6~pu; $k_2$ 1 to 4; and a log-uniform PLL gain $K_p$ from 25 to 100, which sets the time scale of the PLL to $c=50/K_p$, 0.5 to 2 times NREL's. The bank is plain or damped with equal probability (529 plain). All 1,000 systems have an SIB up to 100~\%, at 58.0 to 99.4~\%, and none is unstable at 2~\%. In all 1,000, the EMT model loses its stability below the SIB, by 2.9 to 59.8 points (median 20.9). The ratio of the EMT limit to the SIB share is 0.72 in the median, 0.50 to 0.87 for 80~\% of the systems, and 0.12 to 0.95 in all. The first instability is subsynchronous in 632 systems (11.0 to 34.9~Hz, at shares of 8 to 69~\%) and a network resonance in 368 (179 to 1,372~Hz, at 53.3~\% or more), 73 of them above 1~kHz. The phasor model is stable up to the SIB in all 1,000.

\emph{The Hopf branch in the first study}. In every system, the subsynchronous Hopf bifurcation of the EMT model was found, also where a resonance is first, and then followed from $\varepsilon=1$ to $\varepsilon=10^{-3}$ in steps of $10^{0.1}$ or smaller on the eigenvalues of the full matrices. At $\varepsilon=1$ it lies at 10.3 to 34.9~Hz and below the SIB in all 1,000, at 0.79 times the SIB share in the median. In 999 systems, the branch reaches $\varepsilon=10^{-3}$, where it lies 0.006 to 0.16 points below the SIB. In one system (seed 6, number 124), two branches come close to each other near $\varepsilon=0.07$, and the step was too long. Followed from the SIB upward with steps of $10^{0.02}$, the branch is continuous there too and ends at the EMT limit of this system (46.2~\%, 20.8~Hz). In this system, $a>0$, and the branch starts just beyond the SIB and turns below it from $\varepsilon\approx0.08$. The constant $\kappa$ is positive in all 1,000.

\emph{Parametric study with different settings at the two GFL plants}. The 1,000 networks of the first study were used again, with the load without delay. At each of the two GFL plants, eleven control parameters (the droop gain $K_f$, the time constants of the active power, reactive power, and voltage filters, the gains of the voltage control, $T_\mathrm{pi}$, the gains of the power control, and the gains of the current control) and the time scale of the PLL were multiplied by independent factors between 0.5 and 2 (log-uniform, one generator of NumPy for each system with the seed pair $3000+s$ and $i$ for system $i$ of seed $s$). Settings with which the grid is unstable without data centers were drawn again, which happened 45 times in 43 systems. The SIB of each system is the same as in the first study, 58.0 to 99.4~\%. In all 1,000 systems, the EMT model loses its stability below the SIB, by 1.3 to 90.9 points (median 19.5). The ratio of the EMT limit to the SIB share is 0.74 in the median, 0.43 to 0.88 for 80~\% of the systems, and 0.002 to 0.98 in all. The EMT limit is below 25~\% in 64 systems and below 5~\% in 11. The first instability is subsynchronous in 503 systems (8.0 to 49.6~Hz) and a network resonance in 497 (163 to 1,372~Hz). The phasor model is stable up to the SIB in 996 systems. In the other four, it loses its stability up to 2.3 points before the SIB.

\emph{Second parametric study.} 1,000 two-area systems (seeds 201 to 208 of NumPy's default generator, 125 each) with the DC-F rectifier model in place of the load without delay and the bank detuned as in the time simulations. The parameters are drawn in this order: $S_\mathrm{SM}$ 300 to 600~MVA, tie length factor 0.7 to 2.5, line resistance factor 0.5 to 2.5, the log-uniform time scale factor $c$ of the PLL of the GFL plants from 0.5 to 2, the log-uniform speed factor of the data centers $k_s$ from 0.05 to 4 ($T_\mathrm{ff}=5k_s$~ms), a plain or damped bank with equal probability (501 damped), $R$ 0.15 to 0.6~pu, $k_2$ 1 to 4, and the size of a GFM inverter, 50 to 400~MVA. Each system is computed twice with everything else the same: without the GFM inverter, and with it at bus~9. The GFM inverter is the model of Section~\ref{s:gfm} with its virtual impedance current limiter (1.1~pu), which does not act in the eigenvalue analysis. The SIB is the share at which $\alpha P_9=|Y(\jw\omega_0)|V_9^2$, with $Y$ from the 60~Hz bus admittance matrix of the phasor case with the voltage sources short-circuited, the current sources open, and the other load at bus~9 as its conductance. $Y$ contains the filters of the GFL plants ($R_c+\jw X_c$ to $C_f$, with the inverter current open) and the GFM inverter behind its impedance on its rating. In three systems it was compared with the SIB from the EMT matrices, and the two agree to six digits. An SIB counts only if it is at 100~\% or less. The EMT limit is the first share at which an eigenvalue of the PhastEMT matrices has a real part above 0.05~1/s, from a scan in steps of 2 points from 2~\% and a bisection to 0.0625 point.

Without the GFM inverter, 998 systems have an SIB, at 58 to 100~\%. Of these, 844 lose their stability in EMT below the SIB, 149 beyond it (by 3.2 points in the median and 16.8 at most), and 5 are stable up to 100~\%. The EMT limit is 0.84 times the SIB share in the median (0.52 to 1.03 for 80~\% of them). The first instability is subsynchronous (3.8 to 35.6~Hz) in 963 and a network resonance (172 to 475~Hz) in 30. With $T_\mathrm{ff}$ below 2~ms, all 476 systems with an SIB lose their stability below it, at 0.77 times the SIB share in the median, and from 2 to 3~ms, 101 of 102 do. The one exception has $T_\mathrm{ff}=2.6$~ms and is 4~\% of the SIB share beyond it. Of the two systems without an SIB, one is unstable.

With the GFM inverter, 92 systems have an SIB, at 74 to 100~\%, all with an inverter of 129~MVA or less. Of these, 86 lose their stability below the SIB, 5 beyond it, all 5 with $T_\mathrm{ff}$ above 12~ms, and one is stable. Of the 908 without an SIB, 539 are unstable: 129 subsynchronous (5.2 to 39.9~Hz), 124 at 40 to 100~Hz, and 286 above 100~Hz (160 to 527~Hz).

In pairs, 630 systems have an EMT limit in both runs. The GFM inverter raises it in 550 and lowers it in 79, 43 of these through a network resonance above 100~Hz. The change is $+18.7$ points in the median (10~\% and 90~\% points: $-2.1$ and $+42.8$ points). It removes the EMT limit up to 100~\% in 364 systems, and no system gains a limit with it. It removes the SIB in 906 systems, and 538 of these still lose their stability in EMT. Table~\ref{tab:cross} gives the result by SIB, GFM inverter, and speed of the hold.

\begin{table}[h]\centering\caption{Second parametric study: systems unstable in EMT up to 100~\% / systems}\label{tab:cross}\small
\begin{tabular}{@{}llccc@{}}\toprule
GFM inverter & Hold & With an SIB & of these, below it & Without an SIB\\\midrule
No & $T_\mathrm{ff}<2$~ms & 476/476 & 476 & 1/1\\
No & 2 to 3~ms & 102/102 & 101 & 0/0\\
No & 3 to 5~ms & 115/115 & 86 & 0/0\\
No & $\ge5$~ms & 300/305 & 181 & 0/1\\
Yes & $T_\mathrm{ff}<2$~ms & 42/42 & 42 & 393/435\\
Yes & 2 to 3~ms & 15/15 & 15 & 46/87\\
Yes & 3 to 5~ms & 7/7 & 7 & 37/108\\
Yes & $\ge5$~ms & 27/28 & 22 & 63/278\\\bottomrule
\end{tabular}
\end{table}

\emph{Disturbances.} Shunt pulse at bus~9: $-2$~MVAr for 50~ms. Lasting reactive load at bus~9 with the GFM inverter: 100 to 400~MVAr from 0.1~s. Resistive fault at bus 7001: 60~$\Omega$ for 50~ms. Fig.~P4(a): a three-phase resistive fault at bus~9 of 20,000~$\Omega$ for 10~ms (small) or 60~$\Omega$ for 50~ms (large). Section P-VII, GFL limiters: a fault of 200~$\Omega$ at bus~9 from 0.1 to 0.15~s.

\emph{One bus without capacitance} (Section P-X). A voltage source behind $0.025+\jw0.25$~pu feeds 1~pu of load, of which $\alpha$ is a constant power load and the rest a resistance. The trapezoidal rule is applied in the rotating frame. The source voltage is raised by $10^{-6}$ at the third step. In the first variant, the load equation is solved with the network in each step (Newton). In the second, the load current of each step is computed from the voltage of the previous step.

\section{Further results}\label{s:further}
These results are summarized in Sections P-XI-C to P-XI-E of the paper.

\subsection{Other load at the bus}
The resistive load at the bus carries much of the stability of the network alone. Other models of the same load have a smaller conductance at high frequency. For the network alone in the base grid (resonance limit 58.2~\% at 385~Hz with the resistance), a reactance of 0.1 or 0.2~pu in front of the resistance lowers the resonance limit to 48.4 or 39.7~\% (420 and 423~Hz), and 30 or 60~\% motors behind 0.2~pu lower it to 51.3 or 43.1~\%, while the SIB changes the other way with motors, to 85.3 and 90.4~\%. A load with a current of constant magnitude and constant power factor acts as half constant impedance and half constant power. With such a load as the rest, a share $\alpha$ of data centers therefore acts like a share $(1+\alpha)/2$ with the rest at constant impedance, and every limit $L$ for a load without delay becomes $2L-100$~\%. In the base grid, the SIB falls from 72.1 to 44.2~\%, the resonance limit of the network alone from 58.2 to 16.5~\%, and the EMT limit from 51.5 to 2.9~\%. The EMT limit falls to 15.2~\% in the strong grid and to 6.7~\% in the weak grid with the damped bank. The weak grid with the plain bank is then unstable without any data center. The EMT limit stays below the SIB in each case. All limits of the paper are for constant impedance in the rest of the load, unless stated. The model of the rest of the load is the largest uncertainty of these limits.

\subsection{Lumped lines}
At the resonance of the base grid, up to 351~Hz in the phase quantities, the wavelength is about 1,200~km, eleven times a 110~km $\pi$ section. Each 110~km was divided into two and into ten sections with the same behavior at 60~Hz, and also into five. The EMT limits with DC-F were computed for the base grid with $T_\mathrm{ff}$ of 0.025 and 1~ms, the strong grid with 1~ms, and the weak grid with the plain bank with 1 and 5~ms. They change by at most 0.04 points. The
reason is that 88~\% of the capacitance at bus~9 is the capacitor bank, which is a lumped element. Skin effect and the earth return raise the resistance with frequency, but three times the resistance moves the resonance limit of the network by less than two points.

\subsection{Batteries at the load bus}
A GFL battery that charges and holds its power fast is one more constant power load. When it discharges, only the net power at the bus counts in (P4). With the usual lags of 10 to 20~ms, its current is a state and does not add to $g$, but if it takes the place of resistive load, it removes damping. When a charging battery replaces 200, 400, or 600~MW of the resistive load in the base grid, the resonance limit of the network alone with the data centers falls from 59~\% to 44, 30, and 16~\% if the battery holds its power fast, and to 53, 47, and 42~\% with the usual lags (in steps of one point). Each megawatt of a battery with a fast hold takes away one megawatt of data centers. With the usual lags, it takes away
somewhat less than half. A GFM battery is a voltage source at fast times, and it adds to $Y$ whether it charges or not, up to its current limit (Section P-VII).

\subsection{A second measured record}\label{s:dc2}
A second record, of a data center of about 18~MW at a power factor of 0.99, gives the active and reactive power and the three phase voltage magnitudes for one hour at 30 samples per second, with no angle or frequency. The power drifts by 0.7~MW over the hour. Within each minute it varies by 0.19 to 0.35~MW peak to peak (standard deviation 0.16 to 0.37~\% of the mean), with no bursts of the kind seen in training. $|V|$ (mean of the phases) varies by 0.37~\% over the hour.

\begin{figure}[h]\centering\includegraphics[width=\textwidth]{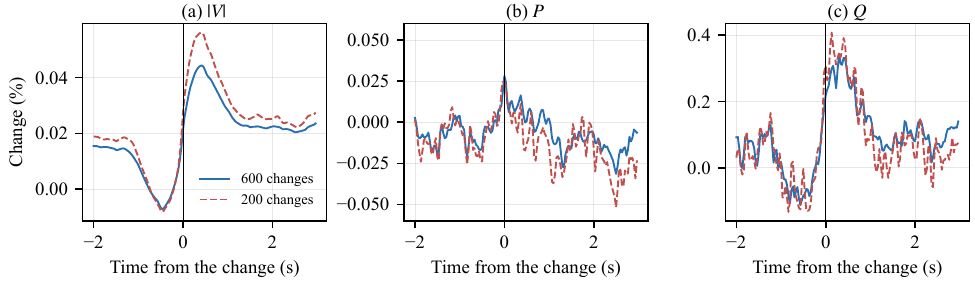}
\caption{Second measured record: average change of $|V|$, $P$, and $Q$ aligned on the 600 and 200 largest changes of $|V|$, each signed so that the change of $|V|$ is positive, with the mean of the 0.5~s before removed.}\label{fig:dc2}\end{figure}

The changes of $|V|$ come from the grid, not from the data center. Aligned on the 600 largest steps of its own power (mean step $+0.26$~\%, the means of 0.5~s before and after), $|V|$ changes by $+0.002\pm0.001$~\%, so the supply is stiff. Aligned on the 600 largest changes of $|V|$ (0.025~\% and more, mean $+0.038$~\%), the response of the load to the voltage can therefore be read directly (Fig.~\ref{fig:dc2}). In the first second, $P$ changes by $+0.005\pm0.005$~\%, which is $0.14\pm0.14$ times the relative change of $|V|$ (with the 50 largest changes, $0.37\pm0.33$). A constant current load would give 1 and a constant impedance 2. $Q$ follows the shape of the voltage change within one sample, with $6.5\pm0.5$ times its relative change.

Spectral estimates with $|V|$ as the input (8.5~s Hann windows, 842 segments) give the same picture. The real part of $(\Delta P/P)/(\Delta|V|/|V|)$ is $+0.02\pm0.26$ at 0.1 to 0.5~Hz and $+0.41\pm0.21$ at 0.5 to 1~Hz (two standard errors), where $|V|$ moves by 0.016 and 0.007~\%. From 1 to 5~Hz, $|V|$ moves by only 0.002 to 0.003~\% and the coherence with $P$ is about 1~\% or less, too little for an estimate. The reactive power follows $|V|$ with a gain of 6 to 9 below 1~Hz.

The record thus supports the constant power model for small changes of the voltage magnitude up to about 1~Hz. PMU data support conclusions only up to about 5~Hz. The subsynchronous modes of the paper (8 to 22~Hz) and the network resonances (hundreds of hertz) are beyond this range, and so are large voltage dips and the response to the voltage angle and frequency. These need point-on-wave records at the point of connection.

\subsection{One GFM plant in place of a GFL plant}\label{s:gfm1}
Section P-XI-E replaces one GFL plant by a GFM inverter of the same rating and dispatch: in the two-area system the plant at bus~3 or bus~4, and in the 240-bus system one of the four GFL plants of Table~\ref{tab:w240}. The GFM inverter is the model of Section~\ref{s:gfm} (PGFM) with $X_f=0.15$, $R_f=0.003$~pu, $T_{pf}=T_{qf}=20$~ms, $m_p=m_q=0.05$, $K_{pV}=0$, $K_{iV}=5$, $E_\mathrm{max}=1.5$, $E_\mathrm{min}=0$, $T_m=2$~ms, and no current limiter. With $R_f=0$, the coupling has no loss, and a mode in the frame near 60~Hz (a dc current in the phases) is undamped and shows as a slowly growing pair in the eigenvalues. The small resistance removes it and moves the other results by 0.2 points at most.

In the two-area system, the SIB is the share at which $\alpha P_9=|Y(\jw\omega_0)|V_9^2$, with $Y$ as in the second parametric study (Section~\ref{s:meth}) and $1/(R_f+\jw X_f)$ of the GFM inverter on its rating added at its bus. In the 240-bus system, it is the share at which the determinant of the network rows of the EMT matrices, with the load without delay, changes sign. With GFL plants only, this gives the SIB of Section P-VIII (63.41 and 55.26~\%). The EMT limits with DC-F were found by a bisection to 0.2 point on the eigenvalues of the EMT matrices. For each 240-bus case, all eigenvalues of the EMT matrices were then computed by a dense solve, just below and just above the limit and at 100~\% for the cases without a limit. Below the limits, and at 100~\% in the two cases without one, no eigenvalue is unstable. Above the limits, only the subsynchronous pair is, at 24.3 and 23.0~Hz in case~A with the GFM plant at unit C or G of bus 7032 and at 20.7~Hz in case~B. Eigenvalues at 60~Hz in the rotating frame, with real parts below 0.001~1/s, were taken as zero to the accuracy of the solve. The load without delay with a GFM plant was computed in the two-area system only.

\section{Block diagrams of the user models}\label{s:blocks}
The case files use standard PSS/E models (GENROU, SEXS, IEEEST, GAST, HYGOV, TGOV1, REGCA1, REECB1, REPCA1) except for the controls below, which are given here as block diagrams so that they can be built as user models in any program. Per unit on the unit's MVA rating, generator convention (a load has $P_0<0$). $P_0$, $Q_0$, and $V_0$ are taken from the load flow. In the eigenvalue analyses all limits are out of reach.

\tikzset{blk/.style={draw,minimum height=7mm,minimum width=10mm,inner sep=2pt,font=\small},
  sum/.style={draw,circle,inner sep=0pt,minimum size=4.5mm,font=\scriptsize},
  >=latex}

\subsection{Converter interface and PLL (REGCA1 with a PLL)}
The data centers use the current source of REGCA1 with a synchronous-frame PLL added. In the files, the two PLL gains are the two fields after $I_\mathrm{qrmin}$ of the REGCA1 record. REGCA1's own low-voltage logic does not act in the cases of the paper, and its rate limits are not used.
\begin{center}
\begin{tikzpicture}[node distance=7mm and 9mm]
\node (vt) {$V_t e^{\jw\theta_v}$};
\node[blk,right=of vt] (vq) {$V_t\sin(\theta_v-\theta)$};
\node[blk,right=of vq] (pi) {$K_p+\dfrac{K_i}{s}$};
\node[blk,right=of pi] (int) {$\dfrac1s$};
\node[right=of int] (th) {$\theta$};
\draw[->] (vt)--(vq); \draw[->] (vq)--node[above,font=\scriptsize]{$v_q$}(pi); \draw[->] (pi)--node[above,font=\scriptsize]{$\Delta\omega$}(int); \draw[->] (int)--(th);
\draw[->] (int.east)++(4mm,0) |- ++(0,-9mm) -| (vq.south);
\node[below=16mm of vt] (ip) {$i_p^*$};
\node[blk,right=of ip] (lp) {$\dfrac{1}{1+sT_g}$};
\node[below=6mm of ip] (iq) {$i_q^*$};
\node[blk,right=of iq] (lq) {$\dfrac{1}{1+sT_g}$};
\node[blk,right=14mm of $(lp)!0.5!(lq)$,minimum width=30mm] (inj) {$I=(i_p-\jw\,i_q)\,e^{\jw\theta}$};
\node[right=of inj] (I) {$I$ to the network};
\draw[->] (ip)--(lp); \draw[->] (iq)--(lq); \draw[->] (lp)-|([xshift=-6mm]inj.west)--(inj.west); \draw[->] (lq)-|([xshift=-6mm]inj.west); \draw[->] (inj)--(I);
\end{tikzpicture}
\end{center}

\subsection{GFL plant (PNGFL)}
NREL's averaged GFL inverter \cite{kenyon2021} with a plant control of its active and reactive power. Per unit on the plant rating, reactances and susceptances at 60~Hz, phasors in the frame rotating at $\omega_0$, and $\omega_0=2\pi\cdot60$~rad/s. $V$ is the terminal voltage, $I$ the output current, $v_c$ the capacitor voltage, $v_o$ the filter node, and $i_i$ the inverter current. The LCL filter is part of the network:
\begin{align*}
  \frac{L_f}{\omega_0}\dot i_i&=v_i-v_o-(R_f+\jw L_f)\,i_i,\qquad \frac{C_f}{\omega_0}\dot v_c=i_i-I-\jw C_fv_c,\qquad v_o=v_c+R_{cf}(i_i-I),\
  \frac{L_c}{\omega_0}\dot I&=v_o-V-(R_c+\jw L_c)\,I .
\end{align*}
PLL on the terminal voltage, with $v_q=V_t\sin(\theta_v-\theta)$:
\begin{align*}
  T_\mathrm{pll}\dot x_f=v_q-x_f,\quad \dot x_\mathrm{pll}=K_{iPLL}\,x_f,\quad \Delta\omega=K_{pPLL}\,x_f+x_\mathrm{pll},\quad \dot\theta=\Delta\omega,\quad \omega=1+\Delta\omega/\omega_0 .
\end{align*}
Measurements and plant control, with $P+\jw Q=V\,\overline I$:
\begin{align*}
  T_{pi}\dot P_f&=P-P_f,\qquad T_{pi}\dot Q_f=Q-Q_f,\qquad T_v\dot v_f=|V|-v_f,\\
  T_p\dot P_c&=P_0+K_f(1-\omega)-P_c,\qquad \dot x_V=K_{iV}(V_0-v_f),\qquad T_q\dot Q_c=Q_0+V_\mathrm{droop}\big(K_{pV}(V_0-v_f)+x_V\big)-Q_c .
\end{align*}
Power control to the current references in the frame of the PLL, with the limiter of Section~\ref{s:gfl}:
\begin{align*}
  i_d^*&=K_{pPQ}(P_c-P_f)+x_P,\qquad i_q^*=-\big(K_{pPQ}(Q_c-Q_f)+x_Q\big),\qquad \dot x_P=K_{iPQ}(P_c-P_f),\qquad \dot x_Q=K_{iPQ}(Q_c-Q_f),\\
  &\text{if } |i^*|>I_\mathrm{max}:\ i^*\leftarrow i^*I_\mathrm{max}/|i^*|\ \text{and}\ \dot x_P=\dot x_Q=0 .
\end{align*}
Current control, with $i_{id}+\jw i_{iq}=i_ie^{-\jw\theta}$ and $v_{od}+\jw v_{oq}=v_oe^{-\jw\theta}$:
\begin{align*}
  \dot x_d&=K_{iI}(i_d^*-i_{id}),\qquad v_{id}=K_{pI}(i_d^*-i_{id})+x_d+G_\mathrm{ff}v_{od}-\omega L_fi_{iq},\\
  \dot x_q&=K_{iI}(i_q^*-i_{iq}),\qquad v_{iq}=K_{pI}(i_q^*-i_{iq})+x_q+G_\mathrm{ff}v_{oq}+\omega L_fi_{id},\qquad v_i=(v_{id}+\jw v_{iq})\,e^{\jw\theta}.
\end{align*}
$P_0$, $Q_0$, and $V_0$ are those of the load flow. Record: Lf, Rf, Cf, Rcf, Lc, Rc, Kf, Tp, Tq, Tv, KpV, KiV, Vdroop, Tpi, KpPQ, KiPQ, KpI, KiI, Gff, Tpll, KpPLL, KiPLL, Imax, and three more fields that are zero in the case files and not used. The values are those of Section~\ref{s:gfl}.

\subsection{Data center rectifier (SIBDC, the DC-F model)}
Used with REGCA1 (current lag $T_c$ in the field $T_g$, PLL gains $200/k_s$ and $10^4/k_s^2$). $p$ is the active power of the unit, $e$ the deviation of the squared dc voltage, and $T_L=50$~s a slow leak that only fixes the operating point.
\begin{center}
\begin{tikzpicture}[node distance=7mm and 7mm]
\node (p) {$p$};
\node[sum,right=of p] (s1) {};
\node[above=4mm of s1] (p0) {$P_0$};
\node[blk,right=of s1] (th) {$\dfrac{1}{T_h}\,\dfrac{T_L}{1+sT_L}$};
\node[blk,right=10mm of th] (ki) {$-K_I\,\dfrac{T_L}{1+sT_L}$};
\node[blk,below=8mm of ki] (k) {$-K$};
\node[sum,right=12mm of ki] (s2) {};
\node[above=4mm of s2] (one) {$1$};
\node[blk,right=of s2] (mul) {$\times P_0\,/\,v$};
\node[blk,right=of mul] (cl) {$\pm I_\mathrm{max}$};
\node[right=of cl] (ip) {$i_p^*$};
\node[below=14mm of p] (vt) {$V_t$};
\node[blk,right=of vt] (ff) {$\dfrac{1}{1+sT_\mathrm{ff}}$};
\node[blk,right=of ff] (mx) {$\max(\cdot,0.05)$};
\draw[->] (p)--node[above,font=\scriptsize,pos=.7]{$-$}(s1); \draw[->] (p0)--node[right,font=\scriptsize]{$+$}(s1); \draw[->] (s1)--(th); \draw[->] (th)--node[above,font=\scriptsize]{$e$}(ki);
\draw[->] ([xshift=4mm]th.east)|-(k.west); \draw[->] (ki)--node[above,font=\scriptsize]{$z$}(s2); \draw[->] (k.east)-|(s2.south); \draw[->] (one)--(s2); \draw[->] (s2)--(mul); \draw[->] (mul)--(cl); \draw[->] (cl)--(ip);
\draw[->] (vt)--(ff); \draw[->] (ff)--node[above,font=\scriptsize]{$v_f$}(mx); \draw[->] (mx.east)-|node[below,font=\scriptsize,pos=.25]{$v$}(mul.south);
\end{tikzpicture}
\end{center}
$i_q^*=0$. With $P_0=-1$, this is $i_p^*=-\big(1+K(1-w)+z\big)/v_f$ of Section~\ref{s:dc}. Record: TH, K, KI, TFF, FF, IMAX, P0, V0 (FF $=1$ uses $v_f$, FF $=0$ uses $V_0$ in place of $v$).

\subsection{GFM inverter with a current limit (PGFM)}
A voltage source $E$ behind $R_f+\jw X_f$, with a virtual impedance that limits the current. The integrator of the voltage control is held while the virtual impedance acts.
\begin{center}
\begin{tikzpicture}[node distance=6mm and 7mm]
\node (P) {$P$};
\node[blk,right=of P] (pf) {$\dfrac{1}{1+sT_{pf}}$};
\node[sum,right=of pf] (s1) {};
\node[above=4mm of s1] (pr) {$P_\mathrm{ref}$};
\node[blk,right=of s1] (mp) {$\omega_0 m_p\,\dfrac1s$};
\node[right=of mp] (d) {$\delta$};
\draw[->] (P)--(pf); \draw[->] (pf)--node[above,font=\scriptsize,pos=.7]{$-$}(s1); \draw[->] (pr)--node[right,font=\scriptsize]{$+$}(s1); \draw[->] (s1)--(mp); \draw[->] (mp)--(d);
\node[below=10mm of P] (Q) {$Q$};
\node[blk,right=of Q] (qf) {$\dfrac{1}{1+sT_{qf}}$};
\node[sum,right=of qf] (s2) {};
\node[above=4mm of s2] (qr) {$Q_\mathrm{ref}$};
\node[blk,right=of s2] (mq) {$m_q$};
\node[sum,right=of mq] (s3) {};
\node[above=4mm of s3] (v0) {$V_0$};
\node[below=10mm of Q] (vt) {$v_t$};
\node[blk,right=of vt] (vm) {$\left|\dfrac{v_t}{1+sT_m}\right|$};
\node[blk,right=of s3] (pi) {$K_{pV}+\dfrac{K_{iV}}{s}$};
\node[blk,right=of pi] (el) {$[E_\mathrm{min},E_\mathrm{max}]$};
\node[right=of el] (Em) {$E_m$};
\draw[->] (Q)--(qf); \draw[->] (qf)--node[above,font=\scriptsize,pos=.7]{$-$}(s2); \draw[->] (qr)--node[right,font=\scriptsize]{$+$}(s2); \draw[->] (s2)--(mq); \draw[->] (mq)--(s3); \draw[->] (v0)--(s3);
\draw[->] (vt)--(vm); \draw[->] (vm.east)-|node[right,font=\scriptsize,pos=.9]{$-$}(s3.south); \draw[->] (s3)--node[above,font=\scriptsize]{$e$}(pi); \draw[->] (pi)--(el); \draw[->] (el)--(Em);
\node[below=10mm of vt] (I) {$|I|$};
\node[blk,right=of I] (if) {$\dfrac{1}{1+sT_{vi}}$};
\node[blk,right=of if] (kv) {$K_{vim}(I_f-I_{th})$, $[0,R_{v,\max}]$};
\node[right=of kv] (rv) {$R_v$};
\draw[->] (I)--(if); \draw[->] (if)--node[above,font=\scriptsize]{$I_f$}(kv); \draw[->] (kv)--(rv);
\node[below=5mm of kv,font=\small] {$E=E_m e^{\jw\delta}-R_v\,(1+\jw X_R)\,I$, behind $R_f+\jw X_f$};
\end{tikzpicture}
\end{center}
Record: Xf, Tpf, Tqf, mp, mq, KpV, KiV, Emax, Emin, Ith, Kvim, XRvi ($X_R$), Rvmax, Tvi, Tm, Rf.

\section{Detailed numerical results}\label{s:numbers}
This section gives the numbers behind the text of the paper, in the order of its sections.

\subsection{Models and methods (Section P-III)}
EMT steps are $1/19{,}200$~s for the two-area system, $1/96{,}000$~s when $T_\mathrm{ff}$ is below 1~ms, and $1/9{,}600$~s for the 240-bus
system. Phasor runs use $1/9{,}600$ to $1/38{,}400$~s, the smaller steps for data centers with a fast power hold, whose time constants go down to 0.05~ms, since the trapezoidal rule does not damp modes much faster than the step. For the load without delay, the EMT matrices have 115 dynamic and 8 algebraic variables in the two-area system (121 and 8 with the damped bank) and 3,549 variables in the 240-bus system, case~A.

All settings are NREL's published ones: a PLL with a filter time constant of 12.57~ms and gains of 50 and 410 (bandwidth 11.8~Hz), and a frequency droop of 5~\%.

The model of the recorded 23~Hz event \cite{fan2026} has 38~ms of storage and a current lag of 1~ms, and the rack power supply in PNNL's model library \cite{dml} has 80~ms and a measurement lag of 1~ms.

\subsection{The network alone (Section P-IV)}
Which limit of the network alone comes first depends on the grid. In the base and the strong grid, a pair of network eigenvalues at 385~Hz crosses into the right half plane at 58~\%, while the real eigenvalue of the SIB is still far away. In the weak grid, the real eigenvalue reaches zero first. In the 240-bus system, a pair at 1.68~kHz, in which the filters of the GFL plants take part, crosses at 53.0~\% in both cases.

Two and three times the line resistance lower the SIB of the base grid from 72.1 to 71.4 and 70.4~\% and raise its first EMT limit from 51.5 to 54.1 and 56.3~\%. In the strong grid, the resonance is then first, at 57.5 and 56.8~\% and 388 to 393~Hz. The damping has to be at the load bus, where the negative resistance is.

In the 240-bus system, (P9) and the eigenvalues of the EMT matrices give the same SIB to five digits.

\subsection{From the SIB to the EMT model (Section P-V)}
Now the slower states take part. In the base grid, the phasor model is stable up to the SIB at 72.09~\%, with $\kappa=5{,}957$~1/s$^2$, $\mu'=866$, and $a/\mu'=-0.325$. In the weak grid, the SIB is at 59.85~\%, $\kappa=4{,}102$~1/s$^2$, $\mu'=663$, and $a/\mu'=-0.150$, and the network alone is also stable up to the SIB, so the pair of case (b) of Proposition~4 is the first to cross. In the weak grid with the plain bank, the resonance is only 0.2 points behind the SIB (60.06 against 59.85~\%). In both grids, $\kappa>0$ and $a<0$, so a Hopf bifurcation lies just before the SIB for small $\varepsilon$. Fig.~P2(a) and (b) follow it from the SIB (left, dotted) to the EMT model ($\varepsilon=1$), with (P12) for the base grid.
For $\varepsilon=10^{-6}$, it is at the SIB to three digits, at 12.3~kHz in the base grid and 10.2~kHz in the weak grid, as (P12) gives. Such small values of $\varepsilon$ have no physical meaning, but they show that the computed point is the singular Hopf bifurcation of Proposition~4. At $\varepsilon=10^{-2}$, it is at 71.78~\% and 125~Hz in the base grid, and (P12) gives 71.77~\% and 123~Hz. The curve goes on without a break to $\varepsilon=1$, the real network. There, the Hopf bifurcation
is at 51.5~\% and 20.8~Hz in the base grid and at 53.3~\% and 15.1~Hz in the weak grid, 21 and 7 points before the SIB. At this end, (P12) gives the right side of the SIB and the right order of the frequency (12 and 10~Hz), but it puts the point too early, at 40 and 45~\%. The proposition is for small $\varepsilon$, and the real network is not close to this limit.

Fig.~P3(a) shows the same in time, for DC-F with $T_\mathrm{ff}=0.25$~ms and all current limiters. The EMT limit is at 51.5~\%. After a shunt pulse of 2~MVAr, the EMT runs at 50 and 51~\% settle. At 53~\%, an oscillation at 20.7~Hz grows into a sustained swing of 0.54~pu peak to peak at 18.7~Hz, and at 55~\% the swing is 0.58~pu. The phasor runs at 50, 53, and 55~\% settle. In the strong grid at 59~\%, the EMT run ends in a swing of 0.46~pu at 295~Hz, the network resonance, and the phasor run settles.

The participation factors separate the two forms. The resonance is a mode of the network: the network and the stators carry more than 99~\% of it at the Hopf bifurcation point, and the slower states less than 1~\%. The subsynchronous oscillation is an interaction of the GFL plants with the network. In the base grid, the PLLs have 28~\% of it, the network and the filters 22~\%, the plant controls 21~\%, the power controls 15~\%, the stators 9~\%, and the machines 4~\%. In the weak grid, the network and the filters have 24~\%, the power controls 22~\%, the PLLs 16~\%, and the machines and the plant controls 12~\% each. With a weaker network, the power controls thus take over a part of the role of the PLLs.

The oscillation is well damped without data centers. In the base grid, the least damped mode between 2 and 45~Hz has a damping ratio of 24.8~\% without data centers, 19.8~\% at a share of 20~\%, and 10.0~\% at 40~\%. The load takes this damping away.

The PLL of the GFL plants moves the EMT limit but not the SIB. With the time scale of the PLL multiplied by 0.5, 1, 2, 3, and 4, where 1 is NREL's PLL, the subsynchronous limit of the weak grid is at 26.2, 53.3, 56.6, 57.2, and 57.5~\%, at 31 to 11~Hz, and the SIB stays at 59.9~\%. With a PLL four times faster than NREL's, the weak grid is unstable without any data center. In the base grid, a PLL two, three, and four times slower moves the subsynchronous limit from 51.5 to 64.2, 67.0, and 68.0~\%, and the network resonance at 56.9~\% is then first. Lower PLL gains are a known remedy for such converters in weak ac systems. Here they bring the subsynchronous limit closer to the SIB, but not beyond it.

The synchronous capacity of area~2 moves both. With 200, 300, 400, and 600~MVA and the tie of 220~km, the SIB is at 64.5, 72.1, 79.3, and 91.4~\%, and the first EMT limit at 47.6, 51.5, 57.6, and 58.2~\%. From about 400~MVA on, the network resonance is first or close to it, and more synchronous capacity raises the SIB but hardly the EMT limit. The subsynchronous limit itself goes on to 70~\% at 600~MVA. With the tie of 440~km and the damped bank, the first EMT limit is at 45.3, 53.3, 53.3, and 58.4~\% for an SIB of 55.0, 59.9, 65.1, and 74.7~\%.

\subsection{Type of the Hopf bifurcations (Section P-VI)}
\emph{Test in EMT.} By (P16), the growth rate $\dot r/r$ is a straight line against $r^2$ with the slope $a_1$. EMT runs were started by short faults of different size near the Hopf bifurcation point. They used DC-F with $T_\mathrm{ff}=0.1$~ms, and 0.5~ms in the strong grid, where the network resonance comes first with a faster hold. The slopes agree with the $a_1$ for held integrators in sign and size in all four cases. Fig.~P4(b) shows EMT (dots) and (P16) (lines) for the base grid 0.03 points below the bifurcation and for the weak grid with the plain bank 0.10 points beyond it. In the base grid, 0.03 points \emph{below} the bifurcation, a swing of 0.079~pu dies out and one of 0.107~pu grows, with a threshold of 0.091~pu from the theory. In the strong grid, 0.05 points below, the swings are 0.061 and 0.070~pu, and the threshold is 0.061~pu. In the weak grid with the plain bank, the swing settles at 0.091 and 0.188~pu at 0.1 and 0.5 points beyond the bifurcation, against 0.093 and 0.197~pu from the periodic orbits.

A supercritical bifurcation does not mean a small or a safe swing because of global dynamics. With the plain bank, it breaks into large bursts at 0.75 points beyond the bifurcation. With the damped bank, the branch of stable swings turns back at about 0.15~pu, only 0.09 points beyond the bifurcation. At 0.1 points below it, a swing of 0.045~pu dies out in EMT, but one of 0.12~pu grows and breaks up. The type also depends on the PLL. In this grid, $a_1$ is positive when the PLL is more than about 7~\% slower than NREL's. A slower PLL moves the Hopf bifurcation closer to the SIB but makes it subcritical.

\subsection{Current limiters (Section P-VII)}
\emph{Swing beyond the Hopf bifurcation.} Fig.~P4(a) shows the swing of the base grid in EMT with all current limiters set to 1.2~pu and $T_\mathrm{ff}=0.25$~ms, after a small disturbance and after a fault of 60~$\Omega$ for 50~ms. The dotted line is the Hopf bifurcation of the load without delay. Up to 51~\%, all runs settle. At 51.5~\%, just beyond the bifurcation, the fault leads to a sustained swing of 0.41~pu peak to peak, while the swing after the small disturbance is still small at the end of the run of 8~s and grows slowly, and from 52 to 55~\%, both disturbances lead to the same swing, 0.48 to 0.58~pu. At 57~\%, the swing after the fault is about 3~pu, off the scale. The swing is thus large as soon as it appears, as expected of a subcritical bifurcation. These runs have no surge arresters, transformer saturation, or protection. Voltages of 2 to 3~pu show that the operating point is lost, not what a real system would do next.

The weak grid has its limit at 53.5~\% with this load. After the small disturbance, it settles up to 53~\%. At 57~\%, beyond the limit, it settles at another operating point, 0.953 to 0.956~pu. After the fault, it settles at 48~\%, but from 50~\% on, bursts of 1 to 3~pu come and go until the end of the run. A large disturbance can thus start a large swing more than three points before the Hopf bifurcation, although the bifurcation itself is supercritical. In the strong grid, the network resonance comes first. From 55 to 57~\%, the swing after the small disturbance is 0.33 to 0.36~pu at 295~Hz, and at 60~\%, it is 0.60~pu at 19~Hz after either disturbance.

\emph{GFM inverter.} The base grid with 75~\% of DC-F is just beyond its limit (damping ratio $-2.2$~\% at 10~Hz). With a GFM inverter of 140~MVA at bus~9, every mode below 50~Hz has a damping ratio of 23~\% or more, and all runs after faults of 200 and 40~$\Omega$ settle, with and without its current limiter. A lasting reactive load from 0.1~s is different (Fig.~P3(b), 400~MVAr). With 300 or 400~MVAr, the system settles without the limiter. With the limiter, a swing of 0.25 to 0.31~pu peak to peak starts once the limiter holds the inverter at its maximum current, with 400~MVAr at 477~Hz after about 2.4~s. In the window of Fig.~P3(b), up to 0.8~s, the swing is larger, about 0.4~pu, and its strongest component is near 130~Hz. The inverter is then no longer a voltage source for the fast network. The support of GFM inverters in (P6) and (P7) therefore counts only up to their current limit, and the margin has to be checked for the state after the disturbance.

\subsection{240-bus system (Section P-VIII)}
With loads without delay, the SIB is at 63.4~\% in case~A and at 55.3~\% in case~B, the same from (P9) as from the EMT matrices. The EMT model loses its stability far below it, through a subsynchronous oscillation, at 19.0~\% and 18.9~Hz in case~A and at 31.8~\% and 14.7~Hz in case~B. The phasor model has no unstable mode up to the SIB in either case. Pairs of network eigenvalues at 1.68 and 1.54~kHz, in which the filters of the GFL plants take part, become unstable at 53.0 and 54.7~\% in both cases.

Fig.~P2(c) and (d) follow the Hopf bifurcation of the subsynchronous form without a break from the SIB to the EMT model. Its frequency follows $1/\sqrt\varepsilon$ for small $\varepsilon$, as (P12) says. The real speed of the network moves it from 63 to 19~\% and from 55 to 32~\% of the regional load.

With the reference data center DC-F, whose hold is slower, the EMT limits are nearly the same, 18.0~\% at 18.6~Hz in case~A and 29.8~\% at 13.9~Hz in case~B. In EMT runs after a resistive fault at bus 7001 (60~$\Omega$ for 50~ms), the voltage settles at 12~\% in case~A and at 25~\% in case~B. At 25~\% in case~A, it swings between 0.63 and 1.34~pu at 18.6~Hz, and at 35~\% in case~B between 0.74 and 1.25~pu at 13.5~Hz. The phasor runs of the last two cases settle.
Voltage sources at the two load buses do not simply raise the limit. With 500~MVA of them behind 15~\% reactance, 5~\% of the load, the limit of case~A with DC-F falls to 14.1~\% (20.5~Hz), and with 1,000~MVA it rises to 23.4~\% (22.4~Hz).

\subsection{Error of the phasor model (Section P-IX)}
The phasor modes ($\varepsilon=0$) were compared one by one with the EMT modes ($\varepsilon=1$), and the estimate $E_1$ of (P14) was computed from the phasor model. In the 240-bus system, case~A, 239 phasor modes below 80~Hz could be paired. From 0.1 to 10~Hz, the error of the eigenvalue is at most 5.2~\%, with a median of 0.08~\%. Below 0.1~Hz, three strongly damped slow modes have errors of 6.7 to 11.6~\%. Above 10~Hz, it reaches 64~\% (Fig.~P5(b), shares of 0 and 50~\%, red line at 5~\%). For errors above 1~\%, the ratio of $E_1$ to the true error is 1.0 in the median and 0.6 to 3.3 at most, the largest values for the critical mode, where $E_1$ is too high. A mode with $E_1$ above 10~\% should not be trusted.

In the two-area system, the critical mode has the largest error. It is 22~\% in the base and in the weak grid without data centers, 34~\% at half of the SIB share, 49~\% at three quarters of it, and 67 and 69~\% at 0.9 of it (Fig.~P5(a), filled circles, with $E_1$ as open squares). All other modes, up to 14~Hz, have errors of at most about 5~\%. At 0.9 of the SIB share in the base grid, the phasor model gives this mode 31~Hz and a damping ratio of $+47$~\%. The EMT model gives it 20~Hz and $-20$~\%.

Equation (P15) holds close to the SIB, where the critical mode is governed by the slowest real eigenvalue $\mu$ of the network alone. At 0.9 of the SIB share, $|\mu|/2\pi$ is 9.3, 12.4, and 6.2~Hz in the base, the strong, and the weak grid. With an error of 20~\% as the border, the phasor model is then good to 1.9, 2.5, and 1.2~Hz for this mode. Farther from the SIB, (P15) does not apply. Without data centers, the critical mode is near 18~Hz, and its error of about 20 to 22~\% is found directly or from $E_1$.

\subsection{The SIB of the EMT model (Section P-X)}
The capacitance $C$ now plays the role of the network dynamics in the phasor model. With it the SIB becomes a Hopf bifurcation, the network resonance. When the capacitance at bus~9 is reduced to half, the first instability stays the subsynchronous one, at 51.5 to 52.5~\%. From about a third of the capacitance down, the resonance comes first. Its limit falls from 51.7 to 50.02~\% at 1~\% of the capacitance, and its frequency rises from 731~Hz to 6.4~kHz, as (P10) describes for one bus. The phasor SIB, $|S|=|Y(\jw\omega_0)|\,V^2$, neglects the $L$ and $C$ of the network and turns into the subsynchronous form at 15 to 22~Hz. The EMT SIB, $|S|=G\,V^2$, neglects the capacitance at the bus and the delay of the load and turns into the resonance at 290~Hz to 1.7~kHz.

Beyond an SIB, the model without the neglected element is unstable at a finite rate. In a test with one bus without capacitance at 55~\%, a load solved within the time step loses the voltage after 1.6 to 1.8~ms for every step from 1 to 50~$\mu$s. A load that uses the voltage of the last step, as is common, gives results that change with the step, from a bounded swing to a collapse within 0.14~ms. Such a dependence on the step is the sign of an SIB in the EMT model, and the remedy is to model the filter capacitor and the delay of the converter. A real load bus has both. Then (P7) holds, with the resistive load $G$ as the lower bound of Proposition~2.

\subsection{Sensitivities and modeling assumptions (Section P-XI)}
The SIB depends only on the voltage sources and the network, with the filters of the GFL plants. The PLL and the synchronous capacity are varied in Section~P-V-C. A change of any one parameter by 10~\% moves the SIB by at most 2.5 points and the EMT limit by at most 3.8 points in the base grid, for a PLL 10~\% faster. The numbers below are half the difference between the two changes. In the base grid, the largest changes of the EMT limit come from the time scale of the PLL ($+3.3$ points for 10~\% more), the filter capacitor of the GFL plants ($-2.8$), the frequency droop ($-2.0$), and the synchronous capacity ($+1.6$).

The hypothesis was tested on 1,000 two-area systems with a load without delay and random parameters: synchronous capacity 300 to 600~MVA, tie of 154 to 550~km, 0.5 to 2.5 times the line resistance, plain or damped bank, and a PLL 0.5 to 2 times as slow as NREL's. All of them have an SIB up to 100~\%, at 58 to 99~\%, and none is unstable at a share of 2~\%. In all 1,000 systems, the EMT limit is below the SIB, by 2.9 to 60 points, and the phasor model shows no instability before the SIB (Fig.~P6). The EMT limit is at 72~\% of the SIB share in the median, and at 50 to 87~\% in 80~\% of the systems. The first instability is subsynchronous in 632 systems, at 11 to 35~Hz, and a network resonance in 368, at 179 to 1,372~Hz and at 53~\% or more, above the bound of Proposition~2. All 1,000 systems also have a subsynchronous Hopf bifurcation below the SIB, at 10 to 35~Hz. It was followed down to $\varepsilon=10^{-3}$ in every one of them, has $\kappa>0$, and ends within 0.2 points of the SIB. The subsynchronous oscillation of the EMT model is thus the Hopf bifurcation that starts at the SIB in all systems of this study.

A second study of 1,000 systems used the DC-F model of the data centers and also drew the speed of the hold ($T_\mathrm{ff}$ of 0.25 to 20~ms). Each system was run without and with a GFM inverter of 50 to 400~MVA at bus~9. Without the GFM inverter, 998 systems have an SIB, and 993 of them lose their stability in EMT, 844 below the SIB and 149 beyond it. The speed of the hold decides which. With $T_\mathrm{ff}$ below 3~ms, 577 of 578 systems lose their stability below the SIB, at 79~\% of the SIB share in the median. From 3 to 5~ms, it is 86 of 115, and with slower holds 181 of 305. The first instability is subsynchronous (4 to 36~Hz) in 963 systems and a resonance in 30. The GFM inverter removes the SIB in 906 systems, but 538 of these still lose their stability in EMT, about half of them through a resonance above 100~Hz. It removes the EMT limit in 364 systems, raises it in 550, and lowers it in 79. One system with $T_\mathrm{ff}$ below 3~ms is stable beyond its SIB. In these systems, an SIB is thus a reliable warning for loads with a fast hold, but its absence is no guarantee. What sets the Hopf bifurcation is the negative conductance $g$: a constant current load of share $\alpha$ in place of constant impedance acts as a constant power load of $\alpha/2$ and has the same Hopf bifurcation points at twice the share.

Analysis of 24 hours of archived load of a data center of about 22~MW from a utility, at 30 samples per second, showed that the data center holds its power within 0.2~\% while it serves inference. This is consistent with the constant power model. In a second record, of a data center of about 18~MW, the active power does not follow the small changes of the voltage magnitude that come from the grid up to 1~Hz. PMU records support no conclusion above about 5~Hz. In training, the power of the record swings repeatedly by about 2~MW. With DC-F, the limit of the two-area system is 74.4~\% (10.0~Hz) in the base grid and 54.0~\% (8.5~Hz) in the weak grid. The records are replayed as the power reference of DC-F, with no content added above the 15~Hz of the records, at 50 and 95~\% of these limits. The inference record and the second record move the bus voltage by less than 0.03~pu peak to peak even at 95~\%. At 95~\%, the training record makes the voltage swing between 0.78 and 1.32~pu in the base grid and between 0.79 and 1.27~pu in the weak grid, mostly at the frequency of the subsynchronous mode. PNNL's exemplar training profile \cite{dml}, at 1~kHz, has peaks of 1.28 times its mean and 1 to 2~\% of its variance at 15 to 40~Hz. Fig.~P7 shows it in the weak two-area grid and in case~A of the 240-bus system. At 50~\% of the limit, its steps move the voltage between 0.78 and 1.37~pu in the two-area grids, and the voltage settles between the steps. At 95~\%, its peaks take the load into the unstable range. The voltage then swings between 0.41 and 1.69~pu in the weak grid and between 0 and 2.8~pu in the base grid. In the 240-bus system, only the first 7~s of the profile were run, with its first step. The voltage stays between 1.00 and 1.03~pu at 50~\% of the limit and between 0.97 and 1.05~pu at 95~\%, where a swing at 18.5~Hz decays slowly after the step. With a constant power factor of 0.95, the limits of the base and the weak grid fall to 49.5 and 36.9~\%, and at 0.9 to 42.8 and 32.1~\%, at 6.4 to 7.4~Hz.

Future IBR installations near large data centers may employ grid-forming controls. Each GFL plant was replaced in turn by a droop GFM inverter of the same rating and dispatch, a voltage source behind 15~\% reactance and 0.3~\% resistance with 5~\% droops of frequency and voltage, and the other plants were kept as GFL (Table~P-IV). A GFM plant is a voltage source at fast times, so it adds to $Y$ and moves the SIB, as the voltage sources at the load buses do in Section~P-VIII. In the two-area system, one GFM plant of the two moves the SIB beyond 100~\% or removes it, and DC-F is then stable up to 100~\% in all three grids. In case~A of the 240-bus system, DC-F is stable up to 100~\% with the GFM plant at either of the two units of bus 7031. At the two smaller units of bus 7032, the GFM plant raises the limit from 18.0 to 52.0 and 39.5~\%. In case~B, it does the opposite. The GFM plant at bus 7032 moves the SIB from 55.3 to 85.2~\% but lowers the limit of DC-F from 29.8 to 17.0~\%, through an oscillation at 20.6~Hz. The load without delay keeps the network resonance, at 52.6 to 62.0~\% and 235 to 686~Hz in the two-area system, so a GFM plant does not remove the need to check a fast hold (Section~P-XI-B).

What sets the Hopf bifurcation is the negative conductance $g$: a constant current load of share $\alpha$ in place of constant impedance acts as a constant power load of $\alpha/2$ and has the same Hopf bifurcation points at twice the share.

\section{Case files}\label{s:cases}
The files posted with this supplement hold the seven main cases in PSS/E format: the load flow (phasor.raw), the same load flow for an EMT model (emt.raw, with the other loads as constant admittance and the internal nodes of the damped bank), the dynamic data with standard PSS/E models only (psse.dyr), and the parameters of the user models, among them the GFL plants (PNGFL), of Section~\ref{s:blocks} (user\_models.txt). The cases are the base, strong, and weak grids with DC-F at 50~\%, the weak grid with the damped bank, the base grid with 75~\% DC-F and the GFM inverter of 140~MVA with its current limiter, and the 240-bus cases A and B with DC-F at 15~\%. All have the total GFL current limit of 1.2~pu. Other shares follow by moving active power between the unit D at the load bus and the other load there, which leaves the load flow unchanged. The other variants follow from the changes listed in this supplement. The case files of the paper's own programs, from which these files were written, were loaded in both programs, and the dimensions of the 240-bus matrices agree with Section~\ref{s:w240}. The PSS/E files have not been run in PSS/E.

The load without delay is not in the case files: PhastEMT represents a constant power load record with its own load model, which has states. The results with the load without delay (Tables P-I and P-II, Fig.~P2, and the first parametric study) were computed by adding (P4) to the PhastEMT matrices at a share of zero. The files therefore include these matrices for the base, strong, and weak grids (plain bank and exactly tuned damped bank), with state labels, the rows of the network for $\varepsilon$, and a short script (matrices/load\_without\_delay.py) that adds the load and gives the SIB and the first instability. It reproduces Table P-I and the Hopf bifurcation points of Table P-II. They also include the matrices of the 240-bus system, cases A and B (3,549 and 3,556 variables, 128 of them algebraic), with the rows of the voltages at the two load buses and the term (P4) for each, and an example script (matrices/wecc240\_example.py) that gives the SIB (63.41 and 55.26~\%) and the eigenvalues near a given frequency. With it, the eigenvalues near 18.9~Hz in case~A and 14.7~Hz in case~B cross the imaginary axis at 19.0 and 31.8~\%, as in Section P-VIII. All matrices are given as MATLAB files (sparse $E$ and $A_0$, 1-based indices) and the two-area ones also as NumPy files. A CSV file for each lists every state by number, kind, and name, so the matrices can be used with any program for modal analysis.

\emph{What can be reproduced from what.} The SIBs, the network resonances, and Propositions 1 to 3 follow from the network data alone (Section~\ref{s:two}). The Hopf bifurcation points of the two-area system follow from the equations of Sections~\ref{s:gfl} and~\ref{s:dc} in any EMT formulation within about 0.4 points, if three details are kept: (a) a converter is a current source at a bus without capacitance, so its terminal voltage holds $L\,\mathrm di/\mathrm dt$ of its transformer (and of $X''$ of the machine at bus~3), and these rows belong to the network rows that $\varepsilon$ scales; (b) the loads in phasor.raw are constant power records at the load flow and are converted to constant impedance in the dynamic models, except the data centers; (c) the zero entries of the REGCA1 records mean no limit. The time simulations need an EMT program with the user models of Section~\ref{s:blocks}. The detailed inverter and the UPS are not included.

\section{Map of the results}
\begin{longtable}{@{}p{0.28\textwidth}p{0.66\textwidth}@{}}\toprule
Result & Case\\\midrule\endhead
Table P-I & Network alone and complete EMT model, load without delay; base, strong, weak (plain and damped bank) grids; 240-bus cases A and B.\\
Fig.~P2, Section P-V & Base grid and weak grid with the damped bank, load without delay, $\varepsilon$ from $10^{-6}$ to 1; 240-bus cases A and B.\\
Fig.~P3(a) & Base grid, DC-F with $k_s=0.05$, all current limiters at 1.2~pu, shunt pulse.\\
Fig.~P3(b), Section P-VII & Base grid, 75~\% DC-F, GFM inverter of 140~MVA at bus~9 with and without its current limiter, GFL limiters at 1.2~pu, lasting reactive load. GFL limiters: base grid, 50 and 60~\% DC-F, fault of 200~$\Omega$.\\
Table P-II, Fig.~P4 & Load without delay; Fig.~P4(a) base grid with all current limiters, DC-F with $k_s=0.05$, and the faults given in Section~\ref{s:meth}; Fig.~P4(b) base grid and weak grid with the plain bank, DC-F with $k_s=0.02$, no limiters. The EMT slopes of Table P-II: DC-F with $k_s=0.02$, and 0.1 in the strong grid.\\
Section P-VIII & 240-bus cases A and B, load without delay and DC-F.\\
Fig.~P5, Section P-IX & Two-area grids (load without delay) at shares of 0 to 0.9 of their SIB; 240-bus case~A at 0, 30, 50, and 80~\% (load without delay at both load buses).\\
Section P-X & Base grid with the capacitance at bus~9 replaced by a constant reactive current of the same amount at the load flow; one bus of Section~\ref{s:meth}.\\
Fig.~P6, Section P-XI-A & First parametric study (load without delay); second parametric study (DC-F with random speed of the hold and of the PLL, each system without and with a GFM inverter).\\
Table P-III, Section P-XI-B & Base, strong, and weak grids against $k_s$.\\
Section P-XI-C, D, E & Base grid: other load at bus~9 (Section~\ref{s:other}), lines of 1 to 10 $\pi$ sections per 110~km, charging batteries in place of resistive load; weak and base grids with replayed load profiles; one GFM plant in place of a GFL plant.\\\bottomrule
\end{longtable}

\section*{Acknowledgment}
Claude AI and ChatGPT were used in language editing, phrasing, and improving clarity throughout the paper and this supplement, in writing the scripts for the simulations and analyses, and in developing and checking the proofs of Propositions 1 to 5. The author reviewed and verified all content and takes full responsibility for it. The author is a developer of PhaST and PhastEMT, which are used for the simulations and analysis in the paper and this supplement.